%% file: mllfc-chu-arxiv.tex
\pdfoutput=1
\documentclass[11pt,reqno]{amsart}

\usepackage[T1]{fontenc}
\usepackage[letterpaper,textwidth=6in,textheight=8.5in,centering]{geometry}

\usepackage{amsmath,amssymb,amsthm,mathtools}
\usepackage{microtype}
\usepackage{xcolor}
\usepackage[shortlabels,inline]{enumitem}
\setlist[enumerate]{font=\normalfont,labelindent=*,leftmargin=*,start=1}
\setlist[itemize]{labelindent=*,leftmargin=*}
\setlist[description]{labelindent=0mm,labelwidth=*,labelsep=2mm,leftmargin=1cm}

\usepackage{array,booktabs,longtable}
\usepackage{tikz}
\usetikzlibrary{arrows.meta,calc}
\usepackage{tikz-cd}
\usepackage{stmaryrd}
\usepackage{multirow}
\usepackage{bigdelim}
\usepackage{xurl}
\usepackage{breakcites}
\usepackage{hyperref}

\hypersetup{
  pdftitle={Observational Full Completeness for Multiplicative Linear Logic in Chu Spaces},
  pdfauthor={Harish Devarajan, Dominic J. D. Hughes, Gordon Plotkin, Vaughan Pratt},
  pdfkeywords={Multiplicative linear logic, Chu spaces, coherence spaces, full completeness, categorical semantics, logical relations, proof nets, faithfulness},
  hypertexnames=false,
  colorlinks=true,
  linkcolor=blue!55!black,
  citecolor=green!40!black,
  urlcolor=blue!55!black
}

\input{ll-symbol-macros-arxiv}

\makeatletter
\AtBeginDocument{\begingroup\setbox\z@\hbox{\tiny LS.}\endgroup}
\def\paragraph{\@startsection{paragraph}{4}%
  \z@\z@{-\fontdimen2\font}%
  {\normalfont\bfseries}}
\newcommand{\affilmark}[1]{\texorpdfstring{${}^{\mathrm{\MakeLowercase{#1}}}$}{}}
\newcommand{\@printaffiliations}{%
  \par\medskip
  \begingroup\centering\footnotesize
  ${}^{\mathrm{a}}$\,Independent, Chicago (IL), USA \quad (\texttt{harish@cs.stanford.edu})\\[2pt]
  ${}^{\mathrm{b}}$\,Logic Group, UC Berkeley, Berkeley (CA), USA\\[2pt]
  ${}^{\mathrm{c}}$\,School of Informatics, University of Edinburgh, Edinburgh, UK \quad (\texttt{gdp@inf.ed.ac.uk})\\[2pt]
  ${}^{\mathrm{d}}$\,Computer Science Department, Stanford University, Stanford (CA), USA \quad (\texttt{pratt@cs.stanford.edu})\par
  \endgroup
}
\def\@maketitle{%
  \normalfont\normalsize
  \@adminfootnotes
  \@mkboth{\@nx\shortauthors}{\@nx\shorttitle}%
  \global\topskip42\p@\relax
  \@settitle
  \ifx\@empty\authors \else \@setauthors \fi
  \@printaffiliations
  \ifx\@empty\@dedicatory
  \else
    \medskip
    \baselineskip18\p@
    \vtop{\centering{\footnotesize\itshape\@dedicatory\@@par}%
      \global\dimen@i\prevdepth}\prevdepth\dimen@i
  \fi
  \@setabstract
  \normalsize
  \if@titlepage
    \newpage
  \else
    \dimen@34\p@ \advance\dimen@-\baselineskip
    \vskip\dimen@\relax
  \fi
}
\def\enddoc@text{}
\makeatother

\theoremstyle{plain}
\newtheorem{thm}{Theorem}[section]
\newtheorem{theorem}[thm]{Theorem}
\newtheorem{proposition}[thm]{Proposition}
\newtheorem{lemma}[thm]{Lemma}
\newtheorem{corollary}[thm]{Corollary}

\theoremstyle{definition}
\newtheorem{definition}[thm]{Definition}
\newtheorem{example}[thm]{Example}
\newtheorem{rem}[thm]{Remark}
\newtheorem{conv}[thm]{Convention}
\newtheorem{constr}[thm]{Construction}
\newtheorem{oprob}[thm]{Open Problem}

\theoremstyle{plain}
\numberwithin{equation}{section}

\begin{document}

\title[Observational Full Completeness for MLL in Chu Spaces]{Observational Full Completeness for Multiplicative Linear Logic in Chu Spaces}

\author[H. Devarajan]{Harish Devarajan\affilmark{a}}
\author[D. J. D. Hughes]{Dominic J. D. Hughes\affilmark{b}}
\author[G. Plotkin]{Gordon Plotkin\affilmark{c}}
\author[V. Pratt]{Vaughan Pratt\affilmark{d}}

\thanks{This article is an extended version of the paper \cite{DHPP99} presented at LICS'99. The general full-completeness theorem presented there is not established by the argument given, and the present article proves a quotiented form of it instead. The relation between that presentation and the results proved here is described at the end of Section~\ref{sec:introduction}.}

\dedicatory{This paper is affectionately dedicated to the memory of Phil Scott.}

\begin{abstract}
We study the interpretation of unit-free multiplicative linear logic (MLL) without mix in \Chutwo, in which a proof of a formula \(F\) denotes a \emph{logical element} of \(F\): a family of Chu morphisms \(\oneop\to F(\vecA)\), indexed by tuples \(\vecA\) of Chu spaces over a two-element alphabet, that respects all binary Chu relations.  The interpretation is \emph{faithful}: distinct cut-free proof nets have distinct denotations.  It is \emph{fully complete up to coherence-space observation}: restricting logical elements to Girard's coherence spaces, represented as Chu spaces, yields exactly the coherence-space denotations of the cut-free proof nets of \(F\), and the cut-free proof nets of \(F\) are in bijection with its logical elements modulo the equivalence that identifies two elements with the same restriction.  For semisimple formulas (pars of tensors of literals) this equivalence makes no identification beyond that of Chu points with equal rows, and the interpretation is fully complete and faithful.  Whether the same holds for all formulas remains open.
\end{abstract}

\maketitle
\newpage
\tableofcontents

\section{Introduction}\label{sec:introduction}

We study the interpretation of unit-free multiplicative linear logic (MLL, without mix) in \Chutwo, the category of Chu spaces over a two-element alphabet.  A Chu space comprises a set of points, a set of states, and a two-valued pairing between them.  The row of a point records its pairing value against every state.  A formula \(F\) in \(n\) propositional variables determines an operation on \(n\)-tuples of Chu spaces.  A \emph{logical element} of \(F\) is a family of Chu morphisms \(\eta_{\vecA}:\oneop\to F(\vecA)\), one at each tuple, preserved by all tuples of binary Chu relations (Section~\ref{subsec:logical-transformations}).  Cut-free proof nets denote logical elements.

We use two notions of equality for logical elements.  Two such elements are \emph{equal up to separability} if their selected points have equal rows at every tuple of Chu spaces; this is our standing notion of equality (Convention~\ref{conv:separability}).

Girard's coherence spaces can be represented as Chu spaces: points are cliques, states are anticliques, and the pairing records whether they intersect \cite{LS91} (Section~\ref{sec:coh-spaces-chu-embedding}).  At a tuple of these Chu spaces, the point selected by a logical element \(\eta\) represents a clique in the coherence-space interpretation of the formula.  These cliques form its \emph{coherence-space observation} \(\hat\eta\).  Two logical elements are \emph{observationally equal over coherence spaces} when their observations coincide (Definition~\ref{defn:coh-observational-equality}).  Equivalently, their selected points have equal rows at every tuple obtained from coherence spaces (Remark~\ref{rem:coh-observational-vs-separability}).

The interpretation is \emph{fully complete} at \(F\) if every logical element is, up to separability, the denotation of a cut-free proof net; it is \emph{faithful} if distinct proof nets have distinct denotations \cite{AJ92}.  We prove faithfulness and full completeness up to coherence-space observation at every formula, with a unique representing proof net.  For semisimple formulas, which are pars of tensors of literals, observational equality coincides with equality up to separability, so full completeness holds without the observational quotient.  Whether it holds at all formulas remains open.  This article extends the conference paper \cite{DHPP99}; the gap in its general full-completeness argument is described below.

Our proofs use \emph{logical relations}.  Full completeness has classically been sought through uniformity conditions on the semantic denotations of proofs, the most prominent being \emph{dinaturality}, the standard generalization of naturality for transformations between operations of mixed variance \cite{LS86,BS96a,Aud97}.  In the $\Chu$ categories dinaturality is too weak: although it is fully complete for the \emph{binary} fragment of MLL \cite{Pr97a} \cite[Theorem~6.8]{Pr99}, for an atomic proposition $P$ there is a dinatural transformation of $(P\oimp P)\oimp(P\oimp P)$ that is the denotation of no proof \cite[Proposition~6.9]{Pr99}.  We address this by strengthening dinaturality to \emph{logicality}: a transformation is logical when it is preserved by all binary relations between the interpretations of its variables.  This is a logical-relations condition in a tradition that includes Plotkin's relational characterization of $\lambda$-definability in the set-theoretic full type hierarchy \cite{Plo80} and Reynolds's relational account of parametric polymorphism \cite{Rey83}.  Related relational invariance conditions were subsequently used to characterize $\lambda$-definability \cite{JT93} and to isolate PCF-definable behaviour and obtain full-abstraction results \cite{Sie92,OR95}.

Logicality suffices for full completeness at semisimple formulas (Theorem~\ref{thm:semsim-fc}).  These include every purely implicational linear type of order at most two: a type whose arguments are atoms or first-order functions, which take atomic arguments and return an atom.  Negating each argument gives a tensor of literals, so expanding \(B\oimp C\) as \(B\perp\parr C\) puts the whole type in semisimple form.  For example, with \(P\) atomic,
\[
 (P\oimp P)\oimp(P\oimp P)
 = (P\otimes P\perp)\parr P\perp\parr P.
\]
At every formula, the observation of each logical element is the coherence-space denotation of a unique cut-free proof net (Theorem~\ref{thm:main-via-coh}).

The observation \(\hat\eta\) is dinatural, and logicality makes it nonempty at tuples of coherence spaces with nonempty webs.  Tan's full completeness theorem \cite{Aud97} therefore extracts a unique proof net with mix.  Logicality over all of \Chutwo\ excludes mix, and at semisimple formulas it also determines the logical element from its observation.  Section~\ref{sec:outline-of-proof} gives the dependencies of these arguments.

Quotients are familiar in proof theory and semantics.  Proof nets identify sequent derivations differing only by inessential permutations of inference rules \cite{DR,BCST96}.  The fully abstract game models of PCF of Abramsky, Jagadeesan and Malacaria \cite{AJM00} and Hyland and Ong \cite{HO00} are obtained from intensional game models by observationally induced quotients.  Quotients of strategies also occur in the concurrent and asynchronous game models of Abramsky and Melli\`es \cite{Abr99} and Melli\`es \cite{Mell05}.

Chu spaces give linear logic a model studied independently in mathematics \cite{Bar79,Pav96c,Pr03} and in the semantics of concurrency.  They also provide a linear counterpart to relational structures as universal mathematical objects: many concrete categories arising in mathematical practice embed fully and concretely in $\Chuk$ for some alphabet \(\Kalphabet\) \cite{Pr95c}.

\paragraph{Organization of the paper.}
Sections~\ref{sec:background}--\ref{sec:chu-use-cases} give the background and applications, and Section~\ref{sec:outline-of-proof} outlines the proof. Sections~\ref{sec:chu-linear-logic}--\ref{sec:coh-spaces-chu-embedding} develop Chu spaces, logical transformations and the coherence-space comparison.  Section~\ref{sec:semisimple-full-completeness} proves semisimple full completeness; Section~\ref{sec:full-completeness-at-higher-types} establishes observational full completeness at arbitrary formulas; and Section~\ref{sec:faithfulness} proves faithfulness and the resulting bijection.

\textbf{Relation to the conference version.}  The conference version \cite{DHPP99} announced full completeness and faithfulness at every MLL formula.  Let \(\eta\) be a logical element and \(\eta'\) the Chu denotation of its extracted net.  The induction on the level of a formula ends by asserting that Rule~\(\ruleD\) is injective, hence that \(\eta=\eta'\).  Under the standing separability identification, this requires contextual linear distributivity to reflect row equality on logical elements (Proposition~\ref{rem:open-problem-equivalents}\ (iii)).  For individual Chu points, this reflection of row equality can fail (Example~\ref{ex:ld-row-cancellation}), whereas the required cancellation property on logical elements remains unproved and unrefuted.  Thus the general conference claim is unsupported by its argument.  It is equivalent to an affirmative answer to Open Problem~\ref{oprob:coh-observational-vs-separability} at every formula (Proposition~\ref{rem:open-problem-equivalents}\ (i)).  The results established here do not use that cancellation property.

The present article develops in full a number of steps that the conference version took more briefly, among them the switching argument for the linear-distributivity consequents (Lemma~\ref{lemma:ldcs-pns-implies-lda-pn}), the transport of the extracted linking along linear distributivity (Lemma~\ref{lem:extraction-along-rules}), the independence of the denotation from the chosen sequentialization (Lemma~\ref{lem:sequentialization-independence}), the all-or-nothing character of mix (Proposition~\ref{prop:mix-all-or-none}), the relativization of Tan's extraction to coherence spaces with nonempty webs (Lemma~\ref{lem:tan-nonempty-extraction}), and the passage of a logical element from the coherence-space image to arbitrary Chu interpretations at semisimple formulas (Proposition~\ref{prop:spreading}). It adds an explicit general proof of faithfulness (Section~\ref{sec:faithfulness}, Theorem~\ref{thm:chu-faithfulness}). The definition of level is also restated so that the induction is well founded on it.

\section{Background}
\label{sec:background}
In \cite{Gir87} J.-Y. Girard introduced linear logic, famously calling it a ``logic behind logic,'' after obtaining it by ``the dumping of structural rules'' in the study of classical and intuitionistic logic.  It has since become an object of study in its own right.  Understanding linear logic requires an answer to what it describes or models, and many models have been proposed to that end.  Full completeness asks not only whether every semantically valid formula is provable, but whether every semantic proof satisfying the model's chosen admissibility or uniformity condition is denoted by a syntactic proof; one may ask further that distinct proofs have distinct interpretations (faithfulness).  Models with the first property have been called {\em fully complete} models after \cite{AJ92}, and many are now known. Girard's own answer of coherence spaces as a model of linearity is fully complete, for non-trivial dinatural transformations, for an axiomatization that includes the mix rule \cite[Corollary~2.3.9]{Aud97}.  Similarly, Blass \cite{Bla92} initiated a line of inquiry that Abramsky and Jagadeesan \cite{AJ92} pursued to model linearity with games. Hyland and Ong \cite{HO93} refined that result to fit Girard's original (mix-free) axiomatization.  Although each of these full completeness results is significant, the models behind these early attempts were chosen largely for their fit with linear logic rather than for independent mathematical interest.

In subsequent work, Tan \cite{Aud97} used compact closed base categories or subcategories \cite{KL80} in her full completeness arguments.  Examples include sets and relations and finite-dimensional vector spaces, structures of independent mathematical interest.  Double glueing constructs the $\ast$-autonomous models from the chosen base categories.  These lines of research used {\em dinatural transformations} as the proof semantics of choice; dinaturality is the standard generalization of naturality for transformations between functors of mixed variance.

The category $\Chutwo$ comes from the work of Michael Barr \cite{Bar79} and Chu \cite{Chu79, Bar91a}.  The general Chu construction produces a $\ast$-autonomous category from an autonomous category.  The instance $\Chutwo$ has also been studied as a semantics for concurrency, beginning with work of Vaughan Pratt and Vineet Gupta \cite{GP93,Pr95d,Gup94}.

Beyond concurrency, the categories $\Chuk$ have been investigated as a framework for representing quantum and classical systems \cite{Abr12}. They have also been studied in algebraic geometry \cite{GT07} and in the semantic theory of information \cite{BS97}.  We defer a fuller consideration to Section~\ref{sec:chu-use-cases}.

\section{Full completeness}\label{sec:full-completeness-survey}

Ordinary completeness of an axiom system reconciles the syntax and semantics of {\em truth} by promising a finite syntactic justification for every semantically valid theorem.  Full completeness similarly reconciles the syntax and semantics of {\em proof}: every semantic proof satisfying the model's chosen admissibility or uniformity condition must be the interpretation of a finite syntactic derivation.  When these semantic proofs form a category, full completeness says that the interpretation functor from the syntactic proof category is full.\footnote{For an introduction, see Blute and Scott's \textit{Category Theory for Linear Logicians} \cite{Blu04}.}

The conventional semantic justification for theorems is {\em truth invariance} under all admissible value assignments of the parameters of the theorem, possibly subject to given axioms.  In categorical and related semantics of constructive proof, one instead imposes an admissibility or uniformity condition on semantic proofs themselves.  Examples include natural and dinatural transformations \cite{LS86,BS96a}, invariance under logical relations \cite{Plo80}, suitable game strategies \cite{AJ92,HO93}, and uniformity along embeddings \cite{Loa94}.  Such conditions require proofs to behave uniformly under the model's admissible transformations of their parameters.  Naturality may therefore be read as a proof-theoretic analogue of truth invariance.

The interpretation of natural transformations as constructive proofs is suggested by the Curry--Howard interpretation of types as propositions.  This interpretation is motivated in part by a striking phenomenon: every type that has at least one such semantic proof corresponds to a theorem when types are read as propositions.  For example, when $A$ and $B$ are type variables ranging over kindred objects such as sets or vector spaces, the projection from $A\times B$ to $A$, a natural transformation in the respective category of those objects, can be understood as witnessing the validity of the proposition $A\land B\supset A$.  The correspondences between conjunction $A\land B$ and product $A\times B$, and implication $A\supset B$ and function space $A\to B$, are prominent features of the Curry--Howard isomorphism.

Viewing an object $\A$ as comprising all admissible evidence for the corresponding proposition $A$ brings out the constructive quality of transformations-as-proofs.  The projection from $A\times B$ to $A$ can then be understood as a method for constructing evidence $a$ for $\A$ from evidence $(a,b)$ for $\A\land \B$ by discarding $b$.

The two subsections that follow trace the development of the literature on fully complete models for multiplicative linear logic.

\subsection{Fully Complete Models for MLL in the Literature}\label{subsec:full-complete-models}

Lafont and Streicher \cite{LS91} initiated a line of inquiry using \Chu\ spaces, seen as games, as a model for linear logic in \textit{Games Semantics for Linear Logic}.  They abstracted properties of vector spaces over a field to arrive at \Chuk over a fixed alphabet \(\Kalphabet\), thereby relating games, Chu spaces, and linear logic.

Blass \cite{Bla92} continued such explorations by examining linear logic with weakening, i.e.\ affine logic, and proved soundness and additive completeness.  The result fell short of multiplicative completeness.  For binary MLL, where each variable occurs exactly once with each polarity, Blass showed that validity of a multiplicative formula in the game semantics coincides with its being a binary classical propositional tautology when multiplicative connectives are interpreted as their classical counterparts.

Abramsky and Jagadeesan introduced \emph{full} completeness in \textit{Games and Full Completeness for Multiplicative Linear Logic} \cite{AJ92}.  For a model validating mix (equivalently, in which $A\otimes B \vdash A \parr B$ is valid), they established a correspondence between proof nets and their semantic interpretations, rather than collapsing all proofs of a valid statement onto a single denotation.

In the games of Abramsky and Jagadeesan \cite{AJ92}, given a sequent $\Gamma \vdash \Lambda$, winning strategies for the $\Gamma$ game can be translated into winning strategies of the game denoted by $\Lambda$ exactly when the sequent is valid. $A\otimes B \vdash A\parr B$ is valid in the model, as the rules of the $\otimes$ and $\parr$ games are such that they permit the Player to choose all her counter moves from just one of the two games, i.e.\ either from just $A$ alone or from $B$ alone, in every move in each instance of a fully played game.  Hyland and Ong \cite{HO93} extended the results of Abramsky and Jagadeesan \cite{AJ92} to exclude the mix rule by introducing a notion of fair games, which constrain this translation of winning strategies to be ``fair'' by requiring, in this case for example, the Player to choose moves from both games.

Loader \cite{Loa94} considered the category of totality spaces and embeddings and showed that any uniform total element in an MLL formula $F$ interpreted over totality spaces is the interpretation of a cut-free MLL+mix proof.

Blute and Scott \cite{BS96a} considered actions of the additive group of integers on a category of vector spaces equipped with linear topologies, whose maps are linear continuous morphisms, to provide a full completeness model for MLL+mix. They associate with a sequent of MLL a vector space of dinatural transformations which has denotations of MLL+mix proofs as its basis.

Closely related is the Hopf-algebraic extension of linear L\"auchli semantics by Blute and Scott \cite{BS96b}, who prove full completeness for the multiplicative fragment of Yetter's cyclic linear logic (CyLL) with mix. Their semantics interprets proofs as dinatural transformations on topological vector spaces, equivariant under actions of the shuffle Hopf algebra. In this sense, it gives a noncommutative analog of their earlier MLL+mix full-completeness theorem, replacing uniformity under actions of the additive group of integers $\mathbb{Z}$ by the corresponding Hopf-algebraic notion of uniformity.

Audrey Tan \cite{Aud97} presented a family of full completeness results for MLL that shared the subsequently widely used ``double glueing'' constructions, which lift a suitably chosen underlying compact closed category to the $\ast$-autonomous category of interest.

For \Chutwo, we prove that the coherence-space observations of the logical elements of an MLL formula are exactly the coherence-space denotations of its cut-free proof nets (Theorem~\ref{thm:main-via-coh}).  At semisimple formulas the interpretation is fully complete and faithful (Theorems~\ref{thm:semsim-fc} and~\ref{thm:chu-faithfulness}): every logical element is, up to separability, the Chu denotation of a unique cut-free proof net.

Abramsky and Melli\`es \cite{Abr99} introduced concurrent games that treat concurrency as a primitive rather than simulating it by interleaving, and gave the first fully complete model for Multiplicative-Additive Linear Logic (MALL).

Hasegawa \cite{Has99} uses a glueing construction, including a variation of Tan's double glueing construction \cite{Aud97} on $*$-autonomous categories, to give categorical models of various fragments of linear logic including MLL; his full completeness results concern translations between linear type theories, such as the translation from multiplicative intuitionistic linear logic to MLL \cite[Theorems~5.2 and~5.3]{Has99}, rather than a model of MLL.

Haghverdi \cite{Hag00} gave a fully complete model for MLL+mix based on Manes and Arbib's partially additive categories \cite{MA86} and Tan's double glueing construction \cite{Aud97}.

Hamano \cite{Ham01} extended the work of Blute and Scott \cite{BS96a} and proved full completeness for MLL with mix using topologized vector spaces as the categorical model, interpreting proofs as $\mathbf{Z}$-invariant morphisms, dropping the dinaturality requirement and permitting interpretation of the cut rule, and preserving semantics under cut-elimination reductions. Separately, Hamano proved a full completeness theorem for MLL without mix, stated for binary sequents \cite{Ham00}, interpreting proofs as dinatural transformations in the category of reflexive topological abelian groups.

Dominic Hughes \cite{Hug03} made precise the long-noted analogy between the Chu construction and the Hyland--Tan double glueing construction $G$ \cite{Aud97}: he exhibited a full monoidal embedding of the biextensional Chu spaces over \(\Kalphabet\) into \(G(\Rel^{\Kalphabet})\), and, via an intensional variant \(IG\) that records multiplicities by multisets, a full monoidal embedding of all Chu spaces over \(\Kalphabet\) into \(IG(\Rel^{\Kalphabet})\), the two related by a biextensional collapse \(IG\to G\).

Melli\`es \cite{Mell05} developed asynchronous games, with a notion of homotopy identifying plays that differ only by a permutation of independent, concurrent moves.  He obtained a fully complete model for all of propositional linear logic, including the exponential modalities.

Ehrhard's hypercoherences arose from the study of sequentiality and strong stability \cite{Ehr93}.  In the MALL setting, their strongly stable morphisms exclude variants of Berry's Gustave function that ordinary coherence spaces admit and that furnish spurious morphisms obstructing full completeness \cite{gir99} \cite[Section~1.1]{Blu05}.  Blute, Hamano and Scott \cite{Blu05} use double glueing over hypercoherences to obtain a fully complete model of MALL.

Schalk and Steele \cite{SS15} extended Tan's work \cite{Aud97} by applying the double glueing construction to tensor-generated compact closed categories with finite biproducts to obtain fully complete models of MLL and MLL+mix.
\subsection{Continuing influence of full completeness semantics}\label{subsec:logicality-dinaturality-recent}
Recent program semantics reuses several devices from full-completeness arguments: double glueing, concurrent games, dinaturality and logical relations.

Hamano \cite{Ham26} lifts the free exponential through the Hyland--Schalk orthogonality construction \cite{HS03} under reciprocity and distributivity conditions.  For s-finite transition kernels, this yields a measure-theoretic model containing probabilistic coherence spaces as a full subcategory on countable measurable spaces.

Clairambault \cite{Cla23} traces Abramsky--Melli\`es concurrent games from their solution of Blass non-associativity to positional and causal games on event structures, including uses beyond full completeness.

Goncharov et al.\ model pointed higher-order GSOS laws as dinatural transformations and prove a compositionality theorem covering the SKI and \(\lambda\)-calculi \cite{GMSTU23}.  Their subsequent treatment identifies logical predicates as coalgebraic invariants on mixed-variance functors and develops locally maximal refinements and induction-up-to techniques \cite{GSSTU24}.

Laird uses type-derived liveness graphs as arenas and identifies strategies with dinatural transformations relative to canonical copycat coercions, giving a semantics of bounded polymorphism \cite{Lai23a}.  A separate account uses dinaturality to combine two bounded-quantifier rules in a system with minimal types and decidable typechecking \cite{Lai23b}.

Because dinatural transformations need not compose, cut already raises a compositionality problem in the earlier linear-logic treatments \cite{GSS92,blu93}.  McCusker and Santamaria give a semantic proof of Petri\'c's graph-acyclicity criterion for vertical composition and define horizontal composition, proving it associative and unital; this models substitution \cite{MS21}.

Our logicality condition likewise filters semantic families by relation preservation.  Plotkin used higher-type relations to characterize \(\lambda\)-definability \cite{Plo80}; here the families are MLL transformations and the tests are binary Chu relations.  Sterling and Harper prove a phase-sensitive abstraction theorem using proof-relevant parametricity structures \cite{SH21}.  Dagnino and Gavazzo prove a fibrational fundamental lemma for operational logical relations, including pure and effectful differential relations \cite{DG24}.

\section{Related work involving Chu spaces}\label{sec:chu-use-cases}
Chu spaces have also been studied in several areas beyond linear-logic semantics.

The category \Chutwo has been investigated extensively as a model of concurrency by Vaughan Pratt and collaborators.  Early papers include \cite{GP93,Gup94,Pr95d}.

Pratt \cite{Pr03b} develops the concurrency model further; points of the Chu spaces are events, and the alphabet represents the possible states of an event.  In \Chutwo the alphabet comprises an initial and a final state; in \Chufour a \emph{transition} state and a \emph{cancelled} state are added to the alphabet, resulting in a concurrency model. By expanding the alphabet beyond two letters Pratt and subsequent researchers are able to model concurrency semantics more finely.

Ivanov \cite{Iva08} presents an efficient approach to formal verification of hardware by automatically generating a Chu space model from a Verilog specification.  The model uses \Chuthree, whose alphabet represents the before, transition and after states of an event.

Du, Xing and Zhou use a process algebra of Chu spaces to model concurrent behaviors, including exception handling and synchronization, and work in \Chufive \cite[Section~2]{DXZ10}, extending the transition and cancelled states of \cite{Pr03b} by adding a fifth state to denote unsuccessful termination.  They use this model in a research program for formal analysis of BPEL \cite{WSBPEL07}, an enterprise standard for web services orchestration \cite{DXZ09,DXZ09b}. They further extend their work to general concurrent programs in \cite{DXZ10} via a new concurrent programming language and a corresponding Chu spaces specification language (CSL) to support verification.

Chu spaces also serve as a model of games: Vannucci \cite{Van07} affirms the universality of $\Chutwo$ to represent many game formats, including games with imperfect information and multi-player games with coalition formation.

In \textit{Information Flow: The Logic of Distributed Systems} \cite{BS97}, Jon Barwise and Jerry Seligman proposed using Chu spaces to model information structures.  They developed channel theory, a qualitative counterpart to Shannon's ``quantitative'' information theory \cite{Sha48}, and substantially formalized a program initiated by Dretske \cite{Dre81} on the semantic theory of information.  Johan van Benthem \cite{Be00} analyzed Chu transforms in terms of information flowing across them, while Fields and Glazebrook \cite{FG19} construct a category-theoretic description of human visual object identification in terms of Chu spaces, simplicial complexes and other structures.

Giuli and Tholen \cite{GT07} explore and extend the link between Chu spaces and algebraic geometry by studying the general Chu construction of \cite{Chu79}.

Samson Abramsky uses Chu spaces to represent physical systems. He gives technical results on the full and faithful representation of quantum systems and their symmetries by Chu spaces and Chu morphisms, respectively, and argues for Chu spaces as a uniform framework for representing both quantum and classical systems \cite{Abr12}.

\section{Outline of the proof}\label{sec:outline-of-proof}

We outline the proof of observational full completeness and faithfulness for the logicality semantics in $\Chu$, and the resulting bijection of Theorem~\ref{thm:bijection}.

Section~\ref{sec:chu-linear-logic} introduces linear logic and the $\Chu$ categories.  Section~\ref{sec:categorical-semantics} defines logical transformations and proves soundness.

Our argument for \Chutwo proceeds by first establishing full completeness for {\em semisimple} formulas (pars of tensors of literals) and then extending the extraction argument to arbitrary formulas.  After relating coherence spaces to their embeddings in Chu in Section~\ref{sec:coh-spaces-chu-embedding}, Section~\ref{sec:semisimple-full-completeness} starts with a semisimple formula $A$ and associates a mix proof net $\pi$ with every Chu logical element $\eta$ of $A$.  We pull $\eta$ back along the Lafont--Streicher embedding $\lsemb:\Coh\to\Chu$ \cite{LS91} to obtain a dinatural $\hat{\eta}$, and extract $\pi$ using full completeness for MLL with mix \cite{Aud97}.  Because this first step may use mix, we next construct relations that track each propositional variable through positive and negative occurrences, and use a parity argument in a self-dual Chu space to show directly that every switching of the extracted net is connected.  The same variable-indexed lifting machinery developed for the connectedness argument then shows that two logical elements of a semisimple formula that agree up to separability on the \(\lsemb\) image agree up to separability at every tuple of Chu spaces (Proposition~\ref{prop:spreading}).  Since $\eta$ and the Chu denotation of $\pi$ agree on that image (Proposition~\ref{prop:agreement-on-coh-image}), these steps yield semisimple full completeness (Theorem~\ref{thm:semsim-fc}).

For arbitrary formulas we do not attempt to identify \(\eta\) with a proof-net denotation on all of \(\Chu\).  Instead Section~\ref{sec:full-completeness-at-higher-types} uses induction on the level of a formula to show that the mix proof net extracted from any logical element through \(\Coh\) is already mix-free (Lemma~\ref{lem:extracted-net-mix-free}).  The induction rests on the fact that linear distributivity preserves the extracted linking, which can be read off from its token action in \(\Coh\).  This yields the exact-image theorem (Theorem~\ref{thm:main-via-coh}) and observational full completeness (Theorem~\ref{thm:observational-fc}).  The only results from Section~\ref{sec:semisimple-full-completeness} needed for observational full completeness and faithfulness in Sections~\ref{sec:full-completeness-at-higher-types} and~\ref{sec:faithfulness} are the extraction of the mix proof net and the connectedness argument (Lemma~\ref{lem:logical-mix-net-connected}), which supplies the base case for the level induction.  These results do not use semisimple full completeness; Proposition~\ref{rem:open-problem-equivalents} also uses Proposition~\ref{prop:spreading} and Corollary~\ref{rem:semisimple-quotient-trivial}.

The comparison between Chu denotations and their coherence-space counterparts commutes with the proof rules.  This compatibility is used both in the level induction and to show that the Chu semantics is faithful in Section~\ref{sec:faithfulness} (Theorem~\ref{thm:chu-faithfulness}).  Section~\ref{sec:faithfulness} also records the bijection of Theorem~\ref{thm:bijection} between cut-free proof nets and logical elements modulo coherence-space observational equality; it follows from Theorem~\ref{thm:observational-fc}, whose uniqueness clause gives injectivity.  Whether this equality coincides with equality up to separability on the logical elements of every formula is Open Problem~\ref{oprob:coh-observational-vs-separability}.  The roadmap is presented below in table form for convenience. 

\begingroup
\small
\setlength{\parindent}{0pt}
\setlength{\tabcolsep}{4pt}
\setlength{\LTleft}{0pt}
\setlength{\LTright}{0pt plus 1fill}
\setlength{\LTpre}{6pt}
\setlength{\LTpost}{6pt}
\renewcommand{\arraystretch}{1.10}
\renewcommand{\Chu}{\mathbf{Chu}}
\renewcommand{\Coh}{\mathbf{Coh}}
\newcommand{\LS}{\mathrm{LS}}
\renewcommand{\llbracket}{\mathopen{[\mkern-3mu[}}
\renewcommand{\rrbracket}{\mathclose{]\mkern-3mu]}}
\newcommand{\den}[1]{\llbracket #1\rrbracket}
\newcommand{\where}[1]{\newline{\footnotesize #1}}
\par\medskip
{\large\bfseries Proof architecture: compact roadmap}\par
\begin{longtable}{@{}>{\raggedright\arraybackslash}p{0.17\linewidth}>{\raggedright\arraybackslash}p{\dimexpr0.595\linewidth-4\tabcolsep\relax}>{\raggedright\arraybackslash}p{0.235\linewidth}@{}}
\toprule
\textbf{Stage / result} & \textbf{Construction / mechanism} & \textbf{Key results and locations} \\
\midrule
\endfirsthead
\multicolumn{3}{@{}l@{}}{\textit{Proof architecture: compact roadmap (continued)}}\\[4pt]
\toprule
\textbf{Stage / result} & \textbf{Construction / mechanism} & \textbf{Key results and locations} \\
\midrule
\endhead
\midrule
\multicolumn{3}{r@{}}{\footnotesize Continued on next page}\\
\endfoot
\bottomrule
\endlastfoot
1.\ Soundness
& A cut-free, mix-free proof net $\pi$ has a well-defined logical Chu denotation $\den{\pi}^{\Chu}$ that is independent of sequentialization.
& Theorem~\ref{th:soundness}; Lemma~\ref{lem:sequentialization-independence}\where{\S\S\ref{subsec:soundness}--\ref{subsec:proof-net-denotation}} \\
\addlinespace[3pt]
2.\ $\Coh$ observation
& Restrict an arbitrary logical element $\eta:1\to F$ to Lafont--Streicher tuples and apply the hat map. The resulting family $\widehat\eta$ is dinatural on the category $\Coh^n$ of coherence-space tuples.
& Definition~\ref{defn:hatmap}; Lemma~\ref{lem:lt-in-ls-embedding-dinat}\where{\S\S\ref{subsec:lscoh-coh}, \ref{sec:mix-proof-nets-via-Coh}} \\
\addlinespace[3pt]
3.\ Link extraction
& Logicality makes $\widehat\eta$ nonempty at tuples with nonempty webs. Tan extraction gives the unique MLL+mix net $\pi_\eta=(F,\Lambda_\eta)$ with $\widehat\eta=\den{\pi_\eta}^{\Coh}$ at every coherence-space tuple.
& Lemmas~\ref{lem:hat-eta-nontrivial}--\ref{lem:tan-nonempty-extraction}; Definition~\ref{pi-in-coh}\where{\S\ref{subsec:Tan-logicality-role}} \\
\addlinespace[3pt]
4.\ Connectedness:\newline semisimple $F$
& Variable-indexed incidence lifting and a parity test in a self-dual Chu space prove the extracted net connected under every switching. It is therefore already mix-free.
& Lemma~\ref{lem:logical-mix-net-connected}\where{\S\ref{subsec:incidence-lifting-connectedness}} \\
\addlinespace[3pt]
5a.\ Full completeness:\newline semisimple $F$
& Agreement between $\eta$ and $\den{\pi_\eta}^{\Chu}$ on the $\LS$ image spreads to every Chu tuple. Thus $\eta=\den{\pi_\eta}^{\Chu}$ holds, and observational equality coincides with equality up to separability.
& Propositions~\ref{prop:agreement-on-coh-image}, \ref{prop:spreading};\newline Theorem~\ref{thm:semsim-fc}; Corollary~\ref{rem:semisimple-quotient-trivial}\where{\S\S\ref{subsec:agreement-on-coh-image}--\ref{sec:mix-refutation}} \\
\addlinespace[3pt]
5b.\ Connectedness:\newline arbitrary $F$
& Rule maps transport the extracted linking $\Lambda_\eta$. Induction on $\mathrm{level}(F)$ uses both linear-distributivity consequents and the connectedness result in stage 4 to prove $\pi_\eta$ mix-free; it does not require stage 5a.
& Lemmas~\ref{lemma:ldcs-pns-implies-lda-pn}, \ref{lem:extraction-along-rules}--\ref{lem:extracted-net-mix-free}\where{\S\ref{sec:full-completeness-at-higher-types}} \\
\addlinespace[3pt]
6.\ Observational full\newline completeness:\newline arbitrary $F$
& The exact-image theorem and the Chu--$\Coh$ comparison give $\eta\equiv_{\Coh}\den{\pi_\eta}^{\Chu}$ with $\pi_\eta$ the unique cut-free proof net having this observation.
& Lemma~\ref{lem:cross}; Theorems~\ref{thm:main-via-coh}--\ref{thm:observational-fc}\where{\S\ref{sec:full-completeness-at-higher-types}} \\
\addlinespace[3pt]
7.\ Faithfulness:\newline arbitrary $F$
& Distinct cut-free proof nets have different coherence-space observations, hence different Chu denotations, even up to separability. They remain distinct after the observational quotient.
& Theorem~\ref{thm:chu-faithfulness}; Remark~\ref{rem:faithfulness-modulo-coh}\where{\S\ref{sec:faithfulness}} \\
\addlinespace[3pt]
8.\ Observational\newline bijection:\newline arbitrary $F$
& The assignment $\pi\mapsto[\den{\pi}^{\Chu}]_{\equiv_{\Coh}}$ is a bijection between cut-free proof nets of $F$ and logical elements $1\to F$ modulo $\equiv_{\Coh}$. Its injectivity follows from uniqueness in stage 6.
& Theorem~\ref{thm:bijection} (using Theorem~\ref{thm:observational-fc})\where{\S\ref{sec:faithfulness}; uniqueness in \S\ref{sec:full-completeness-at-higher-types}} \\
\addlinespace[3pt]
9.\ Open boundary:\newline arbitrary $F$
& For logical elements, does $\eta\equiv_{\Coh}\theta$ imply equal rows at every Chu tuple? This is equivalent to full completeness without the observational quotient. Example~\ref{ex:ld-row-cancellation} concerns individual points and leaves this question open.
& Open Problem~\ref{oprob:coh-observational-vs-separability};\newline Proposition~\ref{rem:open-problem-equivalents}; Example~\ref{ex:ld-row-cancellation}\where{\S\ref{sec:full-completeness-at-higher-types}} \\
\end{longtable}
{\footnotesize
\textbf{Scope and notation.}
$F$ is a unit-free multiplicative linear logic formula in $n$ propositional variables; $\Chu=\Chu_{\mathbf2}$; $\LS:\Coh\to\Chu$ is the Lafont--Streicher embedding.
Equality of logical elements means equality up to separability. The relation $\eta\equiv_{\Coh}\theta$ means $\widehat\eta=\widehat\theta$.
}
\par\medskip
\endgroup

\section{Chu categories and linear logic} \label{sec:chu-linear-logic}
We define the \Chu~categories, our domain of choice to confer semantics on MLL. We present the logic itself in the form of a Hilbert-style axiomatization, and introduce its proof theory subsequently.
\subsection{Notation}\label{subsec:notation}
$P,Q,P_i,\ldots$ denote propositional variables, and $L,L_i,\ldots$ denote literals, i.e.\ formulas of the form $P_i$ or $P_i\perp$.  The letters $A,B,C,F,G,H,\ldots$ denote MLL formulas; when a formula is interpreted semantically, the same letter may also denote the corresponding MLL operation.  The letters $\A,\B,\CC,\ldots$ denote \Chu~objects, and $\mathsf{C},\mathsf{D},\ldots$ denote categories.

\subsection{The Chu categories}

A \defn{Chu space} $\A=(A,r,X)$ over an arbitrary set $K$ (the \emph{alphabet}) is a set $A$ of \defn{points}, a set $X$ of \defn{states}, and a function $r:A\times X\to K$, called the \defn{matrix} of $\A$.  For each point $a$ the \defn{$a\upth$ row} of $\A$ is $r(a,-):X\to K$, and for each state $x$ the \defn{$x\upth$ column} of $\A$ is $r(-,x):A\to K$.

A Chu space $\A$ is \defn{biextensional} if it has no repeated columns
and no repeated rows.  The \defn{biextensional collapse}
of a Chu space is the result of identifying repeated rows and columns.

A \defn{Chu transform} $(f,g):(A,r,X)\to (B,s,Y)$ is a pair of functions $f:A\to B$ and $g:Y\to X$ satisfying the \defn{adjointness condition} $s(f(a),y)=r(a,g(y))$ for all $a$ in $A$ and $y$ in $Y$.

The category \(\Chu_{\Kalphabet}\) has as objects Chu spaces over \(\Kalphabet\) and as morphisms Chu transforms composing via $(f',g')(f,g)=(f'f,gg')$.

It will sometimes be convenient to write $A$ and $X$ as $\A\+$ and $\A\-$, and Chu transforms $\phi$ as $(\phi\+,\phi\-)$.  We also adopt the notation $a\cdot x$ for $r(a,x)$ when $r$ can be deduced easily from context.

The dual or \defn{perp} $\A\perp$ of $\A=(A,r,X)$ is $(X,r\con,A)$ where $r\con(x,a)=r(a,x)$. On morphisms $(f,g):\A\to\B$, define $(f,g)\perp=(g,f):\B\perp\to\A\perp$.

Linear negation is involutive: $\A\pperp=\A$ and $(f,g)\pperp=(f,g)$.

The \defn{tensor product} $\A\otimes\B$ of $\A=(A,r,X)$ and $\B=(B,s,Y)$ is $(A\times B,t,\tstates)$ where $\tstates\subseteq Y^A\times X^B$ is the set of all pairs $(h,k)$ of functions $h:A\to Y$, $k:B\to X$ for which $s(b,h(a))=r(a,k(b))$ for all $a\in A$ and $b\in B$, and \(t:(A\times B)\times \tstates\to \Kalphabet\) is given by $t((a,b),(h,k))=s(b,h(a))$ (= $r(a,k(b))$).

Given $(f,g):\A\to\B$ and $(f',g'):\A'\to\B'$ define $(f,g)\otimes(f',g'):\A\otimes\A'~\to~\B\otimes\B'$ on points by $(a,a')\mapsto(f(a),f'(a'))$, and on states by $(h:B\to Y',k:B'\to Y)\mapsto (g'hf:A\to X',gkf':A'\to X)$.

Tensor is commutative and associative up to coherent isomorphism. $\A\oimp\B$ abbreviates $(\A\otimes\B\perp)\perp$ and $\A\parr\B$ abbreviates $(\A\perp\otimes\B\perp)\perp$.

The \defn{tensor unit} \(1\) is \((\{\ast\},u,\Kalphabet)\), where \(u(\ast,k)=k\); equivalently it is the single row listing all of \(\Kalphabet\).  Its dual \(1\perp\) is denoted \(\bot\). Chu transforms $1\to\A$ correspond to points $a\in\A\+$ of $\A$, since the reverse map on states is fully determined.

These operations make \(\Chu_{\Kalphabet}\) a \(\ast\)-autonomous category \cite{Bar79}. Our results are for \(\Kalphabet=\mathbf{2}=\{0,1\}\), and we henceforth abbreviate $\Chu_{\mathbf{2}}$, the category \Chutwo\ of the introduction, to $\Chu$.

A morphism \(f:\oneop\to\A\) selects the point \(a=f^+(\ast)\). Adjointness then determines its backward map: \(f^-(x)=a\cdot x\) for every state \(x\) of \(\A\). Thus such a morphism records a point together with its row.

The following identification is in force throughout.
\begin{conv}[Identification up to separability]\label{conv:separability}
We identify two families of morphisms \(\eta,\theta:\oneop\to F\) when their selected points \(\eta_{\vecA}^+(\ast)\) and \(\theta_{\vecA}^+(\ast)\) have equal rows for every tuple \(\vecA\) of Chu spaces. This is the equality meant below unless otherwise specified, and is called the \defn{standing identification}.
\end{conv}

Section~\ref{sec:semisimple-full-completeness} introduces a second, a priori coarser identification, coherence-space observational equality (Definition~\ref{defn:coh-observational-equality}), in which the general result of Section~\ref{sec:full-completeness-at-higher-types} is stated.

\begin{rem}[On units]\label{rem:units}
Although \Chuk has multiplicative units, the logical language and proof system considered below are unit-free.  Accordingly, throughout the paper \emph{MLL} means unit-free MLL.  In \Chutwo there are two Chu morphisms \1 $\to$ \(\bot\) (the two points $0,1$ of \(\bot\)), while ordinary MLL has no proof of \(\bot\).  Hence \Chutwo is not a fully complete semantics for unitful MLL.
\end{rem}

\subsection{Linear logic}\label{linear-logic-definition}

This section defines a Hilbert-style axiomatization of multiplicative linear logic (MLL) convenient for our main result.  The language of MLL comprises finite formulas built up from literals (each literal is a propositional variable $P$ or its negation $P\perp$) using connectives {\em tensor} $A\otimes B$ and {\em par} $A\parr B$:
\[
    A,B ::= P \mid P\perp \mid A\otimes B \mid A\parr B.
\]
We expand the abbreviations $(A\otimes B)\perp$ to $A\perp\parr B\perp$ and $(A\parr B)\perp$ to $A\perp\otimes B\perp$ (De~Morgan duality), $A\oimp B$ to $A\perp\parr B$, $A\pperp$ to $A$, and $A\otimes B\otimes C$ to $(A\otimes B)\otimes C$.

We axiomatize MLL with one axiom schema together with rules for associativity, commutativity, and linear or weak distributivity as follows.

\[\begin{array}{l@{\hspace{.1in}}rcl@{\hspace{.1in}}l@{\hspace{.5em}}l}
        \multicolumn{6}{c}{\textbf{System~S}} \\[2.5ex]
        \ruleT_n  & \multicolumn{3}{c}{(L_1\perp\parr
        L_1)\otimes\ldots\otimes(L_n\perp\parr L_n),~~ n\ge1}                                     \\
        \ruleA    & (A\otimes B)\otimes C             & \vdash             & A\otimes(B\otimes C) \\
        \ruleApar & (A\parr B)\parr C                 & \vdash             & A\parr(B\parr C)     \\
        \ruleC    & A\otimes B                        & \vdash             & B\otimes A           \\
        \ruleCpar & A\parr B                          & \vdash             & B\parr A             \\
        \ruleD    & (A\parr B)\otimes C               & \vdash             & A\parr(B\otimes C)   \\
        \ruleE    & A\otimes B                        & \vdash             & A'\otimes B' & \rdelim\}{2}{*} & \multirow{2}{*}{when $A\vdash A'$ and $B\vdash B'$}         \\
        \ruleEpar & A\parr B                          & \vdash             & A'\parr B' & &           \\
    \end{array}\]\vspace{1.5ex}

In the axiom schema $\ruleT_n$, each $L_i$ is a literal, so $L_i$ is either $P_j$ or $P_j\perp$ for some propositional variable $P_j$.  As in Pratt's system S1 \cite[\S5.1]{Pr99}, which differs from System~S only in allowing any bracketing of the axiom (equivalent by associativity), derivability $\vdash$ is the reflexive and transitive closure of the rule instances; in particular every formula has an identity derivation, so Rules $\ruleE$ and $\ruleEpar$ can leave one side unchanged.

Rules $\ruleE$ and $\ruleEpar$ allow the other rules to be applied not only to whole formulas but to their subformulas: they form the congruence closure of derivability under tensor and par contexts (under the side conditions $A\vdash A'$ and $B\vdash B'$ shown above).  Only the commutativity rules permute literal positions.  When a rule is applied inside a tensor or par context, the linking on the whole formula is obtained by applying the rule's induced bijection on literal occurrences inside the affected subformula and leaving all other links fixed.

The associativity and commutativity rules are written one-directionally for economy; their converses are derivable, and with Rule~\(\ruleD\) plus this closure under tensor and par contexts this is the standard unit-free weakly distributive presentation of MLL \cite{CS,BCST96}.

\subsection{MLL proof theory basics}\label{subsec:proof-theory-basics}

The proof theory of MLL has the foundational concepts of proof structures and proof nets. Proof nets are a graphical representation of proofs that identifies proofs differing only in inessential orderings of deduction-rule applications.  We present the definitional data around proof structures and proof nets.

\begin{definition} A \defn{linking} on an MLL formula is a function
$\Lambda$ on the positions $\{1,2,\ldots,m\}$ of its $m$ literal occurrences (counted from the left starting from 1) with the properties that, for $1\le i\le m$, (a) $\Lambda(\Lambda(i))=i$, and (b) the literals occurring at positions $i$ and $\Lambda(i)$ are the same variable with opposite polarities.  In particular (b) forces $\Lambda(i)\neq i$, so $\Lambda$ is a fixed-point-free involution, a perfect matching of the $m$ occurrences into opposite-polarity pairs of the same variable; a formula admitting no such matching (for instance one with an odd number of literal occurrences, or a literal with no opposite-polarity counterpart) therefore has no linking.  We say that the literals at $i$ and $\Lambda(i)$ are connected by a \defn{link}, which we view as an edge of an undirected graph.

A \defn{proof structure} is a pair $(A,\Lambda)$ where $\Lambda$ is a linking on formula $A$.

A \defn{proof net} is a proof structure $(A,\Lambda)$ arising as a derivation in System S as follows.  At the start of the derivation, the instance of axiom $\ruleT$ is made a proof structure with the linking $\Lambda$ defined for $1\le i\le n$ as $\Lambda(2i-1)=2i$, $\Lambda(2i)=2i-1$, thereby pairing up the two literals of the $i$-th factor $L_i\perp\parr L_i$.  All subsequent steps $A\vdash B$ of the proof assign the linking on $A$ to $B$, except for rules $\ruleC$ and $\ruleCpar$, which transform $(A,\Lambda)$ to $(A',\Lambda')$ by modifying $\Lambda$ to reflect the new positions of the literal occurrences in the two interchanged formulas while leaving the rest of $\Lambda$ unchanged. (Rules $\ruleA$, $\ruleApar$, and $\ruleD$ preserve the left-to-right order of the literal occurrences, hence the position indices and $\Lambda$; only the commutativity rules reorder occurrences and so re-index $\Lambda$.)
\end{definition}

When all $n$ pairs of $P_i$'s of a theorem are distinct, it is easy to see that the theorem has a unique proof net.  However, repetitions of $P_i$'s, as in $(P\oimp P)\otimes (P\oimp P)$, raise the possibility that a consequence such as $(P\otimes P)\oimp(P\otimes P)$ may have more than one proof net.  In this example, two matchings are possible, which may be understood as corresponding to the two theorems $(P\otimes Q)\oimp(P\otimes Q)$ and $(P\otimes Q)\oimp(Q\otimes P)$, in each of which $Q$ is then renamed to $P$.

Vincent Danos and Laurent Regnier \cite{DR} give the following characterization of proof nets:  Form the parse-tree of the theorem, regarded as an undirected graph, with each occurrence of $\otimes$ and $\parr$ labeling the root and internal vertices, and literals labeling the leaves.  Add one edge for every link, between the literals linked by the proof structure.  Now define a \defn{switching} of a proof structure to be a deletion of one of the two edges immediately under each $\parr$.  The main theorem of the Danos--Regnier paper is that a proof structure comes from a sequent-calculus proof of MLL if and only if every switching is a tree, that is, acyclic and connected.  For System~S this correspondence holds for each fixed linking \cite[Theorem~5.1]{Pr99}: a linking $\Lambda$ of $F$ arises from a System~S derivation of $F$, that is, $(F,\Lambda)$ is a proof net, if and only if every switching of $(F,\Lambda)$ is a tree.  It follows from the Danos--Regnier theorem by the standard translation between the two systems: each rule of System~S preserves the property that every switching is a tree, and a sequent-calculus proof of $\vdash\Gamma$ becomes a System~S derivation of the par of $\Gamma$ with the same linking, an axiom becoming a factor $L\perp\parr L$ of $\ruleT_n$, a par rule a re-association, an exchange a commutativity, and a tensor rule an application of Rule~$\ruleE$ in which the two sub-derivations act on the two blocks of factors of the axiom (rebracketed by Rule~$\ruleA$ as $\ruleT_k\otimes\ruleT_m$), followed by Rule~$\ruleD$ and commutativities.  For MLL with the mix rule $A\otimes B\vdash A\parr B$ the criterion, due to Fleury and Retor\'e \cite{FR94}, becomes that every switching be acyclic.

\subsection{The mix rule}
The extraction through coherence spaces initially gives an MLL+mix net (Definition~\ref{pi-in-coh}). For an MLL-provable formula, every such net is already mix-free. The following count explains why.

\begin{proposition} \label{prop:mix-all-or-none} If $F$ is an MLL formula with a mix-free derivation, all proofs of $F$ are mix-free.\end{proposition}

\begin{proof}
Write $p(A)$ and $t(A)$ for the numbers of occurrences of $\parr$ and of $\otimes$ in a formula $A$, and consider derivations in System~S extended by the mix rule $A\otimes B\vdash A\parr B$.  On every instance of $\ruleT_n$ we have $p-t-1=n-(n-1)-1=0$.  Identities and Rules $\ruleA$, $\ruleApar$, $\ruleC$, $\ruleCpar$ and $\ruleD$ leave $p$ and $t$ unchanged, each application of the mix rule raises $p-t$ by $2$, and the change made by a composite, or by Rule $\ruleE$ or $\ruleEpar$, is the sum of the changes made by the derivations it combines.  Hence a derivation of $F$ that applies mix $\mu$ times satisfies $p(F)-t(F)-1=2\mu$, so $\mu$ depends only on $F$; if $F$ has a mix-free derivation, then $\mu=0$ for every derivation of $F$, that is, no proof of $F$ uses mix.
\end{proof}

\section{Dinaturality and logicality} \label{sec:categorical-semantics}
An MLL formula is an expression built in negation-normal form from literals \(P_i,P_i\perp\) using tensor and par, with compound negations expanded by the De~Morgan conventions of Section~\ref{sec:chu-linear-logic}.  Such a formula of up to $n$ propositional variables defines an \defn{$n$-ary MLL operation} $Ob(\Chu)^n\to Ob(\Chu)$, where $Ob(\Chu)$ is the collection of objects of $\Chu$, by interpreting syntactic tensor $\tensor$ and perp $(-)\perp$ by the object part of their namesakes in $\Chu$.  More formally, given an MLL formula $F$ on propositional variables $P_1,\ldots,P_n$ we define the corresponding $n$-ary MLL operation $F:Ob(\Chu)^n\to Ob(\Chu)$ at $\vecA$ for $(\A_1,\ldots,\A_n)$ by induction as follows.
\[\begin{array}{rclrcl}
        P_i(\vecA)                & \!\!=\!\!       & \A_i \quad &
        (\!F\!\tensor\! G)(\vecA) & \!\!\!=\!\!\!\! &
        F(\vecA)\!\tensor\! G(\vecA)                               \\
        P_i\perp(\vecA)           & \!\!=\!\!       & \A_i\perp  &
        (\!F\parr G)(\vecA)       & \!\!\!=\!\!\!\! &
        F(\vecA)\parr G(\vecA)
    \end{array}\]

A \defn{transformation} $\tau:F\to G$ between $n$-ary MLL operations is a family of morphisms $\tau_{\vecA}:F(\vecA)\to G(\vecA)$ indexed by $n$-tuples $\vecA$ of Chu spaces.  We take the constant operation $\oneop:(\A_1,\ldots,\A_n)\mapsto 1$ to be an $n$-ary MLL operation, where $1$ is the tensor unit in $\Chu$, allowing us to work with {\em elements} $\eta_{\vecA}:\oneop\to F(\vecA)$.

In their role as interpretations of MLL proofs, there are far too many transformations for a full completeness result, most transformations being too specific to represent general-purpose constructions.  The usual criterion for a canonical choice of transformations is \emph{naturality}, but this is unavailable for mixed-variance MLL terms such as $\A\oimp\A$ because there is no obvious extension of such operations from objects to morphisms.

\emph{Dinatural transformations} circumvent the mixed-variance problem by defining a suitable notion of naturality for transformations between ``composites'' (loosely understood as including $A\oimp A$) of the functors $(-)\perp$, $(-)\tensor(-)$ and $(-)\parr(-)$, of which our MLL operations are the object part.  Bainbridge, Freyd, Scedrov and Scott \cite{BFSS90} used dinaturality to interpret polymorphism in \textit{Functorial Polymorphism}.  Dinatural transformations do not always compose, but those denoting cut-free MLL proofs do \cite{GSS92, blu93}.  Non-trivial dinatural transformations suffice for full completeness of unit-free MLL with the mix rule $A\otimes B\vdash A\parr B$ in coherence spaces \cite{Aud97}; the constant family of empty cliques is also dinatural.  Section~\ref{subsec:Tan-logicality-role} shows how the coherence-space observation of a Chu logical element meets the non-triviality hypothesis needed for Tan's extraction.  In Chu spaces themselves, dinaturality is too weak: there are dinatural transformations that correspond to no MLL proof \cite[Proposition~6.9]{Pr99}.

\subsection{Limitations of the dinaturality semantics in \Chu} \label{subsec:limitations-dinaturality}
Binary MLL (BMLL) formulas are those in which each variable occurs exactly once with each polarity. In BMLL, proofs have the convenient property that the simultaneous validity of the linear distributivity consequents is equivalent to the validity of the antecedent.

Let $F$ be a binary sequent. We write $F=H[A],$ where $H[\cdot]$ is a positive context (i.e.\ with the ``hole'' [$\cdot$] appearing only under the scope of tensors and pars). For such a context, from Rules $\ruleE$ and $\ruleEpar$, we have $H[A]\vdash H[B]$ whenever $A\vdash B$.

\begin{lemma}[{\cite{AJ92}}] \label{lem:bmll-ld-lemma} Let $F=H\left[B \otimes\left(C\parr D\right)\right]$ be a binary sequent. Let $F_1=H[(B \otimes C) \parr D]$ and $F_2=H\left[(B \otimes D) \parr C\right].$ Then
$\vdash F \Longleftrightarrow(\vdash F_{1}$ and $\vdash F_{2}).$
\end{lemma}
\begin{proof}
Abramsky and Jagadeesan prove the equivalence for MLL with mix. The three formulas have the same numbers \(p\) and \(t\) of par and tensor occurrences. If \(p-t=1\), the identity \(p-t-1=2\mu\) in the proof of Proposition~\ref{prop:mix-all-or-none} forces every MLL+mix derivation of any of them to not use mix, so their equivalence is also the mix-free equivalence. If \(p-t\ne1\), none has a mix-free derivation, so both sides of the stated equivalence are false.
\end{proof}

Pratt \cite{Pr97a} demonstrated full completeness for dinatural transformations in $\Chu$ of BMLL using Lemma~\ref{lem:bmll-ld-lemma}. The implication $\vdash F\Rightarrow(\vdash F_1\text{ and }\vdash F_2)$ does not rely on binarity: it holds for all MLL formulas because linear distributivity preserves provability.  Binarity is needed for the reverse implication.  Outside the binary case the reverse implication can fail, so this approach cannot be extended directly:
\begin{example} \label{ex:bmll-ld-cex}
For an atomic proposition $P$, the two linear-distributivity consequents of the non-theorem $(P \otimes (P\perp \parr P\perp))\parr P$ are both $(P\otimes P\perp)\parr(P\perp \parr P)$, a valid theorem.
\end{example}

Example~\ref{ex:bmll-ld-cex} blocks proving full completeness for non-binary sequents via Lemma~\ref{lem:bmll-ld-lemma}. Further, no alternate approach can reach that result either: as pointed out in \cite[Proposition~6.9]{Pr99}, there are dinaturals of  $(P\oimp P)\oimp(P\oimp P)$ that correspond to \emph{no} linear logic proof, so in fact dinaturals in \Chu~do not form a fully complete model of MLL.

\subsection{Logical transformations}\label{subsec:logical-transformations}
We impose a stronger condition, \emph{binary logicality}, which we shall abbreviate to \emph{logicality}.  We extend MLL operations to act not on morphisms but on \emph{binary relations} \mbox{$\vecR:\vecA\relto\vecB$}, yielding binary relations $F(\vecR):F(\vecA)\relto F(\vecB)$.  Unlike functions, binary relations are closed under converse, which neatly sidesteps the main difficulty with mixed variance.

\begin{definition}\label{defn:logrel}
A \defn{Chu relation} $R=(R\+,R\-):\A\relto \B$ between Chu spaces $\A=(A,r,X)$ and $\B=(B,s,Y)$ is a pair of ordinary binary relations $R\+\subseteq A\times B$ and \mbox{$R\-\subseteq X\times Y$} meeting the following adjointness condition: for all $a,b,x,y$ such that $aR\+b$
    and $xR\-y$, we have \mbox{$a\cdot x=b\cdot y$}.
\end{definition}

When $R\+$ is the graph of a function $f:A\to B$ and $R\-$ is the converse graph of a function $g:Y\to X$, relation adjointness is exactly the Chu adjointness condition for $(f,g)$.  Hence Chu relations generalize Chu transforms.

We need the following notions to define the action of MLL operations on Chu relations, and to define logical transformations.

\begin{definition}\label{def:two-sorted-hom}
A \defn{two-sorted relational structure} is a triple $(A,B,R)$, where $A$ and $B$ are the two sorts and $R\subseteq A\times B$ is a binary relation between them.  A \defn{two-sorted homomorphism}
    \[
        (f,g):(A,B,R)\longrightarrow (A',B',R')
    \]
is a pair of functions $f:A\to A'$ and $g:B\to B'$ such that, for all $a\in A$ and $b\in B$ when $aRb$ we have $f(a)R'g(b)$.
\end{definition}

MLL operations act on Chu relations as follows.

{\em Perp.}  If $R=(R\+,R\-):\A\relto\B$, so that $R\+\subseteq\A\+\times\B\+$ and $R\-\subseteq\A\-\times\B\-$ satisfy adjointness, then $R\perp=(R\-,R\+):\A\perp\relto\B\perp$, also satisfying adjointness.  In the special case where $R$ is a Chu transform from $\A$ to $\B$, $R\perp$ will be a Chu transform from $\B\perp$ to $\A\perp$.

{\em Tensor.}  Given $R:\A\relto\B$ and $R':\A'\relto\B'$, we define $R\otimes R':\A\otimes\A'\relto\B\otimes\B'$ by (i) $(a,a')(R\otimes R')\+(b,b')$ iff $aR\+b$ and $a'{R'}\+b'$, and (ii) \((h,k)(R\otimes R')\-(h',k')\) iff \((h,h')\) is a two-sorted homomorphism from $R\+$ to ${R'}\-$ and \((k,k')\) is a two-sorted homomorphism from ${R'}\+$ to $R\-$.

{\em Par.}  Par on relations is defined by De Morgan duality from perp and tensor, $R\parr R'=(R\perp\otimes {R'}\perp)\perp:\A\parr\A'\relto\B\parr\B'$.

{\em Constants.}  A constant operation (in particular the source $\oneop$ of an element) acts on every tuple of relations as the identity Chu relation on its fixed value, relating each point and each state to itself.

This brings us to the main concept for our result, that of logical transformation.

Let $\eta:F\to G$ be a transformation between $n$-ary MLL operations. Then each component $\eta_{\vecA}:F\vecA\to G\vecA$ is a Chu transform, comprising an adjoint pair of functions $\eta_{\vecA}\+:F\vecA\+\to G\vecA\+$ and $\eta_{\vecA}\-:G\vecA\-\to F\vecA\-$ (read $F\vecA\+$ as $(F(\vecA))\+$).  The usual naturality commuting square becomes a pair of squares, one for points, and one for states, which we call the \defn{positive} and \defn{negative logicality squares}, the top and bottom faces of the following cube.  \vspace{0.3ex}

\[
\begin{tikzcd}[row sep=4em, column sep=2.5em]
F\vecA^{+} \arrow[rr, "\eta_{\vecA}^{+}"] \arrow[dr, "F\vecR^{+}"] \arrow[dd, "r_{F\vecA}"'] & & G\vecA^{+} \arrow[dr, "G\vecR^{+}"] \arrow[dd, "r_{G\vecA}" near end] & \\
 & F\vecB^{+} \arrow[rr, crossing over, "\eta_{\vecB}^{+}" near start] & & G\vecB^{+} \arrow[dd, "r_{G\vecB}"] \\
F\vecA^{-} \arrow[dr, "F\vecR^{-}"'] & & G\vecA^{-} \arrow[ll, "\eta_{\vecA}^{-}" near start] \arrow[dr, "G\vecR^{-}"] & \\
 & F\vecB^{-} \arrow[from=uu, crossing over, "r_{F\vecB}"' near start] & & G\vecB^{-} \arrow[ll, "\eta_{\vecB}^{-}"]
\end{tikzcd}
\]
\vspace{1.5ex}

In the cube $\vecA=(\A_1,\ldots,\A_n)\in\Chu^n$, $\;\vecB=(\B_1,\ldots,\B_n)\in\Chu^n$, $\;\vecR=(R_1,\ldots,R_n)$ is a tuple of Chu relations $R_i:\A_i\relto\B_i$, $F\vecR\+$ abbreviates $(F(\vecR))\+$, and $r_\CC$ denotes the matrix of $\CC$.  The vertical arrows labelled \(r_\CC\) are pairings, not functions; the cube is a bookkeeping diagram for the two logicality squares and the Chu adjointness equations they must respect.  The positive logicality square, namely the top face of the cube, is a two-sorted homomorphism from $F(\vecR)\+\subseteq F(\vecA)\+\times F(\vecB)\+$ to $G(\vecR)\+\subseteq G(\vecA)\+\times G(\vecB)\+$, namely a pair of functions $\eta_{\vecA}\+:F(\vecA)\+\to G(\vecA)\+$ and $\eta_{\vecB}\+:F(\vecB)\+\to G(\vecB)\+$ such that $\,a\,F(\vecR)\+b\,$ implies $\,\eta_{\vecA}\+(a)\,G(\vecR)\+\eta_{\vecB}\+(b)\,$ for all $a\in F(\vecA)\+$ and $b\in F(\vecB)\+$.

Dually, the negative logicality square (the bottom face of the cube) runs contravariantly: it is a two-sorted homomorphism from $G(\vecR)^{-}$ to $F(\vecR)^{-}$, namely a pair $\eta_{\vecA}^{-}:G(\vecA)^{-}\to F(\vecA)^{-}$ and $\eta_{\vecB}^{-}:G(\vecB)^{-}\to F(\vecB)^{-}$ such that $x\,G(\vecR)^{-}\,y$ implies $\eta_{\vecA}^{-}(x)\,F(\vecR)^{-}\,\eta_{\vecB}^{-}(y)$ for all $x\in G(\vecA)^{-}$ and $y\in G(\vecB)^{-}$.

\begin{definition}  A transformation $\eta$ between $n$-ary MLL
operations $F$ and $G$ is \defn{logical} when all logicality squares in $\eta$ are two-sorted homomorphisms.  \end{definition}

A \defn{logical element} of an operation $F$ is a logical transformation $\oneop\to F$ from the constant operation $\oneop$ at the tensor unit to $F$.

Equivalently, both the action of MLL operations on relations and logicality may be packaged using the morphisms of \(\Chu(\Log,\mathbf{2})\).  This is the result of applying the Chu construction \cite{Chu79} to \(\Log\), the category of binary relations as objects and two-sorted homomorphisms between them, with dualizer the identity relation $1_\mathbf{2}$.

\begin{lemma}\label{lem:logical-implies-dinatural}
Every logical transformation is dinatural.
\end{lemma}
\begin{proof}
Let $\eta:F\to G$ be logical, and let \(f:\A\to\B\) be a Chu morphism in one variable; we use dinaturality in this variablewise sense, holding all other variables fixed and repeating the same argument in the chosen variable. Let \(\mathcal G_f:\A\relto\B\) be its graph Chu relation: on points \(a\,\mathcal G_f^+\,b\) iff \(f^+(a)=b\), and on states \(x\,\mathcal G_f^-\,y\) iff \(x=f^-(y)\).

We first record how the relation generated by this graph sits between the two mixed-variance corners.  This is the two-sorted Chu instance of the standard graph-relations argument; compare Plotkin and Abadi \cite[\S\S~2.1--2.2]{plotkin1993logic}.  For any MLL operation \(H\), separate the negative and positive occurrences of the chosen variable and put
\[
\begin{array}{c@{\qquad}c@{\qquad}c@{\qquad}c}
 H_{00}=H(\A,\A),&
 H_{10}=H(\B,\A),&
 H_{11}=H(\B,\B),&
 H_{01}=H(\A,\B).
\end{array}
\]
Write the four partial actions as
\[
\begin{array}{ll}
 \lambda_H=H(f,\mathrm{id}):H_{10}\longrightarrow H_{00},&
 \rho_H=H(\mathrm{id},f):H_{10}\longrightarrow H_{11},\\
 \bar\rho_H=H(\mathrm{id},f):H_{00}\longrightarrow H_{01},&
 \bar\lambda_H=H(f,\mathrm{id}):H_{11}\longrightarrow H_{01}.
\end{array}
\]
Thus these symbols denote the indicated partial actions, not a global functorial action of a mixed-variance operation.  The following four statements hold simultaneously:
\begin{align}
 &\lambda_H^+(w)\;H(\mathcal G_f)^+\;\rho_H^+(w)
 &&(w\in H_{10}^+),                                      \label{eq:graph-span-point}\\
 &a\;H(\mathcal G_f)^+\;b
   \quad\Longrightarrow\quad
   \bar\rho_H^+(a)=\bar\lambda_H^+(b),                    \label{eq:graph-cospan-point}\\
 &\bar\rho_H^-(z)\;H(\mathcal G_f)^-\;\bar\lambda_H^-(z)
 &&(z\in H_{01}^-),                                      \label{eq:graph-span-state}\\
 &x\;H(\mathcal G_f)^-\;y
   \quad\Longrightarrow\quad
   \lambda_H^-(x)=\rho_H^-(y).                            \label{eq:graph-cospan-state}
\end{align}
In other words, \(H(\mathcal G_f)\) contains the point span from \(H_{10}\) and is contained in the point cospan through \(H_{01}\); on states the two mixed corners exchange their roles.  Neither inclusion is asserted to be an equality.

We prove the four statements together by structural induction on \(H\). At the chosen positive literal they are the two equations defining the graph of \(f^+\) and the converse graph of \(f^-\); at the chosen negative literal the same equations exchange places.  At any other literal all four legs and the relation are identities. At a constant operation all four corners are the same fixed object, all four partial legs are identities, and the induced relation is the identity relation on that object, so all four statements are immediate. Duality exchanges point and state clauses and also exchanges the \(10\) and \(01\) corners, so the four induction hypotheses give the four statements for \(H^\bot\).

For \(H=J\tensor K\), the two point statements follow componentwise from the positive tensor-relation clause.  For the first state statement, let \(z\) be a state of \(J_{01}\tensor K_{01}\).  If \(a\,J(\mathcal G_f)^+\,b\), then \eqref{eq:graph-cospan-point} for \(J\) identifies the two images of \(a,b\) with a common point \(q\in J_{01}\).  The corresponding \(K\)-sections of the two pullbacks of \(z\) are then \(\bar\rho_K^-(z_J(q))\) and \(\bar\lambda_K^-(z_J(q))\), which are \(K(\mathcal G_f)^-\)-related by \eqref{eq:graph-span-state} for \(K\).  This is the first two-sorted-homomorphism clause defining \((J(\mathcal G_f)\tensor K(\mathcal G_f))^-\); exchanging \(J\) and \(K\) gives the second clause.

Finally suppose \(x\,(J(\mathcal G_f)\tensor K(\mathcal G_f))^-\,y\). For \(q\in J_{10}^+\), equation \eqref{eq:graph-span-point} for \(J\) makes \(\lambda_J^+(q)\) and \(\rho_J^+(q)\) related.  The first two-sorted-homomorphism clause therefore relates the corresponding \(K\)-sections of \(x\) and \(y\), and \eqref{eq:graph-cospan-state} for \(K\) identifies their pullbacks in \(K_{10}^-\).  Exchanging the factors identifies the other section family.  A tensor state is determined by these two section families, so \(\lambda_{J\tensor K}^-(x)=\rho_{J\tensor K}^-(y)\). This proves the tensor step; the par step follows from De~Morgan duality.  The simultaneous induction is complete.

We now apply the four statements first to \(F\) and then to \(G\). For \(w\in F_{10}^+\), \eqref{eq:graph-span-point} for \(F\), positive logicality of \(\eta\), and \eqref{eq:graph-cospan-point} for \(G\) give
\[
 \bar\rho_G^+\eta_{\A}^+\lambda_F^+(w)
 =
 \bar\lambda_G^+\eta_{\B}^+\rho_F^+(w).
\]
For \(z\in G_{01}^-\), \eqref{eq:graph-span-state} for \(G\), negative logicality of \(\eta\), and \eqref{eq:graph-cospan-state} for \(F\) give
\[
 \lambda_F^-\eta_{\A}^-\bar\rho_G^-(z)
 =
 \rho_F^-\eta_{\B}^-\bar\lambda_G^-(z).
\]
These are respectively the point and state components of the dinaturality hexagon for \(\eta\) at \(f:\A\to\B\): the two composites
\[
\begin{array}{ccccccc}
F(\B,\A) & \xrightarrow{F(f,\,\mathrm{id})} & F(\A,\A) & \xrightarrow{\eta_{\A}} & G(\A,\A) & \xrightarrow{G(\mathrm{id},\,f)} & G(\A,\B) \\
F(\B,\A) & \xrightarrow{F(\mathrm{id},\,f)} & F(\B,\B) & \xrightarrow{\eta_{\B}} & G(\B,\B) & \xrightarrow{G(f,\,\mathrm{id})} & G(\A,\B)
\end{array}
\]
agree. Naturality is the special case in which the chosen variable occurs only covariantly.

In the sequel \(\eta\) is always a logical \emph{element} \(\oneop\to F\).  Then the source operation \(\oneop\) is constant, its legs of the hexagon are identities, and the hexagon degenerates to the commuting square \(F(\mathrm{id},f)\circ\eta_{\A}=F(f,\mathrm{id})\circ\eta_{\B}:\oneop\to F(\A,\B)\), the form in which we use it below.  Both composites are Chu transforms from the tensor unit, and such a transform is determined by its selected point (adjointness forces the backward map), so for elements the positive halves of the four statements already suffice; the state halves above give the same conclusion directly.
\end{proof}

Logicality is strictly stronger than dinaturality. Pratt's exotic dinatural is defined at
\[
 (P\oimp P)\oimp(P\oimp P)
\]
and denotes no MLL proof \cite[Proposition~6.9]{Pr99}. This formula is semisimple, so the dinatural cannot be logical, by Theorem~\ref{thm:semsim-fc}.

\subsection{Soundness}\label{subsec:soundness}
We prove soundness of the logicality semantics for System~S of Section~\ref{linear-logic-definition}: that every System~S proof denotes a logical transformation in \Chu.

Rules $\ruleE$ and $\ruleEpar$ allow the other rules to be applied not only to whole formulas but to their subformulas (under the side conditions $A\vdash A'$ and $B\vdash B'$ shown above).

The transformation produced by each derivation in this system is defined as follows by induction on the length of derivations.

We specify only the object part of the MLL operations.

Axiom schema $\ruleT$ denotes, for each $n$, the tuple of identity transformations on the corresponding literals.  Thus the component indexed by the $i$-th factor $L_i\perp\parr L_i$ is $1_{L_i}:L_i\to L_i$, where, if $P_j$ is the variable occurring in $L_i$, $L_i$ is the $j$-th projection if $L_i=P_j$, and that projection composed with perp if $L_i=P_j\perp$.  This identity tuple is the canonical (logical) element $\oneop\to\ruleT_n$, and a derivation of $F$ from $\ruleT_n$ accordingly denotes an element $\oneop\to F$ by postcomposition with the rule maps below.

For Rule~\(\ruleA\), write \(\A=(A,r,X)\), \(\B=(B,s,Y)\), and \(\CC=(C,t,Z)\) for the Chu spaces interpreting the subformulas \(A,B,C\) at \(\vecA=(\A_1,\ldots,\A_n)\).  The forward component maps \(((a,b),c)\in\points{((\A\otimes\B)\otimes\CC)}\) to \((a,(b,c))\in\points{(\A\otimes(\B\otimes\CC))}\).  The backward component sends a state \((f,g)\) of \(\A\otimes(\B\otimes\CC)\), where \(f:A\to\states{(\B\otimes\CC)}\) and \(g:B\times C\to X\) satisfy the tensor state equation, to a state \((f',g')\) of \((\A\otimes\B)\otimes\CC\).  Writing \(f(a)=(u_a,v_a)\) with \(u_a:B\to Z\) and \(v_a:C\to Y\), define
\[
 f'(a,b)=u_a(b),\qquad
 g'(c)=\bigl(\lambda a.\,v_a(c),\ \lambda b.\,g(b,c)\bigr).
\]
Here \(f':A\times B\to Z\) and \(g':C\to\states{(\A\otimes\B)}\); the two components of \(g'(c)\) have types \(A\to Y\) and \(B\to X\), respectively.  Thus \(f'\) is obtained by uncurrying the first component of \(f\), while \(g'\) uses both \(f\) and \(g\).  Rule~\(\ruleApar\) is the De~Morgan dual.

Rule~\(\ruleC\) maps each point \((a,b)\) of \(\A\otimes\B\) to \((b,a)\) of \(\B\otimes\A\), with the dual action on states.  Rule~\(\ruleCpar\) is its De~Morgan dual.

For Rule $\ruleD$, use $\A=(A,r,X)$, $\B=(B,s,Y)$, and $\CC=(C,t,Z)$, as above.  A point of $\A\parr\B$ is a pair $(f,g)$ with $f:X\to B$ and $g:Y\to A$ satisfying $s(f(x),y)=r(g(y),x)$.  Hence a point of $(\A\parr\B)\otimes\CC$ has the form $((f,g),c)$.

The forward component of linear distributivity sends this point to the point of $\A\parr(\B\otimes\CC)$ represented by
\[
   \bigl(\lambda x.(f(x),c),\ \lambda(h,k).g(k(c))\bigr),
\]
where a state of $\B\otimes\CC$ is written as a pair $(h,k)$ with $h:B\to Z$ and $k:C\to Y$ satisfying the tensor state equation.

Dually, a state of $\A\parr(\B\otimes\CC)$ has the form $(x,(h,k))$, and the backward component sends it to the state of $(\A\parr\B)\otimes\CC$ represented by
\[
   \bigl(\lambda(f,g).h(f(x)),\ \lambda c.(x,k(c))\bigr).
\]
These two displayed maps are the Chu adjoints required by the matrix equations for tensor and par. The perp of Rule $\ruleD$ is the opposite linear-distributivity law, derivable from $\ruleD$ using commutativity; hence, unlike $\ruleA$, $\ruleC$, and $\ruleE$, Rule $\ruleD$ needs no separate dual.

Rule $\ruleE$ takes as input transformations $\sigma:A\to A'$ and $\tau:B\to B'$, and combines them by tensoring their outputs together as $\sigma\otimes \tau$, defined pointwise on objects of $\Chu^n$. Likewise Rule $\ruleEpar$ pars them together.

Two things must now be checked of these assignments: that they are Chu transforms at all, which is Proposition~\ref{prop:rule-maps-welldefined}, and that they preserve logicality, which is Theorem~\ref{th:soundness}.

\begin{proposition}[Well-definedness in \Chu~of the rule maps]
\label{prop:rule-maps-welldefined}
The maps assigned above to the rules of System S are well-defined Chu transforms of the indicated source and target formulas.
\end{proposition}
\begin{proof}
Throughout, the Chu spaces are taken in their explicit (non-biextensionally-collapsed) form, so that points and states are the honest functions and elements displayed below rather than equivalence classes. For $\ruleA$, $\ruleApar$, $\ruleC$, and $\ruleCpar$, the displayed maps are the canonical associativity and commutativity isomorphisms for tensor and par in $\Chu$, so the Chu adjointness equation is preserved by the definitions of these operations.  For $\ruleE$ and $\ruleEpar$, the claim follows from closure of Chu transforms under tensor and par.

It remains only to check the displayed map for $\ruleD$.  With $\A=(A,r,X)$, $\B=(B,s,Y)$, and $\CC=(C,t,Z)$ as above, let $((f,g),c)$ be a point of $(\A\parr\B)\otimes\CC$.  The forward component of $\ruleD$ sends this point to
\[
   \bigl(\lambda x.(f(x),c),\ \lambda(h,k).g(k(c))\bigr).
\]
For a state $(h,k)$ of $\B\otimes\CC$ and a state $x$ of $\A$, the par point condition for this pair is
\[
   (\B\otimes\CC)((f(x),c),(h,k))
   \;\;=\;\;
   \A(g(k(c)),x).
\]
The left-hand side is $t(c,h(f(x)))$, equivalently $s(f(x),k(c))$ by the tensor state equation, and this is $r(g(k(c)),x)$ because $(f,g)$ is a point of $\A\parr\B$.  Hence the displayed forward component lands in the stated point set.

Now take a state $(x,(h,k))$ of $\A\parr(\B\otimes\CC)$.  The backward component of $\ruleD$ sends this state to the pair
\[
   \bigl(\lambda(f,g).h(f(x)),\ \lambda c.(x,k(c))\bigr).
\]
This pair is a state of $(\A\parr\B)\otimes\CC$: for every point $(f,g)$ of $\A\parr\B$ and every $c\in C$ the required tensor state equality is again
\[
   t(c,h(f(x))) = s(f(x),k(c)) = r(g(k(c)),x).
\]
The same displayed equality also gives the Chu adjointness equation between the forward and backward components of $\ruleD$.  Thus $\ruleD$ is a Chu transform, and all rule assignments are well-defined.
\end{proof}

\begin{theorem}[Soundness] If $\tau$ is derivable in System S then $\tau$ is
logical. \label{th:soundness}
\end{theorem}
    \begin{proof}
From Proposition~\ref{prop:rule-maps-welldefined} the maps assigned to the rules of System S are well-defined Chu transforms between the involved source and target formulas. We prove logicality of those transformations by induction on derivations. An identity derivation denotes a logical identity transformation. The axiom and the structural rules $\ruleA$, $\ruleApar$, $\ruleC$, and $\ruleCpar$ are immediate from the definitions of the induced Chu relations on tensor and par.  For example, $\ruleC$ (the swap $(a,b)\mapsto(b,a)$) merely exchanges the two conjuncts of the tensor relation, which $(R\otimes S)^{\pm}$ treats symmetrically, so both logicality squares are preserved.  The rules $\ruleE$ and $\ruleEpar$ preserve logicality because tensor and par take pairs of two-sorted homomorphisms to two-sorted homomorphisms.

For $\ruleD$ we verify the two logicality squares directly from the relation actions of perp, tensor and par defined above (equivalently, the action of MLL operations on the morphisms of $\Chu(\Log,\mathbf{2})$ of the remark preceding Lemma~\ref{lem:logical-implies-dinatural}); the par operator $(\,\cdot\,)\parr(\,\cdot\,)$ on relations is the De~Morgan dual $(R\perp\otimes S\perp)\perp$ unwound in the clauses below.  Let \(R:\A\relto\A'\), \(S:\B\relto\B'\), and \(T:\CC\relto\CC'\) be Chu relations.  Suppose \(((f,g),c)\) and \(((f',g'),c')\) are \(((R\parr S)\otimes T)^+\)-related points of \((\A\parr\B)\otimes\CC\) and \((\A'\parr\B')\otimes\CC'\). Thus \(c\,T^+\,c'\), \(x\,R^-\,x'\) implies \(f(x)\,S^+\,f'(x')\), and \(y\,S^-\,y'\) implies \(g(y)\,R^+\,g'(y')\).  Their \(\ruleD\)-images are
    \[
       \bigl(\lambda x.(f(x),c),\ \lambda(h,k).g(k(c))\bigr),
       \qquad
       \bigl(\lambda x'.(f'(x'),c'),\ \lambda(h',k').g'(k'(c'))\bigr).
    \]
If \(x\,R^-\,x'\), then \((f(x),c)\,(S\otimes T)^+\,(f'(x'),c')\).  If \((h,k)\,(S\otimes T)^-\,(h',k')\), then in particular \(k(c)\,S^-\,k'(c')\), whence \(g(k(c))\,R^+\,g'(k'(c'))\).  These are the two clauses saying that the two displayed images are \((R\parr(S\otimes T))^+\)-related.

For the negative square, take related states
    \[
       (x,(h,k))\,\bigl(R\parr(S\otimes T)\bigr)^-\,\bigl(x',(h',k')\bigr).
    \]
This means
    \[
       x\,R^-\,x'
       \quad\text{and}\quad
       (h,k)\,(S\otimes T)^-\,\bigl(h',k'\bigr).
    \]
The backward \(\ruleD\)-images are
    \[
       \bigl(\lambda(f,g).h(f(x)),\ \lambda c.(x,k(c))\bigr),
       \qquad
       \bigl(\lambda(f',g').h'(f'(x')),\ \lambda c'.(x',k'(c'))\bigr).
    \]
To see that these are \(((R\parr S)\otimes T)^-\)-related, first let \((f,g)\,(R\parr S)^+\,(f',g')\).  From \(x\,R^-\,x'\) we get \(f(x)\,S^+\,f'(x')\).  The first homomorphism clause of the displayed \((S\otimes T)^-\)-relation gives \(h(f(x))\,T^-\,h'(f'(x'))\).  Second, if \(c\,T^+\,c'\), then the second homomorphism clause gives \(k(c)\,S^-\,k'(c')\), and together with \(x\,R^-\,x'\) this says \((x,k(c))\,(R\parr S)^-\,(x',k'(c'))\).  Hence the backward component sends related target states to related source states.

Therefore every rule denotes a logical transformation.  As logical transformations are closed under composition, the interpretation of every System S derivation is logical.

\end{proof}
\subsection{Denotation of a proof net}\label{subsec:proof-net-denotation} We have presented two distinct notions of syntactic proof: sequential derivations within System S, and proof nets, permutation-invariant abstractions of derivations.  Our denotational semantics is invariant under the choice of sequentialization of a proof net: distinct derivations representing the same proof net receive the same denotation under the soundness interpretation.

 The following lemma establishes this, and with it the notation $\llbracket\pi\rrbracket$ used throughout the rest of the paper.
\begin{lemma}[Sequentialization-independence]
\label{lem:sequentialization-independence}

For any two sequentializations $d,d'$ of a cut-free MLL proof net $\pi=(F,\Lambda)$ and any $\vecA\in\Chu^n$,
\[
  \llbracket d\rrbracket_{\vecA}
  \;\;=\;\;
  \llbracket d'\rrbracket_{\vecA}.
\]
Consequently the notation $\llbracket \pi\rrbracket_{\vecA}:1\to F(\vecA)$ is well-defined.

\end{lemma}

\begin{proof}
The rule assignments used above are the canonical structural morphisms for associativity, symmetry, functoriality of $\otimes$ and $\parr$, and linear distributivity in the $*$-autonomous category $\Chu$. Thus, for each $\vecA\in\Chu^n$, interpreting a System $S$ derivation rule by rule is exactly its interpretation in $\Chu$ as a linearly distributive category with negation.

To apply the coherence theorem we read a complete System~$S$ derivation of $F$, including its axiom instance, as a morphism $1\to F$ of the free symmetric weakly distributive category with negation generated by the propositional variables, each rule denoting the corresponding generator or structural natural transformation: the axiom $\ruleT_n$ the tuple of axiom-link (identity) generators that record $\Lambda$, the $\otimes$- and $\parr$-rules their standard tensor/par actions, Rule~$D$ the linear-distributivity map, and the remaining structural rules the associativity and symmetry isomorphisms.  Under this reading the derivation is represented by a net in the sense of Blute, Cockett, Seely and Trimble \cite{BCST96} with empty input boundary, as in their simulation of one-sided nets \cite[p.~281]{BCST96}: its source nodes are the axiom links of $\Lambda$, and its expanded normal form is the unit-free one-sided net determined by $F$ and $\Lambda$, that is, the underlying proof net $\pi=(F,\Lambda)$; two complete derivations denote the same morphism of the free category precisely when they have the same underlying net.  Although they note \cite[p.~281]{BCST96} that their two-sided nets do not coincide with one-sided nets in general, since in their two-sided syntax an object is only isomorphic to its double negation whereas Girard's one-sided notation uses negation abbreviations that make double negation an identity, that issue does not arise here: negation occurs only on propositional variables.  Because Rule~$D$ rewrites the formula, ``the same net'' here means the same final formula $F$ together with the same linking $\Lambda$, possibly reached by different orders of rule application.  The coherence theorems of \cite[Theorems~4.1 and~5.2]{BCST96} (the commutative case, without and with negation) identify any two sequentializations of a single net; their residual side conditions concern only the \emph{thinning links} attaching the multiplicative units $1,\bot$, and none arise here: $F$ is \emph{unit-free}, and the source $1$ of the denoted morphism corresponds to the empty input boundary, which adds no unit occurrence to the net.  Hence in the present fragment the net $(F,\Lambda)$ is a \emph{complete} invariant of the denoted morphism.  (This is proper to the unit-free fragment: with units the linking no longer determines the morphism, and proof equivalence becomes PSPACE-complete \cite{HH16}, as recalled in Section~\ref{sec:conclusion}.)

The freeness theorem \cite[Theorem~5.1]{BCST96} supplies the interpretation in symmetric weakly distributive categories with negation, equivalently in $*$-autonomous categories \cite[Theorem~1.3]{BCST96}. By coherence \cite[Theorem~5.2]{BCST96}, all sequential derivations with underlying proof net $\pi$ have the same interpretation in every such category. Applying this to $\Chu$ gives $\llbracket d\rrbracket_{\vecA}   =  \llbracket d'\rrbracket_{\vecA}$. We define $\llbracket \pi\rrbracket_{\vecA}$ to be this common morphism.
\end{proof}

This completes the soundness half of the correspondence.  The remaining sections establish the other half: full completeness for semisimple formulas first, then observational full completeness for all formulas.  Both arguments travel through coherence spaces, along the full and faithful embedding of coherence spaces in Chu spaces \cite{LS91}.  The next section presents that embedding together with the properties of it that we need.

\section{Coherence spaces and their \Chu\ embedding} \label{sec:coh-spaces-chu-embedding}

Coherence spaces were the first model of linear logic \cite{Gir87}.  The $*$-autonomous category of coherence spaces and linear maps is defined as follows.

\emph{Objects.}  A \defn{coherence space} $U=\cohspace{U}$ is a
reflexive undirected graph: a set $\tokens{U}$ of \defn{tokens}
and a reflexive symmetric \defn{coherence} relation $\coherent{U}\subseteq\tokens{U}\times\tokens{U}$ between tokens. Define \defn{strict coherence} by $u\strictcoherent{U}v$ iff $u\coherent{U}v$ and $u\not=v$, \defn{incoherence} by $u\incoherent{U}v$ iff $\neg(u\strictcoherent{U}v)$, and \defn{strict incoherence} by $u\strictincoherent{U}v$ iff $\neg(u\coherent{U}v)$.

A \defn{clique} $a$ in $U$ is a subset $a$ of $\tokens{U}$ made of pairwise coherent tokens; an \defn{anticlique} $x$ in $U$ is a subset $x$ of $\tokens{U}$ made of pairwise incoherent tokens. We write $\cliques{U}$ and $\anticliques{U}$ for the sets of cliques and anticliques of $U$ respectively.

\emph{Morphisms.} A \defn{linear map} $l:U\to V$ is a binary relation between tokens $l\subseteq\tokens{U}\times\tokens{V}$ such that for all $(u,v),(u',v')\in l$, $u\coherent{U}u'$ $\Rightarrow$ $v\coherent{V}v'$ and $v\incoherent{V}v'$ $\Rightarrow$ $u\incoherent{U}u'$.  Composition is usual relational composition, with the usual identities.  A linear map $l$ defines a function $[-]l:\cliques{U}\to\cliques{V}$ from cliques to cliques and a reverse function $l[-]:\anticliques{V}\to\anticliques{U}$ from anticliques to anticliques, with
\begin{eqnarray*}
    [a]l\;&=& \{\:v\in\tokens{V}\,:\,\exists u\in a\,((u,v)\in l)\:\} \\
    \;\;\;\;l[x] &=& \{\:u\in\tokens{U}\,:\,\exists v\in x\,((u,v)\in l)\:\}
\end{eqnarray*}
Either $[-]l$ or $l[-]$ determines $l$ completely.

\emph{Linear negation:}  $U\perp=(\tokens{U},\incoherent{U})$, the exchange of coherence and incoherence.  On maps $l\perp:V\perp\to U\perp$ is given by $(v,u)\in l\perp$ iff $(u,v)\in l$.

\emph{Tensor product:} $\tokens{U\tensor V}=\tokens{U}\times\tokens{V}$ with ${(u,v)}\coherent{U\otimes V}{(u',v')}$ iff $u\coherent{U}u'$ and $v\coherent{V}v'$.

\emph{Tensor unit:} $\tokens{\cohunit}=\{\star\}$, with (necessarily) $\star\coherent{\cohunit}\star$.  Linear maps $\cohunit\to U$ correspond to cliques of $U$.

\subsection{The Lafont--Streicher embedding}
The functor $\lsemb:\Coh\to\Chu$ of Lafont and Streicher \cite{LS91} is full and faithful.  Points are cliques, states are anticliques, and matrix entries are given by intersection: $\lsemb(U)=(\cliques{U},\intersects, \anticliques{U})$, where $a\intersects x= |a\cap x|$.  (Note that a clique and an anticlique can intersect in at most one token.) On linear maps $l:U\to V$, $\lsembof{l}=([-]l,l[-]):\chuof{U}\to\chuof{V}$.

The embedding is weakly tensorial with tensorial strength $\lsstrength_{UV}:\chuof{U}\chutensor\chuof{V}\to\chuof{U\tensor V}$ and $t:\chuunit\to\chuof{\cohunit}$ as follows:
\[\begin{array}{rcl}
        \points{\lsstrength} & : & (a,b) \mapsto a\times b \\
        \states{\lsstrength} & : & z \mapsto ([-]z,z[-])
    \end{array}~~~
    \begin{array}{rcl}
        \points{t} & : & \ast \mapsto \{\star\}                      \\
        \states{t} & : & \emptyset \mapsto 0, \;\;\{\star\} \mapsto 1
    \end{array}\]

In the second line we use the standard Chu identification $(\A\chutensor\B)^{-}\cong\Chu(\A,\B\perp)$.  Thus, for an anticlique $z$ of $U\otimes V$, the expression $([-]z,z[-])$ is the corresponding Chu transform $\chuof{U}\to\chuof{V}\perp$. Explicitly, $[a]z=\{v:\exists u\in a,\ (u,v)\in z\}$ and $z[b]=\{u:\exists v\in b,\ (u,v)\in z\}$ for $a\in\cliques{U}$ and $b\in\cliques{V}$ (equivalently, anticliques of $V\perp$). $\lsstrength\-$ is an isomorphism because $\lsembof{U}\tensor\lsembof{V}$ and $\lsembof{U\tensor V}$ have the same states (the anticliques of $U\tensor V$, as the state map above exhibits) on which the backward component of the strength acts as the identity; that every state of $\lsembof{U}\tensor\lsembof{V}$ arises from an anticlique in this way follows from fullness of $\lsemb$, since such a state is a Chu transform $\lsembof{U}\to\lsembof{V}\perp=\lsembof{V\perp}$, hence equal to $\lsembof{z}=([-]z,z[-])$ for a linear map $z:U\to V\perp$, that is, for an anticlique $z$ of $U\tensor V$.  The embedding commutes with involution: $\lsembof{U}\perp=\lsembof{U\perp}$.

The tensorial strength of the embedding is not an isomorphism. We need a closer match between \Chu\ points and coherence-space cliques, which Section~\ref{subsec:lscoh-coh} establishes; it is used to propagate the full completeness result for coherence spaces of \cite{Aud97} from the \Chu~embedding of \Coh~to all of \Chu\ for semisimple formulas (Proposition~\ref{prop:spreading}) and, at arbitrary formulas, to extract proof nets on the $\Coh$-image (Section~\ref{sec:full-completeness-at-higher-types}).

Remark~\ref{rem:iterated-comparison} records the finite-tensor version of this strength and its action on states where these are needed for clause lifting.

\subsection{Relating \texorpdfstring{$\lsembof{\Coh}$}{LS(Coh)} to \texorpdfstring{$\Coh$}{Coh}} \label{subsec:lscoh-coh}
Both our semisimple full completeness result in Section~\ref{sec:semisimple-full-completeness} and the subsequent extension to higher types in Section~\ref{sec:full-completeness-at-higher-types} pivot on our ability to move freely between $\Chu$ and $\Coh$.

The Chu space $\lsemb{U}\tensor\lsemb{V}$ has the same states as $\lsembof{U\tensor V}$, namely all anticliques of $U\tensor V$. However $\lsemb{U}\tensor\lsemb{V}$ does not have all cliques of $U\tensor V$, only the ``rectangular'' ones formed as $a\times b$, where $a,b$ are cliques of $U,V$ respectively.  The par $\lsemb{U}\parr\lsemb{V}$ has the dual defect.  The value in $\Chu$ of an arbitrary MLL formula $F$ on $\lsemb{\Coh}$ will then be missing both cliques and anticliques of the value of $F$ in $\Coh$.  However, sufficiently many cliques and anticliques remain that the latter can be reconstructed as a certain closure of the former.

Call a Chu space \(\A=(A,r,X)\) \defn{represented in} a coherence space \(U\) when it is equipped with point and state representation maps
\[
 A\longrightarrow\cliquesof U,
 \qquad
 X\longrightarrow\anticliquesof U
\]
which preserve the matrix as nonempty intersection and whose fibres are exactly the separability classes: two raw points have the same representing clique exactly when they have equal rows, and dually for states and columns.  Equivalently, the biextensional collapse of \(\A\) is identified with a Chu subspace of \(\lsembof U\).  It is \defn{atomically represented} if the two represented images contain the empty clique, the empty anticlique, and every singleton clique and anticlique of \(U\).  The represented image of an atomically represented space is biextensional: two distinct represented cliques differ at some token \(w\), and the singleton state \(\{w\}\) detects which contains \(w\); dually, singleton points separate distinct represented anticliques.

In what follows we suppress the representation maps and identify each separability class with its representing clique or anticlique.  Thus, when compatible unions of points or states are mentioned below, \(A\) and \(X\) mean these represented images.  This convention is essential for empty tensor rectangles: distinct raw tuples may represent the same empty clique, but they are then in the same separability class.

For a Chu space \(\A\) represented in \(U\), a set of points (resp.\ states) is \defn{point-compatible} (resp.\ \defn{state-compatible}) if nonempty and its union is a clique (resp.\ anticlique) in \(U\); we simply say \defn{compatible} when the point or state side is clear.

\begin{definition}
Let \(\A=(A,r,X)\) be represented in \(U\).  Its \defn{compatible closure in \(U\)}, written \(\Cl_U(\A)=(\closure{A},\closure{r},\closure{X})\), is the Chu space given by
    \begin{eqnarray*}
        \closure{A} &=& \{\ \bigcup\,A':A'\subseteq A\text{ and }A'\text{ is point-compatible}\} \\
        \closure{X} &=& \{\ \bigcup\,X':X'\subseteq X\text{ and }X'\text{ is state-compatible}\}
    \end{eqnarray*}
and, for all \(P\in\closure A\) and \(Q\in\closure X\), \(\closure{r}(P,Q)=1\) exactly when \(P\) intersects \(Q\) (i.e.\ \(P\) and \(Q\) share a token).
\end{definition}

Thus \(\Cl_U(\A)\) is not an intrinsic operation on the bare Chu space \(\A\): it depends on the chosen represented inclusion of \(\A\) in \(\lsembof U\).  The subscript records this ambient coherence space. Throughout, the isomorphisms~\(\cong\) below are understood up to biextensional collapse, in keeping with our standing identification of Chu spaces up to separability.

\begin{lemma}\label{lemma:closure-properties}
Let \(\A\) be atomically represented in \(U\).  Then
    \begin{enumerate}
        \item every represented separability class of points
              (resp.\ states) of \(\A\) is a point (resp.\ state)
              of \(\Cl_U(\A)\);
              \label{lemma:closure-properties-embedding}
        \item \(\Cl_U(\A)\) is atomically represented in \(U\), hence in
              particular biextensional; and
        \item \(\Cl_U(\Cl_U(\A))=\Cl_U(\A)\) and
              \(\Cl_{U\perp}(\A\perp)=\Cl_U(\A)\perp\).
    \end{enumerate}
\end{lemma}
\begin{proof}
\emph{(1)} A represented point class \(a\) of \(\A\) is a clique of \(U\), so the one-element family \(\{a\}\) is point-compatible (its union \(\bigcup\{a\}=a\) is a clique) and \(a=\bigcup\{a\}\in\closure A\); states are dual.

\emph{(2)} By construction the points of \(\Cl_U(\A)\) are cliques of \(U\) and its states anticliques, and \(\closure r(\bigcup A',\bigcup X')=1\) iff \((\bigcup A')\cap(\bigcup X')\neq\emptyset\), so its matrix is intersection.  Its representation maps have exactly the required fibres: if two closure points have equal rows, testing them against every singleton anticlique shows that they contain the same tokens; dually, singleton cliques show that equal-column closure states are the same represented anticlique.  Thus \(\Cl_U(\A)\) is represented in \(U\).  By~(1) it contains every point and state of \(\A\), in particular the empty and singleton cliques and anticliques, so it is atomically represented, and therefore biextensional.

\emph{(3)} A point of \(\Cl_U(\Cl_U(\A))\) is a compatible union \(\bigcup_j P_j\) of closure points \(P_j=\bigcup A'_j\); the family \(\bigcup_j A'_j\) of points of \(\A\) is itself point-compatible, its union being the clique \(\bigcup_j P_j\), which is therefore already a point of \(\Cl_U(\A)\).  Hence \(\Cl_U(\Cl_U(\A))=\Cl_U(\A)\) on points, dually on states, and the matrices agree by~(2).  The identity \(\Cl_{U\perp}(\A\perp)=\Cl_U(\A)\perp\) is immediate from the symmetry of the construction in points and states: a clique of \(U\perp\) is an anticlique of \(U\), a state-compatible union in \(U\) is therefore a point-compatible union in \(U\perp\), and the intersection matrix is unchanged by this exchange.
\end{proof}

If $\Cl_U(\A)\cong\lsemb{U}$ (equivalently, the closure recovers all of $\lsemb{U}$) we say that $\A$ \defn{generates} $U$.  In the induction below the generating spaces occur with their canonical images inside the corresponding Lafont--Streicher spaces and are atomically represented.  The following lemma records the tensor step for that generated situation.

\begin{lemma}\label{lemma:closure}
Let $\A,\B$ be atomically represented in \(U,V\) respectively, and assume that every two-token clique of \(U\) (respectively \(V\)) is contained in a point of \(\A\) (respectively \(\B\)). Then \(\A\chutensor\B\) is represented in \(U\otimes V\), and
    \[\Cl_{U\otimes V}(\A\chutensor\B) \;\;\cong\;\; \lsembof{U\tensor V}.\]
\end{lemma}
\begin{proof}
\newcommand{\AtimesB}{A\times B} Write $\A=(A,r,X)$ and $\B=(B,s,Y)$, where \(A\subseteq\cliques U\), \(X\subseteq\anticliques U\), \(B\subseteq\cliques V\), and \(Y\subseteq\anticliques V\), with the intersection matrices.  Also $\A\tensor \B={}$ $(\AtimesB,t,\tstates)$.  Thus
    \[
        \lsembof{U\tensor V}
        =
        (\cliquesof{U\tensor V},\sqcap,\anticliquesof{U\tensor V}).
    \]
We first represent every tensor state as an anticlique of \(U\otimes V\). Let \(q=(h,k)\in\tstates\), so \(h:A\to Y\) and \(k:B\to X\) satisfy \(b\cap h(a)\neq\emptyset\) iff \(a\cap k(b)\neq\emptyset\) for \(a\in A,b\in B\).  Here \(h\) and \(k\) are regarded as maps on represented data.  This is valid even though \(\A\) and \(\B\) need not be biextensional: if raw points \(a,a'\) of \(\A\) have equal rows, then by the tensor equation \(s(b,h(a))=r(a,k(b))=r(a',k(b))=s(b,h(a'))\) for every point \(b\) of \(\B\), so \(h(a)\) and \(h(a')\), which need not be equal, have equal columns and hence the same represented anticlique, also when \(a\) and \(a'\) represent the empty clique; dually for \(k\), so the construction below descends to represented data.  Since singleton cliques belong to \(A\) and \(B\), the tensor equation on singleton points gives
    \[
       v\in h(\{u\})
       \quad\Longleftrightarrow\quad
       u\in k(\{v\}).
    \]
Define
    \[
       z_q=\{(u,v)\in\tokens{U}\times\tokens{V}: v\in h(\{u\})\}.
    \]
This is also \(\{(u,v):u\in k(\{v\})\}\) by the displayed equivalence. Moreover, for every \(a\in A\) and \(b\in B\),
    \[
       h(a)=[a]z_q,\qquad k(b)=z_q[b],
    \]
where \([a]z_q=\{v:\exists u\in a,\,(u,v)\in z_q\}\) and \(z_q[b]=\{u:\exists v\in b,\,(u,v)\in z_q\}\).  For instance, \(v\in h(a)\) iff \(a\cap k(\{v\})\neq\emptyset\), iff some \(u\in a\) has \(v\in h(\{u\})\).

We claim that \(z_q\) is an anticlique of \(U\otimes V\).  Suppose \((u,v)\) and \((u',v')\) are distinct elements of \(z_q\).  If \(u=u'\), then \(v\neq v'\) and \(v,v'\in h(\{u\})\), so \(v\) and \(v'\) are incoherent because \(h(\{u\})\) is an anticlique of \(V\). If \(v=v'\), the same argument with \(k(\{v\})\) shows that the distinct tokens \(u\) and \(u'\) are incoherent.  Finally suppose \(u\neq u'\) and \(v\neq v'\). If both \(u\coherent{U}u'\) and \(v\coherent{V}v'\), choose, by the two-token clique hypothesis for \(V\), a point \(b\in B\) containing \(v\) and \(v'\).  Since \(b\) meets both \(h(\{u\})\) and \(h(\{u'\})\), the tensor equation gives \(u,u'\in k(b)\), contradicting that \(k(b)\) is an anticlique of \(U\).  Thus no two distinct tokens of \(z_q\) are coherent in \(U\otimes V\), as required.  This cross case uses the two-token clique hypothesis for \(V\) together with the fact that \(k(b)\) is an anticlique of \(U\); the equal-coordinate cases use the two factor state assignments symmetrically.

It follows that every state of \(\A\otimes\B\) is represented by a uniquely determined anticlique \(z_q\) of \(U\otimes V\); uniqueness follows from the formulas \(h(a)=[a]z_q\) and \(k(b)=z_q[b]\).  Every point \((a,b)\) of \(\A\otimes\B\) is represented by the rectangle \(a\times b\), a clique of \(U\otimes V\).  These representation maps need not be injective on raw data: in particular, different point pairs can represent the same empty rectangle.  Their fibres are nevertheless exactly the separability classes.  Matrix preservation gives one implication.  Conversely, the singleton tensor states \(f_{\alpha,\beta}\) constructed below detect every token of a represented rectangle, while the singleton point rectangles detect every token of a represented anticlique. Hence equal rows or columns force equal represented token sets. Thus the biextensional collapse of \(\A\otimes\B\) is a represented subspace of \(\lsembof{U\otimes V}\): its matrix agrees with intersection, since for a point \((a,b)\) and a state \(q=(h,k)\), \(t((a,b),q)=1\) iff \(b\cap h(a)\neq\emptyset\) iff \((a\times b)\cap z_q\neq\emptyset\). This is the represented inclusion used in the compatible closure \(\Cl_{U\otimes V}(\A\chutensor\B)\).

Because \(X,Y\) contain the empty and singleton anticliques, each singleton anticlique \(\{(\alpha,\beta)\}\) of \(U\otimes V\) determines a tensor state \(f_{\alpha,\beta}=([-]\{(\alpha,\beta)\}, \{(\alpha,\beta)\}[-])\) of \(\A\otimes\B\), explicitly
    \begin{eqnarray*}
f^1_{\alpha,\beta}(a)=
        \begin{cases}
            \{\beta\}\!\!\! & \text{ if }\alpha\in a     \\
            \emptyset       & \text{ if }\alpha\not\in a
        \end{cases} && \qquad\qquad
f^2_{\alpha,\beta}(b)=
        \begin{cases}
            \{\alpha\}\!\!\! & \text{ if }\beta\in b     \\
            \emptyset        & \text{ if }\beta\not\in b .
        \end{cases}
    \end{eqnarray*}
These values are empty or singleton anticliques, hence belong to the corresponding state sets; and \(b\cap f^1_{\alpha,\beta}(a)\neq \emptyset\) iff \(\alpha\in a\) and \(\beta\in b\), iff \(a\cap f^2_{\alpha,\beta}(b)\neq\emptyset\). Likewise \(f_{\emptyset}=([-]\emptyset,\emptyset[-])\) is a tensor state represented by the empty anticlique.

Define
    \[
       \theta:\closure{A\times B}\to\cliquesof{U\tensor V},
       \qquad
       \theta\Bigl(\bigcup_i(a_i,b_i)\Bigr)=\bigcup_i(a_i\times b_i),
    \]
and
    \[
       \phi:\anticliquesof{U\tensor V}\to\closure{\tstates},
       \qquad
       \phi(z)=
       \begin{cases}
          f_{\emptyset} & z=\emptyset,\\
          \bigcup_{(\alpha,\beta)\in z} f_{\alpha,\beta} & z\neq\emptyset.
       \end{cases}
    \]
In the second line the union is taken in the represented closure, after identifying \(f_{\alpha,\beta}\) with its singleton represented anticlique \(\{(\alpha,\beta)\}\); this family is state-compatible, its union being \(z\), an anticlique.  Thus \(\phi(z)\) is a closure state whose represented anticlique is exactly \(z\). These maps are bijections.  A closure point of \(\A\otimes\B\) is, by definition, a compatible union of rectangles, hence a clique of \(U\otimes V\), and \(\theta\) is just that represented union.  It is therefore well defined independently of the chosen compatible decomposition of \(P\), and injective because represented closure points are token subsets with the intersection matrix. Conversely, because \(\A\) and \(\B\) contain singleton cliques, every nonempty clique \(c\subseteq U\otimes V\) is the compatible union of the singleton rectangles \((\{\alpha\},\{\beta\})\) for \((\alpha,\beta)\in c\), while the empty clique is represented by the singleton family containing the empty tensor point \((\emptyset,\emptyset)\).  Thus \(\theta\) is surjective.  The state argument is dual in form but uses the tensor-state representation just proved: a closure state is a compatible union of anticliques \(z_q\), hence an anticlique of \(U\otimes V\), while every anticlique \(z\) is the compatible union of its singleton-token states \(f_{\alpha,\beta}\); injectivity follows again from equality of the represented token subset. Hence \(\phi\) is bijective.

Finally $(\theta,\phi)$ is a $\Chu$ morphism.  Let \(P\in \closure{A\times B}\) be represented by a compatible family \(\{(a_i,b_i)\}_{i\in I}\), and let \(z\in\anticliquesof{U\tensor V}\). By the closure matrix, and using that \(f_{\emptyset}\) meets no point,
    \[
       \closure t\bigl(P,\phi(z)\bigr)=1
       \quad\Longleftrightarrow\quad
       \exists i\in I,\;(\alpha,\beta)\in z\text{ such that }
       t((a_i,b_i),f_{\alpha,\beta})=1 .
    \]
For a singleton state \(f_{\alpha,\beta}\), the tensor matrix gives \(t((a_i,b_i),f_{\alpha,\beta})=1\) iff \(\alpha\in a_i\) and \(\beta\in b_i\).  Thus the displayed condition is equivalent to
    \[
       z\cap\bigcup_{i\in I}(a_i\times b_i)\neq\emptyset,
    \]
i.e.\ to \(z\cap\theta(P)\neq\emptyset\).  This is precisely the intersection matrix \(\sqcap\) of \(\lsembof{U\tensor V}\).  Hence \((\theta,\phi)\) is the required isomorphism.
\end{proof}

\begin{proposition}\label{prop:closureiso}
Let $F$ be an $n$-ary MLL formula, $\boldU=(U_1,\ldots,U_n)$ for coherence spaces $U_i\in\Coh$, and $\lsemb\boldU=(\lsemb U_1,\ldots,\lsemb U_n)$.
Then
\[
 \Cl_{F\boldU}\bigl(F(\lsemb\boldU)\bigr)\cong\lsembof{F\boldU},
\]
where $F$ is interpreted on the left as an MLL operation in $\Chu$, and on the right as an MLL operation in $\Coh$.  The closure is taken on the canonical represented image of the biextensional collapse of \(F(\lsemb\boldU)\) inside \(\lsemb(F\boldU)\), established in the induction below.
\end{proposition}
\begin{proof}
We argue by induction on $F$, maintaining the invariant that the canonical representation maps identify the biextensional collapse of \(F(\lsemb\boldU)\) with a generating subspace of \(\lsemb(F\boldU)\) having the following \emph{containment and separation} properties:
\begin{enumerate}
\item it is atomically represented in \(F\boldU\);
\item \emph{(containment)} every two-token clique of \(F\boldU\) is contained
      in a point, and every two-token anticlique in a state; and
\item \emph{(separation)} every two-token clique \(\{\gamma,\gamma'\}\) is
      contained in \(p\cup p'\) for disjoint points \(p\ni\gamma\),
      \(p'\ni\gamma'\) with \(p\cup p'\) again a point; dually, every
      two-token anticlique \(\{\delta,\delta'\}\) is contained in \(y\cup y'\)
      for disjoint states \(y\ni\delta\), \(y'\ni\delta'\) with \(y\cup y'\)
      again a state.
\end{enumerate}
Clauses (1) and the point side of (2) are the hypotheses of Lemma~\ref{lemma:closure}; the separation clause~(3) is not needed for the lemma but is re-established in the tensor step below, where it propagates the invariant.  The invariant is self-dual under \((-)\perp\), which exchanges its point and state clauses; since \((-)\perp\) also commutes with closure (Lemma~\ref{lemma:closure-properties}(3)), the par constructor reduces to the tensor case by transport along \((-)\perp\), carried out at the end of the proof.  The induction proper therefore treats only the atomic and tensor constructors.

For the atomic case the formula is a single literal.  A positive literal \(F=P_i\) gives \(F(\lsemb\boldU)=\lsembof{U_i}\); a negative literal \(F=P_i\perp\) gives \(F(\lsemb\boldU)=\lsembof{U_i}\perp=\lsembof{U_i\perp}\), the same situation over the coherence space \(U_i\perp\) (using that \(\lsemb\) commutes with \((-)\perp\)), so it suffices to treat \(F=P_i\).  The space \(\lsembof{U_i}\) already has all cliques as points and all anticliques as states, so \(\Cl_{U_i}(\lsembof{U_i})=\lsembof{U_i}\) because the compatible closure of a Lafont--Streicher space (which already contains all cliques and anticliques as points and states) is itself; clauses (1)--(2) are then immediate.  For (3), a two-token anticlique \(\{\delta,\delta'\}\) splits as the disjoint singleton states \(\{\delta\},\{\delta'\}\) with union \(\{\delta,\delta'\}\), itself a state; dually for cliques.

For the tensor case \(F=G\otimes H\), write \(\A=G(\lsemb\boldU)\) and \(\B=H(\lsemb\boldU)\), with token sets \(G\boldU\) and \(H\boldU\).  By induction \(\A,\B\) enjoy (1)--(3).  In particular the empty and singleton generators and the two-token-clique-in-a-point clause are precisely the hypotheses of Lemma~\ref{lemma:closure}, which therefore gives
\[
    \Cl_{G\boldU\otimes H\boldU}\bigl(G(\lsemb\boldU)\chutensor H(\lsemb\boldU)\bigr)
    \;\;\cong\;\;
    \lsembof{G\boldU\otimes H\boldU}.
\]
It remains to re-establish (1)--(3) for \(G\otimes H\), so that the induction may continue (the dual/par step below applies Lemma~\ref{lemma:closure} to \(G\perp,H\perp\), whose point-side hypotheses are the state-side clauses established here).

We use two elementary observations.  \emph{(i)}~If \(x\) is a state of \(\A\) and \(y\) a state of \(\B\), then the rectangle \(x\times y\) is the representing anticlique of a tensor state of \(\A\otimes\B\): it is an anticlique of \(G\boldU\otimes H\boldU\), and its rows \([a](x\times y)\in\{\emptyset,y\}\) and columns \((x\times y)[b]\in\{\emptyset,x\}\) are states; moreover \(b\cap[a](x\times y)\neq\emptyset\) iff \(a\cap(x\times y)[b]\neq\emptyset\), both sides being equivalent to \((a\times b)\cap(x\times y)\neq\emptyset\).  \emph{(ii)}~If \(y,y'\) are disjoint states of \(\B\) with \(y\cup y'\) an anticlique, then no point (clique) \(b\) of \(\B\) meets both \(y\) and \(y'\): tokens \(\delta\in b\cap y\) and \(\delta'\in b\cap y'\) would be distinct (as \(y\cap y'=\emptyset\)), coherent (both in the clique \(b\)), yet incoherent (distinct, both in the anticlique \(y\cup y'\)).  The same holds with \(\A\) in place of \(\B\).

For (1), \(G(\lsemb\boldU)\otimes H(\lsemb\boldU)\) is atomically represented: the empty and singleton token cliques and anticliques of \(G\boldU\otimes H\boldU\) are the tensor points \((\emptyset,\emptyset)\), \(\{\alpha\}\times\{\beta\}\) and the tensor states \(f_{\emptyset}\), \(f_{\alpha,\beta}\) built in the proof of Lemma~\ref{lemma:closure}.

\emph{Two-token cliques.}  Let \(\{(\alpha,\beta),(\alpha',\beta')\}\) be a two-token clique of \(G\boldU\otimes H\boldU\), so \(\alpha\coherent{}\alpha'\) and \(\beta\coherent{}\beta'\).  Containment (2) in the factors puts \(\{\alpha,\alpha'\}\) in a point \(a\) and \(\{\beta,\beta'\}\) in a point \(b\), so the tensor point \(a\times b\) contains both tokens.  For separation (3), the two tensor tokens being distinct, one factor pair is distinct, say \(\alpha\neq\alpha'\) (the other case is symmetric); factor separation splits \(\{\alpha,\alpha'\}\) as disjoint points \(a_1\ni\alpha\), \(a_2\ni\alpha'\) with \(a_1\cup a_2\) a point, and with a point \(b\ni\beta,\beta'\) the disjoint tensor points \(a_1\times b\), \(a_2\times b\) have union \((a_1\cup a_2)\times b\), again a point.

\emph{Two-token anticliques.}  Let \(z=\{(\alpha,\beta),(\alpha',\beta')\}\) be a two-token anticlique of \(G\boldU\otimes H\boldU\); its two tokens are distinct and incoherent, so \(\neg(\alpha\coherent{}\alpha')\) or \(\neg(\beta\coherent{}\beta')\).  By the symmetry between the factors we may assume \(\beta\strictincoherent{}\beta'\) (hence \(\beta\neq\beta'\)); the case \(\alpha\strictincoherent{}\alpha'\) is identical with \(\A,\B\) exchanged.  By state separation (3) in \(\B\), choose disjoint states \(y\ni\beta\), \(y'\ni\beta'\) of \(\B\) with \(y\cup y'\) a state, and set
\[
   z_q \;=\; (\{\alpha\}\times y)\;\cup\;(\{\alpha'\}\times y').
\]
This is an anticlique of \(G\boldU\otimes H\boldU\): any two distinct tokens of \(z_q\) have distinct second coordinates (within a single piece the first coordinate is fixed, while across the two pieces the second coordinates lie in the disjoint sets \(y\) and \(y'\)) and both these second coordinates lie in the anticlique \(y\cup y'\), so they are incoherent, and hence the two tensor tokens are incoherent (whatever \(\alpha,\alpha'\) are). Its rows are states of \(\B\): \([a]z_q\) is one of \(\emptyset\), \(y\), \(y'\), and \(y\cup y'\), according to which of \(\alpha,\alpha'\) lie in \(a\).  By~(ii) no point \(b\) of \(\B\) meets both \(y\) and \(y'\), so the columns \(z_q[b]\in \{\emptyset,\{\alpha\},\{\alpha'\}\}\) are states of \(\A\).  The tensor-state equation \(b\cap[a]z_q\neq\emptyset\iff a\cap z_q[b]\neq\emptyset\) is then automatic, both sides asserting \((a\times b)\cap z_q\neq\emptyset\); hence \(z_q\) is the representing anticlique of a tensor state, and \(z\subseteq z_q\) because \(\beta\in y\) and \(\beta'\in y'\).  Moreover the two pieces \(\{\alpha\}\times y\) and \(\{\alpha'\}\times y'\) are, by~(i) with the singleton-anticlique states \(\{\alpha\},\{\alpha'\}\) of \(\A\), disjoint tensor states (disjoint because \(\alpha\neq\alpha'\), or, when \(\alpha=\alpha'\), because \(y\cap y'=\emptyset\)) with union \(z_q\); this gives the containment (2) and separation (3) for the anticlique \(z\).  This re-establishes (1)--(3) for \(G\otimes H\).

Finally, the par case \(F=G\parr H\) follows by duality.  Writing \(G\parr H=(G\perp\otimes H\perp)\perp\) and using that closure and \(\lsemb\) commute with \((-)\perp\) (Lemma~\ref{lemma:closure-properties} and \(\lsembof{U}\perp=\lsembof{U\perp}\)), the dual case gives the invariant for \(G\perp\) and \(H\perp\); the tensor case just proved yields the isomorphism and the invariant for \(G\perp\otimes H\perp\); and the self-duality of the invariant transports both back to \(G\parr H\), giving \(\Cl_{(G\parr H)\boldU}\bigl((G\parr H)(\lsemb\boldU)\bigr)\cong\lsembof{(G\parr H)\boldU}\).
\end{proof}

For an MLL operation $F$, while $(F\circ \lsemb)$ and $(\lsemb \circ F)$ generally yield different Chu spaces, the isomorphism in Proposition~\ref{prop:closureiso} allows us to associate points and states of the former with those in the latter.  Write
\[
   \Theta_{F,\boldU}:\Cl_{F\boldU}\bigl(F(\lsemb\boldU)\bigr)
      \xrightarrow{\;\cong\;} \lsembof{F\boldU}
\]
for the canonical isomorphism constructed there.  Let \(j^{\rm pt}\) and \(j^{\rm st}\) send a raw point or state of \(F(\lsemb\boldU)\) to its represented separability class, embedded in the closure as a singleton family (Lemma~\ref{lemma:closure-properties}, first part).  Define the two components of the \defn{represented inclusion} by
\[
\begin{split}
 i^{\rm pt}_{F,\boldU}(a)
   &=\Theta^+_{F,\boldU}\bigl(j^{\rm pt}(a)\bigr),\\
 i^{\rm st}_{F,\boldU}(s)
   &=\bigl(\Theta^-_{F,\boldU}\bigr)^{-1}
       \bigl(j^{\rm st}(s)\bigr).
\end{split}
\]
The inverse in the state formula is forced by Chu variance: \(\Theta^-_{F,\boldU}\) maps states of \(\lsembof{F\boldU}\) back to closure states.  Together the two displayed functions, abbreviated \(i_{F,\boldU}\), realise every point and state of \(F(\lsemb\boldU)\) inside \(\lsembof{F\boldU}\).  They are represented data, not the two components of a single \(\Chu\) transform.  Neither need be injective on raw tensor tuples (empty rectangles are the standard counterexample); each factors through the biextensional collapse and is an inclusion there.  Like \(\Theta_{F,\boldU}\), they are therefore determined up to biextensional collapse.  We use \(\Theta_{F,\boldU}\) and \(i_{F,\boldU}\) in Definitions~\ref{defn:conjointness} and~\ref{defn:hatmap}.

\begin{definition} \label{defn:conjointness}

Given a point $\textbf{a}$ of $F(\lsemb\boldU)$, the point of \(\lsemb(F\boldU)\) \defn{conjoined with} \(\textbf a\) is \(i^{\rm pt}_{F,\boldU}(\textbf a)\).  Given a state \(s\) of \(F(\lsemb\boldU)\), the state of \(\lsemb(F\boldU)\) \defn{conjoined with} \(s\) is \(i^{\rm st}_{F,\boldU}(s)\), using \((\Theta^-_{F,\boldU})^{-1}\) as displayed above.
\end{definition}
Here we used the first part of Lemma~\ref{lemma:closure-properties}: represented separability classes embed as singleton-family points and states of the closure. As defined above, conjoining is a relation between Chu elements of the same type, one that is preserved under commutation of MLL operations and the $\lsemb$ embedding.

We also need a relation between Chu points and cliques of coherence spaces, likewise preserved under MLL operations; for example, Lemma~\ref{lem:lt-in-ls-embedding-dinat} soon identifies a $\Coh$ dinatural corresponding to a $\Chu$ logical element. We define that relation, associating cliques and anticliques to respectively any point and state in the $\lsemb$-embedding of a coherence space after applying an MLL operation.

\begin{definition} \label{defn:hatmap}
Given any point $\textbf{a}$ of $F(\lsemb\boldU)$ in $\Chu$, define the clique $\hat{\textbf{a}}$ of $F(\boldU)$ in $\Coh$, the \defn{clique associated with $\textbf{a}$}, as the clique whose $\lsemb$ embedding is the point of $\lsemb(F\boldU)$ that is conjoined with $\textbf{a}$. Given a state $s$ of $F(\lsemb\boldU)$, define likewise $\hat{s}$ in $F(\boldU)$ to be the \defn{anticlique associated with $s$}.  These are well defined up to biextensional collapse, consistent with our standing identification up to separability.

\end{definition}

\begin{lemma}\label{lem:hat-kernel}
Let \(F\) be an MLL formula and \(\boldU\in\Coh^n\).  Two points \(a,b\) of \(F(\lsemb\boldU)\) satisfy \(\hat a=\hat b\) if and only if they have equal rows in \(F(\lsemb\boldU)\); dually, two states \(s,t\) satisfy \(\hat s=\hat t\) if and only if they have equal columns.  Thus the hat map of Definition~\ref{defn:hatmap} identifies points and states of \(F(\lsemb\boldU)\) exactly up to the standing separability identification.
\end{lemma}
\begin{proof}
The represented inclusion of Proposition~\ref{prop:closureiso} preserves the matrix: the value of a point against a state of \(F(\lsemb\boldU)\) is \(1\) exactly when their represented clique and anticlique meet.  Hence points with the same hat have equal rows.  Conversely, by the atomic-representation invariant of Proposition~\ref{prop:closureiso}, for every token \(u\) of \(F(\boldU)\) there is a state \(s_u\) of \(F(\lsemb\boldU)\) whose hat is the singleton anticlique \(\{u\}\); equal rows against all these states force the two represented cliques to contain exactly the same tokens, so the hats are equal.  States are dual.
\end{proof}

The $\lsemb$ embedding of coherence spaces in Chu does not commute with an MLL operation $F$, as coherence spaces grow faster under the operation than the Chu spaces they embed to.  While we needed to enlarge the resulting Chu spaces via the closure construction in order to map all cliques in $F(\Coh)$ to Chu points, the hat map of Definition~\ref{defn:hatmap} does not need its full strength, since it goes the other way, from \Chu\ to \Coh.

\section{Semisimple full completeness} \label{sec:semisimple-full-completeness}

An MLL formula is \defn{semisimple} if it is of the form $\bigparr_{i\le m}\bigl(\;\bigotimes_{j\le k_i}{L_{ij}}\bigr)$ where $L_{ij}$ are literals, with any bracketing and order of the pars and of the factors of each tensor. Throughout this section, the arity of a formula lists exactly the propositional variables that occur in it; unused formal coordinates are omitted.

We first show that any semantic proof (logical element) $\eta$ of an MLL formula $F$ in $\Chu$ can be pulled back to a semantic proof $\hat{\eta}$ of $F$ in $\Coh$.

The primary attraction of $\Coh$ is the existence of full completeness results for MLL with mix, for example \cite{Aud97}, which allow us to assign a mix proof net to every logical element in $\Chu$.

The passage through $\Coh$ initially yields an MLL+mix proof net, so the first task after extraction is to rule out any use of mix.  We syntactically unfold the local maps associated with the clauses so that all intermediate evaluations are made explicit, and construct, for each propositional variable, one Chu relation from its coherence-space interpretation to its value in an arbitrary Chu tuple.  A parity test at a finite self-dual Chu space, transported through these relations, is inconsistent on every component of the clause graph that avoids a chosen root clause.  Thus the extracted mix proof net is connected under all switchings and is a mix-free proof net.

Proposition~\ref{prop:agreement-on-coh-image} identifies the logical element, up to separability, with the Chu denotation of the extracted proof net on the Lafont--Streicher image, and Proposition~\ref{prop:spreading} uses the same lifting machinery to spread that agreement to arbitrary Chu interpretations.  This completes the semisimple full-completeness argument.

We use the hat map $(\hat{-})$ of Definition~\ref{defn:hatmap}, taking points $a$ of $F(\lsemb\boldU)$ in $\Chu$ to cliques $\hat{a}$ of $F(\boldU)$ in $\Coh$, then define $\hat{\eta}$ componentwise by $\hat{\eta}_\boldU=\hat{\eta_{\sublsemb\boldU}}$.

\subsection{Mix proof nets via \texorpdfstring{$\Coh$}{Coh}}\label{sec:mix-proof-nets-via-Coh}

This section associates a mix proof net $\pi_{\eta}$ with every Chu logical element $\eta$, by passing into $\Coh$ and appealing to full completeness for MLL with mix \cite{Aud97}.  We identify in Lemma~\ref{lem:lt-in-ls-embedding-dinat} the promised transformation $\hat{\eta}$ in \Coh\ that corresponds to each logical element in \Chu, and show dinaturality of that transformation.

To show that the hexagon identity of dinaturality applies to that transformation, we show first that the relevant partial action of MLL operations in \Coh\ commutes with the corresponding $\lsemb$-embedded action on conjoined points and states.

\begin{conv}\label{conv:F-partial-functorial-action}
In the mixed-variance notation $F(\boldU,\boldV)$, the first tuple supplies the negative occurrences and the second the positive occurrences, as in Lemma~\ref{lem:logical-implies-dinatural}. The hats on $F(\lsemb\boldU,\lsemb\boldV)$ are those of Definition~\ref{defn:hatmap} applied to the formula obtained by replacing each negative literal $P_j\perp$ by $(P_j')\perp$, with fresh $P_j'$. For this purpose we regard the renamed formula as $2n$-ary, allowing unused coordinates as in Section~\ref{sec:categorical-semantics}; Proposition~\ref{prop:closureiso} and Lemma~\ref{lem:hat-kernel} apply to it. We use $F$ both for an MLL formula and for its interpretation as an MLL operator in $\Chu$ or in $\Coh$, relying on context to disambiguate.  For a morphism $f$ we write $Ff$ for the partial action of $F$ determined by $f$: when $F$ is single-variance this is its ordinary covariant or contravariant action. When $F$ is of mixed variance there is no single covariant action $F\vecA\to F\vecB$, and $Ff$ denotes the relevant leg $F(f,\mathrm{id})$ or $F(\mathrm{id},f)$, as fixed by the source and target of the displayed expression.
\end{conv}

\begin{proposition} \label{prop:F-LS-commute-on-f}
Let $F$ be an MLL formula.  Let $\boldU$ and $\boldV$ be tuples of coherence spaces of the appropriate arity with $U_j=V_j$ for all $j\neq i$, and let \(f\colon U_i\to V_i\) be a \(\Coh\)-morphism in the remaining component~$i$.  Fix one of the partial functorial actions of \(F\) determined by \(f\), written \(F\!f\) as in Convention~\ref{conv:F-partial-functorial-action}, and write
    \[
        F\!f:X_{\Coh}\longrightarrow Y_{\Coh}
    \]
for its source and target in \(\Coh\).  Let
    \[
        F(\lsemb f):X_{\Chu}\longrightarrow Y_{\Chu}
    \]
be the corresponding Chu morphism, where \(X_{\Chu}\) and \(Y_{\Chu}\) are obtained from \(X_{\Coh}\) and \(Y_{\Coh}\) by replacing each coherence-space argument by its Lafont--Streicher image.

Then \(\lsemb(F\!f)\) and \(F(\lsemb f)\) agree after passage through the represented inclusions induced by the closure isomorphisms of Proposition~\ref{prop:closureiso}. Explicitly, if \(a\in\points{X_{\Chu}}\) and \(b={[F(\lsemb f)]}^+(a)\), then
    \[
        [\hat{a}]F\!f=\hat{b},
    \]
where the hats are the hat maps into \(X_{\Coh}\) and \(Y_{\Coh}\), respectively.  Dually, if \(s\in\states{Y_{\Chu}}\) and \(t={[F(\lsemb f)]}^-(s)\), then
    \[
        F\!f[\hat{s}]=\hat{t},
    \]
where the hats are now the corresponding anticlique maps.  Here \([{-}]F\!f\) and \(F\!f[{-}]\) are, respectively, the clique and anticlique actions of the \(\Coh\)-morphism \(F\!f\).
\end{proposition}

\begin{proof}
We prove the point and state assertions simultaneously by induction on \(F\).  At a literal the chosen partial action is \(f\), the identity, or its dual.  The assertion is then the definition of \(\lsemb f\), using that \(\lsemb\) commutes with duality.

Suppose \(F=G\tensor H\).  Write the chosen actions on the two factors as \(g\) and \(h\), allowing either one to be an identity.  A point \((a,b)\) of \(X_{\Chu}=X_G\tensor X_H\) is represented in \(\lsembof{X_{\Coh}}\) by the rectangle \(\hat a\times\hat b\).  The tensor of linear maps acts componentwise, so the point induction hypotheses give
\[
 [\,\hat a\times\hat b\,](g\tensor h)
   =[\hat a]g\times[\hat b]h
   =\widehat{[\,G(\lsemb f)\,]^+(a)}
      \times\widehat{[\,H(\lsemb f)\,]^+(b)}.
\]
The last rectangle is exactly the point representing \([\,F(\lsemb f)\,]^+(a,b)\), by the tensor stage of the canonical represented inclusion in Proposition~\ref{prop:closureiso}.  This proves the point assertion at the tensor step.  The point assertion for a dual \(G^\bot\) is the state induction hypothesis for \(G\), since both the partial action and the represented inclusion are dualized. The par case follows from \(G\parr H=(G^\bot\tensor H^\bot)^\bot\).

It remains to justify the state assertion at each induction step; the same argument works uniformly once its point assertion has been proved. Put \(l=F\!f\) and \(L=F(\lsemb f)\).  By the atomic-representation invariant of Proposition~\ref{prop:closureiso}, for every token \(u\in\tokens{X_{\Coh}}\) there is a point \(a_u\in\points{X_{\Chu}}\) whose representing clique is the singleton \(\hat a_u=\{u\}\). For \(s\in\states{Y_{\Chu}}\) and \(t=L^-(s)\), the elementary clique--anticlique adjunction for a linear map, the point assertion, and Chu adjointness give
\[
\begin{array}{rcl}
 u\in l[\hat s]
 &\Longleftrightarrow&
 [\{u\}]l\cap\hat s\ne\emptyset\\
 &\Longleftrightarrow&
 \widehat{L^+(a_u)}\cap\hat s\ne\emptyset\\
 &\Longleftrightarrow&
 L^+(a_u)\cdot s=1\\
 &\Longleftrightarrow&
 a_u\cdot L^-(s)=1\\
 &\Longleftrightarrow&
 \{u\}\cap\hat t\ne\emptyset\\
 &\Longleftrightarrow&u\in\hat t.
\end{array}
\]
Thus \(l[\hat s]=\hat t\) token by token.  This proves the state assertion, closes every induction step, and completes the simultaneous induction.
\end{proof}

We use this result and the dinaturality of every Chu logical element (Lemma~\ref{lem:logical-implies-dinatural}) to show dinaturality of $\hat{\eta}$ in \Coh.

\begin{lemma} \label{lem:lt-in-ls-embedding-dinat}
Let $F$ be an MLL formula.  Every logical element $\eta:\oneop\to F$ in $\Chu$ gives rise to a dinatural transformation $\hat{\eta}:\cohunit \to F$ in $\Coh$.
\end{lemma}
\begin{proof}

First take a \Coh\ morphism $f:\boldU \to \boldV$ changing only one coordinate, and define $\hat{\eta}_{\boldU}=\hat{\eta_{\sublsemb{\boldU}}}$ and $\hat{\eta}_{\boldV}=\hat{\eta_{\sublsemb{\boldV}}}$.  Since the source of $\eta$ is the constant Chu tensor-unit operation $\oneop$, its dinaturality hexagon \cite{BFSS90} reduces to the following square in \Chu, which commutes by Lemma~\ref{lem:logical-implies-dinatural}:
\[
\begin{tikzcd}[row sep=3em, column sep=3em]
 & F(\lsemb\boldU,\lsemb\boldU)
       \arrow[rd, "{F(\mathit{id},\mathrm{LS}\,f)}"] & \\
\oneop \arrow[ru, "\eta_{\sublsemb\boldU}"]
        \arrow[rd, "\eta_{\sublsemb\boldV}"']
 & & F(\lsemb\boldU,\lsemb\boldV) \\
 & F(\lsemb\boldV,\lsemb\boldV)
       \arrow[ru, "{F(\mathrm{LS}\,f,\mathit{id})}"'] &
\end{tikzcd}
\]
We must show that the corresponding square in \Coh\ commutes:
\[
\begin{tikzcd}[row sep=3em, column sep=3em]
 & F(\boldU,\boldU) \arrow[rd, "{F(\mathit{id},f)}"] & \\
\cohunit \arrow[ru, "\hat\eta_{\boldU}"]
         \arrow[rd, "\hat\eta_{\boldV}"']
 & & F(\boldU,\boldV) \\
 & F(\boldV,\boldV) \arrow[ru, "{F(f,\mathit{id})}"'] &
\end{tikzcd}
\]

By Definition~\ref{defn:hatmap}, $\widehat{\eta}_{\mathbf U}$ is obtained by applying the represented inclusion $i_{F,\mathbf U}$ to the point selected by $\eta_{\lsembof{\boldU}}$ and then regarding the resulting Lafont--Streicher point as a clique, and likewise for $\mathbf V$. Proposition~\ref{prop:F-LS-commute-on-f} shows that these represented inclusions are compatible with the $\Coh$ legs $F(f,\id)$ and $F(\id,f)$ and with the corresponding $\Chu$ legs in the \Chu\ square.

Hence, by Proposition~\ref{prop:F-LS-commute-on-f} applied to the points selected by \(\eta_{\sublsemb\boldU}\) and \(\eta_{\sublsemb\boldV}\), each composite in the \Coh\ square selects the hat of the point of \(F(\lsemb\boldU,\lsemb\boldV)\) selected by the corresponding composite in the \Chu\ square.  The two composites in the \Chu\ square select the same point, because that diagram commutes (Lemma~\ref{lem:logical-implies-dinatural}), so the two composites in the \Coh\ square select the same clique of \(F(\boldU,\boldV)\).  A morphism out of the unit \(\cohunit\) of \(\Coh\) is determined by its clique, so the \Coh\ square commutes.

For a family out of the constant unit, the dinaturality equations are closed under composition of parameter morphisms, by functoriality and the commutation of the two argument actions of \(F\). Every morphism of tuples is a composite of morphisms changing one coordinate, so \(\hat\eta\) is dinatural.

\end{proof}

With $\hat\eta$ now available at every coherence-space tuple, we can record the equivalence in which the general result of Section~\ref{sec:full-completeness-at-higher-types} is stated.

\begin{definition}\label{defn:coh-observational-equality}
Let \(F\) be an MLL formula, and let \(\eta,\theta:\oneop\to F\) be elements of \(F\) in \(\Chu\).  We say that \(\eta\) and \(\theta\) are \defn{observationally equal over coherence spaces}, and write \(\eta\equiv_{\Coh}\theta\), when
\[
 \hat\eta_{\boldU}=\hat\theta_{\boldU}\qquad(\boldU\in\Coh^n),
\]
where \(\hat\eta_{\boldU}=\widehat{\eta_{\lsemb\boldU}}\) as above.  For logical elements this says that \(\hat\eta=\hat\theta\) as dinatural transformations \(\cohunit\to F\) in \(\Coh\) (Lemma~\ref{lem:lt-in-ls-embedding-dinat}).
\end{definition}

\begin{rem}\label{rem:coh-observational-vs-separability}
By Lemma~\ref{lem:hat-kernel}, \(\eta\equiv_{\Coh}\theta\) holds exactly when \(\eta_{\lsemb\boldU}\) and \(\theta_{\lsemb\boldU}\) have equal rows in \(F(\lsemb\boldU)\) for every \(\boldU\in\Coh^n\).  Thus \(\equiv_{\Coh}\) is the restriction, to the tuples of \(\Cohimage^n\), of the standing identification up to separability of Convention~\ref{conv:separability}: elements identified up to separability are observationally equal over coherence spaces, and the converse holds for the logical elements of \(F\) exactly when every logical element of \(F\) is determined, up to separability, by its restriction to \(\Cohimage^n\).  Proposition~\ref{prop:spreading} establishes this determination for semisimple \(F\).  Whether it holds at every \(F\) is Open Problem~\ref{oprob:coh-observational-vs-separability}.
\end{rem}
\subsection{The passage through \texorpdfstring{$\Coh$}{Coh} and the role of logicality}\label{subsec:Tan-logicality-role}

We need the following form of Tan's extraction theorem: a dinatural family that is nonempty at every tuple of coherence spaces with nonempty webs is the denotation of a unique MLL+mix proof net. Lemma~\ref{lem:tan-nonempty-extraction} states this form precisely and checks that Tan's argument applies on the indicated subcategory. Lemma~\ref{lem:hat-eta-nontrivial} first establishes its nonemptiness hypothesis for the observation of a Chu logical element.

\begin{lemma}\label{lem:hat-eta-nontrivial}
Let \(F\) be a unit-free MLL formula and \(\eta:\oneop\to F\) a Chu logical element.  If every coherence space in \(\boldU=(U_1,\ldots,U_n)\) has nonempty web, then the clique \(\hat\eta_{\boldU}\) is nonempty.
\end{lemma}
\begin{proof}
Let
\[
 \mathsf N=(\{\bullet\},[1],\{\bullet\})
\]
be the one-point, one-state Chu space with matrix entry \(1\). It is self-dual, and every tensor or par of copies of \(\mathsf N\) is canonically \(\mathsf N\).  Choose a token \(u_p\in\tokens{U_p}\) for each \(p\), and define a Chu relation
\[
 S_p:\mathsf N\relto\lsembof{U_p}
\]
by
\[
 \bullet\;S_p^+\;a\quad\Longleftrightarrow\quad u_p\in a,
 \qquad
 \bullet\;S_p^-\;x\quad\Longleftrightarrow\quad u_p\in x.
\]
This satisfies relation adjointness: whenever both displayed relations hold, the clique \(a\) and anticlique \(x\) meet at \(u_p\), so both matrix entries are \(1\).

For every subformula \(H\), let \(u_H\) be the token of \(H(\boldU)\) obtained recursively from the selected \(u_p\)'s; duality leaves the token unchanged and tensor or par pairs the two selected factor tokens.  We claim simultaneously that
\begin{equation}
\begin{split}
 \bullet\;H(\vec S)^+\;a
   &\quad\Longleftrightarrow\quad u_H\in\hat a,\\
 \bullet\;H(\vec S)^-\;x
   &\quad\Longleftrightarrow\quad u_H\in\hat x.
\end{split}
\label{eq:principal-token-relation}
\end{equation}
For a literal this is the definition of \(S_p\), with the two clauses exchanged at negative polarity.  The positive tensor clause follows because a represented rectangle contains \((u_G,u_H)\) exactly when its two factors contain \(u_G\) and \(u_H\).

For the negative tensor clause, represent a target tensor state by its anticlique \(z\).  The first two-sorted-homomorphism condition says that, for every represented \(G\)-point containing \(u_G\), the corresponding \(G\)-indexed section of \(z\) must contain \(u_H\). Taking the singleton point \(\{u_G\}\) shows that this is equivalent to \((u_G,u_H)\in z\), and that membership conversely makes the condition hold for every such point.  The second two-sorted-homomorphism condition gives the same equivalence after exchanging \(G\) and \(H\).  This proves both tensor clauses. Duality exchanges the two clauses, and par follows by De~Morgan duality.  The claim follows by structural induction.

Apply the positive logicality square for \(\eta\) to the tuple \(\vec S\).  The value \(F(\mathsf N,\ldots,\mathsf N)\) has one point, so the component of \(\eta\) there is that point.  The constant source operation relates its unique point to itself; logicality and \eqref{eq:principal-token-relation} therefore give
\[
 u_F\in\hat\eta_{\boldU}.
\]
Thus \(\hat\eta_{\boldU}\ne\emptyset\).
\end{proof}

Tan calls a relational transformation trivial when all its components are empty \cite[p.~34]{Aud97}; non-triviality in that sense means that the family is not identically empty. Her discussion of $\GRel$ instead describes a non-trivial transformation as having a nonempty relational component at every tuple \cite[p.~37]{Aud97}. We use the latter, componentwise hypothesis, supplied by Lemma~\ref{lem:hat-eta-nontrivial}. Let \(\Coh^\times\) be the full subcategory of coherence spaces with nonempty webs. It is closed under duality, tensor and par and contains the tensor unit, so it inherits the \(*\)-autonomous structure and mix from \(\Coh\). The next lemma gives the required extraction on this subcategory; empty-web tuples are handled after its proof.

\begin{lemma}[Tan extraction on nonempty webs]
\label{lem:tan-nonempty-extraction}
Let \(F\) be a unit-free MLL formula whose distinct propositional variables are exactly \(P_1,\ldots,P_n\), and number its \(p\) literal occurrences from left to right.  Let \(\alpha:\cohunit\to F\) be dinatural on \((\Coh^\times)^n\), and suppose that \(\alpha_{\boldU}\ne\emptyset\) for every \(\boldU\in(\Coh^\times)^n\).  Then there is a unique fixed-point-free involution \(\Lambda:\{1,\ldots,p\}\to\{1,\ldots,p\}\), matching occurrences of the same variable at opposite polarities, such that
\begin{equation}
 \alpha_{\boldU}
 =
 \{x\in\tokens{F(\boldU)}:
       x_{\Lambda(i)}=x_i\text{ for every }1\leq i\leq p\}
 \qquad
 \bigl(\boldU\in(\Coh^\times)^n\bigr).
\label{eq:tan-linked-coordinate-clique}
\end{equation}
Here \(x_i\) is the \(i\)th atomic coordinate under the canonical flattening of the web of \(F(\boldU)\); the displayed equality is well typed because duality does not change a web.  Moreover, \((F,\Lambda)\) is acyclic under every Danos--Regnier switching and is the unique MLL+mix proof net whose \(\Coh\)-denotation is \(\alpha\) on \((\Coh^\times)^n\).
\end{lemma}

\begin{proof}
Tan's proof adapts to the indicated full subcategory.  She first shows that the underlying relation of a component depends only on the webs of its arguments.  Her comparison object is the complete graph on the same carrier (Theorem~2.3.4 of \cite{Aud97}); the comparison object therefore remains in \(\Coh^\times\) when the carrier is nonempty.  Conversely, every relation \(R:A\relto B\) between nonempty sets is a linear map from the edgeless coherence space on \(A\) to the complete coherence space on \(B\). Web-independence and dinaturality along these maps therefore produce a dinatural relational family on the full subcategory \(\Rel^\times\) of nonempty sets. This category inherits the compact closed structure of \(\Rel\): it contains the tensor unit and is closed under the tensor product (Cartesian product of sets) and duals. Lemma~0.4.3 of \cite{Aud97} identifies the family with a natural transformation between the tensor products of the negative and positive factors.

The permutation argument of Tan's Theorems~2.1.1 and~2.1.4 relativizes to \(\Rel^\times\) as follows.  Write \(N_q\) and \(Q_q\) for the negative and positive occurrences, respectively, of variable \(q\).  Put every carrier equal to a singleton and substitute the empty endorelation in coordinate \(q\), with identities in all other coordinates.  On the two sides of the naturality square, the induced product relation is empty precisely when \(N_q\), respectively \(Q_q\), is nonempty.  Since the component relation is nonempty, naturality gives
\[
 N_q=\emptyset\quad\Longleftrightarrow\quad Q_q=\emptyset.
\]
Each listed variable \(P_q\) occurs in \(F\), so \(N_q\) and \(Q_q\) are not both empty.  The displayed equivalence therefore makes both nonempty: every variable occurs at both polarities.  This singleton assignment is the filler needed for a sort initially absent from one side; the empty relation, although it has no pairs, is a morphism between its nonempty carrier objects and detects the unmatched occurrence.

Now choose, for every \(q\), the nonempty carrier \(A_q=\{a_i:i\in N_q\}\), with all \(a_i\) distinctly tagged.  Put \(N=\bigcup_qN_q\), and let \(a=(a_i)_{i\in N}\) be the resulting generic source tuple.  If no target tuple were related to \(a\), naturality along the total relations \(A_q\relto B_q\) would force the component at every tuple of nonempty carriers \(\boldB\) to be empty, contrary to the hypothesis.  Hence \(a\) is related to some \(b\).  Deleting \((a_i,a_i)\) from the identity relation on \(A_q\) and applying Tan's naturality argument shows that every \(a_i\) occurs in \(b\); otherwise one side retains \((a,b)\) and the other does not.  Thus the number of source factors is at most the number of target factors.  Applying the same argument to the converse natural transformation gives the reverse inequality.  The factor counts are therefore equal, and typedness makes \(b\) a type-respecting permutation of \(a\).  Finally the relations
\[
 U_q=\{(a_i,c_i):i\in N_q\}:A_q\relto C_q
\]
propagate that permutation to every source tuple \(c\) over arbitrary nonempty carriers.  For these relations, the image of \(a\) is exactly \(\{c\}\). Naturality therefore identifies the outputs at \(c\) with the images of the outputs at \(a\), so every pair belongs to one of the permutation graphs already obtained.  This yields Tan's union of type-respecting factor permutations.  Every carrier used here is nonempty; a deletion relation may itself be empty, but \(\Rel^\times\) restricts objects, not morphisms.

For the coherence-space refinement, Tan uses the edgeless graph on each chosen carrier (Lemma~2.3.5 of \cite{Aud97}).  Those carriers are nonempty by the preceding paragraph.  Fixing all negative coordinates, her product anticlique meets the component clique in at most one token tuple, so the underlying relation is single-valued; dually, fixing the positive coordinates makes it injective.  It is therefore a partial isomorphism.  On the generic carriers above, a union of two different permutations would send \(a\) to two distinct targets and would not be single-valued.  Hence exactly one permutation remains.  Tan's conversion of that permutation into a fixed-point-free involution gives the unique \(\Lambda\) and the full equality \eqref{eq:tan-linked-coordinate-clique}.

Finally, in Tan's acyclicity proof (Theorem~2.3.8 of \cite{Aud97}) every variable is instantiated at her four-point self-dual test space, and the literals outside the proposed cycle are discharged by singleton anticliques of that space, combined by mix (Proposition~2.3.6 of \cite{Aud97}); Lemma~2.3.7 of \cite{Aud97} then gives the contradiction.  Thus every object in the proof of her Theorem~2.3.8 has nonempty web and every operation remains internal to \(\Coh^\times\). The preliminary reduction of Theorem~2.2.8 of \cite{Aud97} also preserves the hypotheses: its structural maps, weak distributivity and mix are natural, so their composite with \(\alpha\) is dinatural, and they act on webs by token bijections, so every component remains nonempty.  The same contradiction proves acyclicity here.  By the acyclicity criterion of Fleury and Retor\'e \cite{FR94}, \((F,\Lambda)\) is therefore an MLL+mix proof net, and by the uniqueness of \(\Lambda\) in \eqref{eq:tan-linked-coordinate-clique} it is the only one whose \(\Coh\)-denotation is \(\alpha\) on \((\Coh^\times)^n\) (as recorded after this proof, the \(\Coh\)-denotation of an MLL+mix proof net is its linked-coordinate set).
\end{proof}

By Lemma~\ref{lem:lt-in-ls-embedding-dinat}, \(\hat\eta\) is dinatural, and by Lemma~\ref{lem:hat-eta-nontrivial} its restriction to \((\Coh^\times)^n\) satisfies the componentwise nonemptiness hypothesis of Lemma~\ref{lem:tan-nonempty-extraction}.  Let \((F,\Lambda_\eta)\) be the unique MLL+mix proof net supplied by that lemma.

For any linking \(\Lambda\) of an MLL formula \(F\) and any \(\boldU\in\Coh^n\), we call the set on the right of \eqref{eq:tan-linked-coordinate-clique} the \defn{linked-coordinate set} of \(\Lambda\) at \(\boldU\).  When \((F,\Lambda)\) is an MLL+mix proof net, this set is, by induction on any MLL+mix sequentialization of the net \cite{FR94}, the coherence-space interpretation of that sequentialization \cite{Gir87}, hence a clique of \(F(\boldU)\); it is the \(\Coh\)-denotation \(\llbracket(F,\Lambda)\rrbracket^\Coh_{\boldU}\) used in Lemma~\ref{lem:tan-nonempty-extraction}, and for a mix-free proof net it is also the \(\Coh\) interpretation of every System~S sequentialization (Lemma~\ref{lem:cross}).  For an arbitrary linking it need not be a clique: for the formula \(P\perp\tensor P\) with its only linking, and \(P\) interpreted by the coherence space \(U\) with two strictly incoherent tokens \(0,1\), it is \(\{(0,0),(1,1)\}\), which is not a clique of \(U\perp\tensor U\) because \(0\) and \(1\) are strictly incoherent in \(U\).  The restriction to \((\Coh^\times)^n\) loses no component information.  If some \(U_q\) has empty web, then the web of \(F(\boldU)\) is empty: each listed variable \(P_q\) occurs in \(F\), and the web of a unit-free formula is a Cartesian product of its literal webs.  Both \(\hat\eta_{\boldU}\) and the denotation of \((F,\Lambda_\eta)\) are then the unique empty clique.  Consequently
\begin{equation}
 \hat\eta_{\boldU}
 =
 \llbracket(F,\Lambda_\eta)\rrbracket^\Coh_{\boldU}
 \qquad(\boldU\in\Coh^n).
\label{eq:extracted-net-denotation}
\end{equation}

\begin{definition}\label{pi-in-coh}
Define the \defn{mix proof net $\proofof{\eta}$ associated with $\eta$} to be the net \((F,\Lambda_\eta)\) supplied by Lemma~\ref{lem:tan-nonempty-extraction}.
\end{definition}

It remains to refute mix in \(\Chu\) and then to show that the resulting proof net determines the original Chu element beyond \(\lsembof{\Coh}\).  We first develop the variable-indexed incidence lifting needed for the direct connectedness test; the same machinery will later transport agreement up to separability between two logical elements from the \(\Coh\)-image to arbitrary Chu interpretations.

\subsection{Incidence lifting and the connectedness test}\label{subsec:incidence-lifting-connectedness}
Both the direct connectedness test and the later extension of agreement between logical elements beyond the $\Coh$-image use the same variable-indexed lifting machinery. Given an arbitrary tuple $\vecA\in\Chu^n$ and a family of clause maps, we construct a tuple $\vecB$ in the $\Coh$-image and relations from $\vecB$ to $\vecA$ along which the prescribed clause data can be lifted.

The action of MLL operations on Chu relations (Section~\ref{subsec:logical-transformations}), used to define logicality, supplies one relation for each propositional variable rather than one for each literal occurrence, and forces the dual relation at every negative occurrence. Accordingly, for each $P_p$ the construction uses one coherence space $U_p$ and one Chu relation $R_p:\lsembof{U_p}\relto\A_p$; the same $U_p$ handles both polarities, with rows and columns exchanged at negative occurrences.

The lifting argument has three stages.  We first build ordered incidence spaces that realize the required row and column data with compatible linear orders across input coordinates and their partial evaluations; Lemma~\ref{lem:ordered-incidence-cyclic-comparison} supplies the required ordering scheme.  We then assemble these incidence spaces into the variable-indexed formal unfolding.  Finally, self-dual parity states turn that unfolding into the connectedness test.

\begin{definition}[Ordered incidence space]
\label{def:ordered-incidence-space}
Let $(P,<_{P})$ and $(X,<_{X})$ be linearly ordered sets and let $e:P\times X\to\mathbf 2$.  Define $I(P,X,e)$ to have web
\[
 |I(P,X,e)|=\{(p,x):e(p,x)=1\}
\]
and coherence
\begin{equation}
 (p,x)\coherent{I(P,X,e)}(p',x')
 \quad\Longleftrightarrow\quad
 p=p'\ \text{ or }\
 \bigl(p\ne p',\ x\ne x',\
       (p<_{P}p'\Longleftrightarrow x<_{X}x')\bigr).
 \label{eq:ordered-incidence-coherence}
\end{equation}
For $p\in P$ and $x\in X$, put
\[
 \rho_p=\{(p,z):e(p,z)=1\},
 \qquad
 \kappa_x=\{(q,x):e(q,x)=1\}.
\]
\end{definition}

The distinguished rows and columns of an ordered incidence structure encode the original incidence matrix as clique-anticlique intersections. We first record this fact, together with the duality obtained by transposing the matrix and reversing the row order.
\begin{lemma}[Rows, columns, and duality]
\label{lem:ordered-incidence-basic-properties}
For every $p\in P$ and $x\in X$, the set $\rho_p$ is a clique in $I(P,X,e)$, the set $\kappa_x$ is an anticlique, and
\[
 \rho_p\intersects\kappa_x=e(p,x).
\]
Moreover, transposition of tokens induces an isomorphism
\begin{equation}
 I(P,X,e)\perp\cong I(X,P^{\mathrm{op}},e^{\mathsf T}),
 \qquad
 (p,x)\longmapsto(x,p),
 \label{eq:ordered-incidence-perp}
\end{equation}
which interchanges rows and columns.
\end{lemma}

\begin{proof}
Any two tokens in $\rho_p$ have the same first coordinate, so they are coherent by \eqref{eq:ordered-incidence-coherence}.  Distinct tokens in $\kappa_x$ have the same second coordinate and different first coordinates, so they are incoherent.  Thus $\rho_p$ is a clique and $\kappa_x$ is an anticlique.  Their intersection is the singleton $\{(p,x)\}$ when $e(p,x)=1$ and is empty otherwise, whence $\rho_p\intersects\kappa_x=e(p,x)$.

For distinct tokens $(p,x)$ and $(p',x')$, incoherence in $I(P,X,e)$ means $p\ne p'$ together with either $x=x'$ or
\[
 p<_{P}p'
 \quad\Longleftrightarrow\quad
 x'<_{X}x.
\]
After transposition, this is precisely coherence in $I(X,P^{\mathrm{op}},e^{\mathsf T})$.  Hence transposition gives \eqref{eq:ordered-incidence-perp}, and it plainly interchanges rows and columns.
\end{proof}

To lift the maps between the coherence spaces just constructed, it remains to show that coordinatewise coherence implies coherence of the resulting target tokens.  The cyclic ordering of the partial evaluations is arranged so that this comparison holds.

\begin{lemma}[Cyclic order comparison]
\label{lem:ordered-incidence-cyclic-comparison}
For $1\leq j\leq k$, let $I_j=I(P_j,X_j,e_j)$ and let $I=I(P,X,e)$.  Suppose that there are injective maps
\[
 \Phi:\prod_{j=1}^{k}P_j\longrightarrow P,
 \qquad
 \Psi_j:X\times\prod_{m\ne j}P_m\longrightarrow X_j
\]
such that, for every $\vecp$ and $x$,
\begin{equation}
 e\bigl(\Phi(\vecp),x\bigr)
   =e_j\bigl(p_j,\Psi_j(x;\vecp_{\widehat\jmath})\bigr)
 \qquad(1\leq j\leq k),
 \label{eq:ordered-incidence-adjointness}
\end{equation}
where $\vecp_{\widehat\jmath}$ denotes the tuple $\vecp$ with its $j$th coordinate deleted. Assume that the image of $\Phi$ is ordered lexicographically by $p_1,\ldots,p_k$, while the image of $\Psi_j$ is ordered lexicographically by
\begin{equation}
 x,\ p_{j+1},\ldots,p_k,\
 p_1^{\mathrm{op}},\ldots,p_{j-1}^{\mathrm{op}}.
 \label{eq:ordered-incidence-cyclic-order}
\end{equation}

Suppose that $(\vecp,x)$ and $(\vecp',x')$ both satisfy the common incidence condition in \eqref{eq:ordered-incidence-adjointness}.  If, for every $j$, the tokens
\[
 \bigl(p_j,\Psi_j(x;\vecp_{\widehat\jmath})\bigr)
 \quad\text{and}\quad
 \bigl(p'_j,\Psi_j(x';\vecp'_{\widehat\jmath})\bigr)
\]
are coherent in $I_j$, then
\[
 \bigl(\Phi(\vecp),x\bigr)
 \quad\text{and}\quad
 \bigl(\Phi(\vecp'),x'\bigr)
\]
are coherent in $I$.
\end{lemma}

\begin{proof}
Let
\[
 D=\{j:p_j\ne p'_j\}.
\]
For $j\in D$, write $s_j$ for the order-sign of $p_j,p'_j$ ($+$ if the first argument precedes the second and $-$ otherwise, with $-s$ denoting the opposite sign) and, when $x\ne x'$, write $s_x$ for the order-sign of $x,x'$.

Suppose first that $x\ne x'$.  If $D=\emptyset$, then $\vecp=\vecp'$ and hence $\Phi(\vecp)=\Phi(\vecp')$; the two target tokens are coherent by the equal-first-coordinate clause of \eqref{eq:ordered-incidence-coherence}.  Assume henceforth that $D\ne\emptyset$.  For each $j\in D$, the first differing argument in the lexicographic comparison of
\[
 \Psi_j(x;\vecp_{\widehat\jmath})
 \quad\text{and}\quad
 \Psi_j(x';\vecp'_{\widehat\jmath})
\]
is $x$.  Coherence of the corresponding tokens in $I_j$ therefore forces
\[
 s_j=s_x.
\]
It follows that the first coordinate at which $\vecp$ and $\vecp'$ differ also has order-sign $s_x$.  Since $D\ne\emptyset$ and $\Phi$ is injective, $\Phi(\vecp)\ne\Phi(\vecp')$.  By the lexicographic order on the image of $\Phi$, the comparison of $\Phi(\vecp)$ and $\Phi(\vecp')$ has sign $s_x$.  Hence $(\Phi(\vecp),x)$ and $(\Phi(\vecp'),x')$ are coherent in $I$.

Now suppose that $x=x'$.  If $D=\emptyset$, the target tokens are equal and hence coherent.  Assume that $D\ne\emptyset$.

If $D=\{j\}$, then
\[
 \Psi_j(x;\vecp_{\widehat\jmath})
 =
 \Psi_j(x;\vecp'_{\widehat\jmath}),
\]
while $p_j\ne p'_j$.  The two tokens in $I_j$ are therefore incoherent, contrary to hypothesis.

Otherwise, write
\[
 D=\{d_1<\cdots<d_q\},
 \qquad q>1.
\]
For $m<q$, the first differing argument in the comparison of the two $\Psi_{d_m}$-terms is $p_{d_{m+1}}$.  Coherence in coordinate $d_m$ therefore gives
\[
 s_{d_m}=s_{d_{m+1}}.
\]
For the two $\Psi_{d_q}$-terms, the first differing argument is $p_{d_1}^{\mathrm{op}}$, so coherence gives
\[
 s_{d_q}=-s_{d_1}.
\]
These equalities are contradictory.  Thus the case $x=x'$ and $D\ne\emptyset$ cannot occur when all source coordinates are coherent. The target tokens are therefore coherent in every possible case.
\end{proof}

The preceding comparison now yields the required lifting result. Besides proving linearity, the following lemma identifies the images of the canonical row cliques and the inverse images of the canonical column anticliques; these are the two formulas needed for the positive and negative clauses of the Chu relations constructed below.

\begin{lemma}[Ordered incidence lifting]
\label{lem:ordered-incidence-lifting}
Let $I_j=I(P_j,X_j,e_j)$ for $1\leq j\leq k$, let $I=I(P,X,e)$, and let injective maps $\Phi$ and $\Psi_j$ satisfy the hypotheses of Lemma~\ref{lem:ordered-incidence-cyclic-comparison}: the adjointness identity \eqref{eq:ordered-incidence-adjointness}, with the image of $\Phi$ ordered lexicographically by $p_1,\ldots,p_k$ and the image of $\Psi_j$ ordered lexicographically by the cyclic list \eqref{eq:ordered-incidence-cyclic-order}. Define $\ell:I_1\tensor\cdots\tensor I_k\to I$ by
\begin{equation}
 \left(
   \bigl((p_j,\Psi_j(x;\vecp_{\widehat\jmath}))\bigr)_{j=1}^{k},
   (\Phi(\vecp),x)
 \right)\in\ell
 \label{eq:ordered-incidence-trace}
\end{equation}
whenever the common incidence value is $1$.  Then $\ell$ is a linear map, and
\begin{align}
 [\rho_{p_1}\times\cdots\times\rho_{p_k}]\ell
   &=\rho_{\Phi(\vecp)},
 \label{eq:ordered-incidence-row-image}\\
 \ell[\kappa_x]
   &=\left\{
      \bigl((p_j,\Psi_j(x;\vecp_{\widehat\jmath}))\bigr)_{j=1}^{k}:
      e(\Phi(\vecp),x)=1
     \right\}.
 \label{eq:ordered-incidence-column-pullback}
\end{align}
\end{lemma}

\begin{proof}
Lemma~\ref{lem:ordered-incidence-cyclic-comparison} shows that coherent source tokens in the trace of $\ell$ have coherent target tokens.

It remains to check the second condition in the definition of a linear map (Section~\ref{sec:coh-spaces-chu-embedding}).  Suppose first that two pairs in the trace have the same target token.  Their parameters satisfy
\[
 x=x'
 \qquad\text{and}\qquad
 \Phi(\vecp)=\Phi(\vecp').
\]
Injectivity of $\Phi$ gives $\vecp=\vecp'$, and hence the corresponding source tokens are equal, and therefore incoherent in the paper's non-strict sense.  If instead the target tokens are distinct and incoherent, they are strictly incoherent.  The contrapositive of the first paragraph then makes the source tokens strictly incoherent, hence incoherent.  This proves the second condition and therefore the linearity of $\ell$.

For fixed $\vecp$, the trace pairs a source token in $\rho_{p_1}\times\cdots\times\rho_{p_k}$ with $(\Phi(\vecp),x)$ exactly when
\[
 e\bigl(\Phi(\vecp),x\bigr)=1.
\]
This proves \eqref{eq:ordered-incidence-row-image}.

Likewise, fixing $x$ and ranging over $\vecp$ gives precisely the source tokens displayed on the right-hand side of \eqref{eq:ordered-incidence-column-pullback}.  This proves the second formula.
\end{proof}

Section~\ref{subsec:logical-transformations} defines the tensor of relations by binary two-sorted homomorphism clauses.  The arguments below need the corresponding $k$-ary description at two different levels, once for the clause tensors and once for the top-level tensor of dual clauses, so we record it once, in the two-level form in which it will be used.

\begin{lemma}[Negative relation on a tensor]
\label{lem:finite-tensor-negative-relation}
For $k\geq1$ and $1\leq j\leq k$, let $S_j:\A_j\relto K_j$ be a Chu relation.  Let $z$ be a state of the fixed-bracketed tensor $\A_1\tensor\cdots\tensor\A_k$ and let $w$ be a state of the correspondingly bracketed tensor $K_1\tensor\cdots\tensor K_k$.  For every family of points $c_j\in\points{K_j}$ and every $j$, write $w_j(\vecc_{\widehat\jmath})$ for the $j$th section of $w$, defined recursively from the two components at each binary tensor node.  Then
\[
 (c_1,\ldots,c_k)\cdot w
   =c_j\cdot w_j(\vecc_{\widehat\jmath}).
\]
Moreover,
\begin{equation}
\begin{split}
 z\;\states{\left(\bigotimes_{j=1}^{k}S_j\right)}\;w
 \quad\Longleftrightarrow\quad
 &\text{for every $j$ and every family }
   b_\ell\;\points{S_\ell}\;a_\ell\quad(\ell\ne j),\\[-.4ex]
 &z_j(\vecb_{\widehat\jmath})\;\states{S_j}\;
   w_j(\veca_{\widehat\jmath}).
\end{split}
\label{eq:multi-tensor-negative-relation}
\end{equation} \end{lemma}
\begin{proof}
For a binary tensor, regard a state $z$ of $\A\tensor\B$ as the Chu transform $z=(z^+,z^-):\A\to\B\perp$.  Its two sections are $z_1(b)=z^-(b)$ and $z_2(a)=z^+(a)$, and Chu adjointness gives
\[
 (a,b)\cdot z=a\cdot z_1(b)=b\cdot z_2(a).
\]
For a fixed binary bracketing of $k$ factors, define the $j$th section recursively: at each tensor node, fix the point in the sibling subtree, take the corresponding binary section, and continue down the subtree containing the $j$th leaf.  Induction on the tensor tree gives the displayed section identity.

The characterization of the negative tensor relation now follows by the same induction, applying the binary clause of Section~\ref{subsec:logical-transformations} at the root and the induction hypothesis in the selected subtree.  A canonical reassociation or permutation has a positive component that bijectively rebrackets or permutes point tuples and a negative component that is a bijection on the raw state sets, with the inverse supplied by the inverse structural isomorphism.  Chu adjointness shows that these bijections carry each recursively defined section to the corresponding section on the rebracketed or permuted side.  Thus the characterization is invariant on the nose, not merely up to separability.  Passing to duals gives the corresponding statement for $\parr$; the canonical currying identification is obtained by this reassociation, permutation, and duality.
\end{proof}

We can now build the relations that logicality will be applied to. Since the action of MLL operations on Chu relations (Section~\ref{subsec:logical-transformations}) indexes them by propositional variables and uses the dual relation at negative occurrences, a single coherence space $U_p$ must serve every occurrence of $P_p$ at once, of either polarity; \eqref{eq:ordered-incidence-perp} is what makes this possible, by presenting $U_p\perp$ as an incidence space again, with the roles of rows and columns exchanged.  Such a $U_p$ must also carry a token for every value the clause maps produce, including those arising from nested applications of the clause maps, so we build it not over the points and states of $\A_p$ but over free term algebras generated by the clause maps.  The sorts of those algebras are attached to the variable while their constructors are labelled by occurrence: this is what keeps the resulting family of relations variable-indexed, as logicality requires, while still recording each clause map separately. The table of point and state sorts then makes the point sort at a negative occurrence the state sort of its variable, after which the polarity bookkeeping is uniform.

\begin{constr}[Polarity-compatible term unfolding]
\label{constr:formal-unfolding}
Fix $\vecA=(\A_1,\ldots,\A_n)\in\Chu^n$ and a family of maps
\begin{equation}
 f_i:\bigotimes_{j=1}^{k_i}L_{ij}(\vecA)\longrightarrow L_i(\vecA)
 \qquad(1\leq i\leq r),
\label{eq:spreading-clause-maps}
\end{equation}
where each $L_i$ and $L_{ij}$ is a literal.

Form one free $2n$-sorted algebra of terms, with sorts $P_p^\sharp$ and $X_p^\sharp$ for $1\leq p\leq n$.  It contains atoms $\ulcorner a\urcorner\in P_p^\sharp$ for every $a\in\points{\A_p}$ and $\ulcorner x\urcorner\in X_p^\sharp$ for every $x\in\states{\A_p}$, for every $p$.  For a literal $E$, let $\mathsf{Pt}(E)$ and $\mathsf{St}(E)$ denote, respectively, the formal-term sorts corresponding to the point and state positions of $E$:
\[
 \begin{array}{c|cc}
 E&\mathsf{Pt}(E)&\mathsf{St}(E)\\ \hline
 P_p&P_p^\sharp&X_p^\sharp\\
 P_p\perp&X_p^\sharp&P_p^\sharp.
 \end{array}
\]
For every member $f_i$ of the fixed family, add occurrence-labelled constructors
\[
 \Phi_i:\prod_{j=1}^{k_i}\mathsf{Pt}(L_{ij})
       \longrightarrow\mathsf{Pt}(L_i),
 \qquad
 \Psi_{ij}:\mathsf{St}(L_i)\times
       \prod_{\ell\ne j}\mathsf{Pt}(L_{i\ell})
       \longrightarrow\mathsf{St}(L_{ij}).
\]
All constructors for all occurrences and all variables belong to this single algebra.  The occurrence labels distinguish constructors with the same formal source and target sorts.

Define the semantic labelling $|\cdot|$ on atoms in the evident way and recursively by
\begin{align}
 \bigl|\Phi_i(\vecalpha)\bigr|
   &=\points{f_i}(|\vecalpha|),
 \label{eq:formal-forward-label}\\
 \bigl|\Psi_{ij}(\xi;\vecalpha_{\widehat\jmath})\bigr|
   &=\bigl(\states{f_i}(|\xi|)\bigr)_j
       (|\vecalpha_{\widehat\jmath}|).
 \label{eq:formal-backward-label}
\end{align}
Chu adjointness and the section identity give
\begin{equation}
 \bigl|\Phi_i(\vecalpha)\bigr|\cdot|\xi|
 =|\alpha_j|\cdot
   \bigl|\Psi_{ij}(\xi;\vecalpha_{\widehat\jmath})\bigr|.
\label{eq:formal-adjointness}
\end{equation}
Throughout, $\cdot$ denotes the matrix pairing of the literal's own interpretation: at $E=P_p$ a point--state pairing of $\A_p$, at $E=P_p\perp$ a state--point pairing.

Construct strict total orders on all $P_p^\sharp$ and $X_p^\sharp$ simultaneously.  The resulting underlying orders induce a point order $<^{\rm pt}_E$ and a state order $<^{\rm st}_E$ at each literal:
\[
\begin{array}{c|cc}
 E&<^{\rm pt}_E&<^{\rm st}_E\\ \hline
 P_p&<_{P_p^\sharp}&<_{X_p^\sharp}\\
 P_p\perp&<_{X_p^\sharp}&(<_{P_p^\sharp})^{\rm op}.
\end{array}
\]
Choose arbitrary strict total orders on the atom blocks and a precedence on outer constructor symbols.  Within the image of $\Phi_i$, compare terms lexicographically in $\alpha_1,\ldots,\alpha_{k_i}$, using the point order $<^{\rm pt}_{L_{ij}}$ in the $j$th argument.  Within the image of $\Psi_{ij}$, compare terms lexicographically in
\begin{equation}
 \xi,\ \alpha_{j+1},\ldots,\alpha_{k_i},\
 \alpha_1^{\mathrm{op}},\ldots,\alpha_{j-1}^{\mathrm{op}}.
\label{eq:formal-term-orders}
\end{equation}
Here $\xi$ is compared in the state order $<^{\rm st}_{L_i}$ at the output literal of the clause, every $\alpha_\ell$ is compared in the point order $<^{\rm pt}_{L_{i\ell}}$ at its input literal, and the superscript ${\rm op}$ reverses that literal point order.

These prescriptions define the underlying sort orders recursively: terms with the same constructor are compared by the displayed key, and all entries of that key are proper subterms.  Constructor images are disjoint by freeness and occurrence labelling, while the outer-symbol precedence orders the distinct blocks independently.  A prescribed constructor-block order is inserted unchanged into its underlying sort except when the constructor output is playing the role $\mathsf{St}(P_p\perp)=P_p^\sharp$; only in that role is the underlying block order the reverse of the prescribed state order.  In particular, a $\Phi_i$ output playing the point role $\mathsf{Pt}(P_p)=P_p^\sharp$ is not reversed.  Thus opposite requirements on the same underlying sort remain compatible because they occur in disjoint constructor blocks.

The resulting free term algebra may be infinite when the sort-dependency graph of the constructors has a cycle.  Nothing below requires finite webs or finite coherence spaces.

Define
\[
 e_p(\alpha,\xi)=|\alpha|\cdot|\xi|,
 \qquad
 U_p=I(P_p^\sharp,X_p^\sharp,e_p),
\]
the ordered incidence space of Definition~\ref{def:ordered-incidence-space}. Write $\rho_\alpha$ and $\kappa_\xi$ for the corresponding row clique and column anticlique.  By \eqref{eq:ordered-incidence-perp},
\begin{equation}
 U_p\perp\cong
 I\bigl(X_p^\sharp,(P_p^\sharp)^{\mathrm{op}},e_p^{\mathsf T}\bigr),
\label{eq:unfolded-incidence-perp}
\end{equation}
so rows and columns exchange roles at negative occurrences.  Put $U_{P_p}=U_p$ and $U_{P_p\perp}=U_p\perp$.  For a literal $E$, define its canonical point cliques and state anticliques by
\[
 \begin{array}{c|cc}
 E&C_E(\gamma)&D_E(\delta)\\ \hline
 P_p&\rho_\gamma&\kappa_\delta\\
 P_p\perp&\kappa_\gamma&\rho_\delta,
 \end{array}
\]
where the second row is read in $U_p\perp$.  In particular, whenever $|\gamma|\cdot|\delta|=1$, the intersection $C_E(\gamma)\cap D_E(\delta)$ is the singleton containing the unique incidence token denoted $c_E(\gamma,\delta)$.

Let
\[
 \vecB=(\lsembof{U_1},\ldots,\lsembof{U_n})\in\Cohimage^n
\]
and define one relation for each variable by
\begin{equation}
 R_p:\lsembof{U_p}\relto\A_p,
 \qquad
 \rho_\alpha\;\points{R_p}\;|\alpha|,
 \quad
 \kappa_\xi\;\states{R_p}\;|\xi|,
\label{eq:variable-indexed-unfolding-relation}
\end{equation}
with no other related pairs.  Write $\vecR=(R_1,\ldots,R_n)$.
\end{constr}

Clauses (i)--(iv) below record what the later arguments use of this construction.  Clause (v) packages the hypotheses of Lemma~\ref{lem:ordered-incidence-lifting}, allowing the lifting argument to invoke that lemma directly.

\begin{lemma}[Properties of the formal unfolding]
\label{lem:formal-unfolding}
For Construction~\ref{constr:formal-unfolding}:
\begin{enumerate}[(i)]
\item each $R_p$ is a Chu relation;
\item for every literal $E$ and all formal terms of the appropriate
sorts,
\[
 C_E(\gamma)\;\points{E(\vecR)}\;|\gamma|,
 \qquad
 D_E(\delta)\;\states{E(\vecR)}\;|\delta|;
\]
\item at an occurrence of $P_p\perp$, the induced relation is
$R_p\perp$;
\item each literal relation is right-unique up to separability: one
canonical clique cannot be related to semantic points with different
rows, and one canonical anticlique cannot be related to semantic states
with different columns.  Moreover,
\[
 C_E(\gamma)=\emptyset\Longrightarrow |\gamma|\text{ has the zero row},
 \qquad
 D_E(\delta)=\emptyset\Longrightarrow |\delta|\text{ has the zero column};
\]
and
\item for each $i$ with $k_i\geq1$, the constructors $\Phi_i$ and
$\Psi_{ij}$, the
adjointness identity \eqref{eq:formal-adjointness}, and the orders
\eqref{eq:formal-term-orders}, after the polarity identifications
\eqref{eq:unfolded-incidence-perp}, satisfy the hypotheses of
Lemma~\ref{lem:ordered-incidence-lifting}.
\end{enumerate}
\end{lemma}

\begin{proof}
The relation $R_p$ is a Chu relation because $\rho_\alpha\intersects\kappa_\xi=e_p(\alpha,\xi) =|\alpha|\cdot|\xi|$.  The displayed positive and negative related pairs follow directly from \eqref{eq:variable-indexed-unfolding-relation}; at a negative occurrence, \eqref{eq:unfolded-incidence-perp} (the duality of Lemma~\ref{lem:ordered-incidence-basic-properties}) exchanges rows and columns and yields exactly $R_p\perp$.

For right-uniqueness, equal nonempty rows recover the same formal point term.  If a row is empty, the atoms $\ulcorner x\urcorner$ for all $x\in\states{\A_p}$ show that its semantic label has the zero row. Thus one canonical row cannot be related to points with different rows. Dually, the point atoms show that one canonical column cannot be related to states with different columns.  The assertion for $P_p\perp$ follows by duality.

Finally, fix $i$ with $k_i\geq1$.  The constructors are injective because the term algebra is free and occurrence-labelled, and \eqref{eq:formal-adjointness} is the required incidence adjointness. On a $\Phi_i$ block the order is the required lexicographic point order. On a $\Psi_{ij}$ block, the leading term $\xi$ is compared in the state order at $L_i$, and the remaining terms in the cyclic list of point orders at the $L_{i\ell}$, with precisely the indicated reversals. These are exactly the orders in Lemma~\ref{lem:ordered-incidence-lifting} after the negative-polarity identification \eqref{eq:unfolded-incidence-perp}.  Freeness makes the constructor images disjoint, and the outer-symbol precedence orders those blocks independently, so all clause prescriptions coexist in the single order on each global term sort.  This proves (v).  The case $k_i=0$ does not invoke the incidence-lifting lemma and is treated directly below.
\end{proof}

\begin{rem}[Iterated tensorial strength]\label{rem:iterated-comparison}
The lifting argument treats clauses with arbitrarily many inputs.  Iterating the binary tensorial strength sends their input cliques to a product clique and pulls a test anticlique back to a state of the Chu tensor.  The section formula below describes that state one input at a time, as required to check preservation of the negative relation.
Let \(U_1,\ldots,U_k\) be coherence spaces, \(k\geq1\), and fix a bracketing of \(k\) factors, used for both \(k\)-fold tensors below; we identify bracketed tuples with flat ones.  The \defn{iterated tensorial strength} \(\lsstrength:\lsembof{U_1}\chutensor\cdots\chutensor\lsembof{U_k}\to\lsembof{U_1\tensor\cdots\tensor U_k}\) is the identity if \(k=1\), and otherwise \(\lsstrength_{U'U''}\circ(\lsstrength'\chutensor\lsstrength'')\), where the outermost tensor splits the factors into two blocks with tensors \(U'\) and \(U''\) in \(\Coh\) and iterated tensorial strengths \(\lsstrength'\) and \(\lsstrength''\).  The binary strength is a Chu transform: if \(a\) and \(b\) are cliques of \(U\) and \(V\) and \(z\) is an anticlique of \(U\tensor V\), then \([a]z\) and \(z[b]\) are anticliques, as \(z\) is an anticlique and \(a,b\) are cliques, and each of \(b\intersects[a]z=(a,b)\cdot\states{\lsstrength_{UV}}(z)\), \(a\intersects z[b]\) and \(\points{\lsstrength_{UV}}(a,b)\intersects z\) is \(1\) exactly when \(z\) meets \(a\times b\).  Hence \(\lsstrength\), a composite of binary strengths and their tensors with identities, is a Chu transform, and by induction \(\points{\lsstrength}(c_1,\ldots,c_k)=c_1\times\cdots\times c_k\) for cliques \(c_j\) of \(U_j\).  For an anticlique \(z\) of \(U_1\tensor\cdots\tensor U_k\) and \(w=\states{\lsstrength}(z)\), adjointness and the section identity of Lemma~\ref{lem:finite-tensor-negative-relation} give \(c_j\cdot w_j(\vecc_{\widehat\jmath})=(c_1,\ldots,c_k)\cdot w=|(c_1\times\cdots\times c_k)\cap z|\).  Taking \(c_j=\{u\}\) shows that the \(j\)th section of \(w\) at cliques \(c_\ell\) (\(\ell\neq j\)), a state of \(\lsembof{U_j}\) and so an anticlique of \(U_j\), is
\[
 w_j(\vecc_{\widehat\jmath})=\bigl\{u\in\tokens{U_j}:z\cap(c_1\times\cdots\times c_{j-1}\times\{u\}\times c_{j+1}\times\cdots\times c_k)\neq\emptyset\bigr\}.
\]
Thus every anticlique of \(U_1\tensor\cdots\tensor U_k\), in particular every singleton anticlique, gives through \(\states{\lsstrength}\) a state of \(\lsembof{U_1}\chutensor\cdots\chutensor\lsembof{U_k}\) with these sections.  Since \((\{t_1\},\ldots,\{t_k\})\cdot w=1\) exactly when \((t_1,\ldots,t_k)\in z\), and the representation of Section~\ref{subsec:lscoh-coh} (Lemma~\ref{lemma:closure}, Proposition~\ref{prop:closureiso}) preserves the matrix and represents \((\{t_1\},\ldots,\{t_k\})\) by \(\{(t_1,\ldots,t_k)\}\), the anticlique representing \(w\) there is \(z\) itself.  We use this state identification in Lemmas~\ref{lem:spreading-clause-lifting}, \ref{lem:logical-mix-net-connected} and~\ref{lem:root-rectangle}.
\end{rem}

What has to be produced for each clause map is not merely a linear map of coherence spaces, but a related pair satisfying both defining conditions for $\oimp$. The condition on points follows from the row formula of Lemma~\ref{lem:ordered-incidence-lifting}, and the condition on states follows from its column formula.  The backward clause is what requires the state constructors.  Because the term algebra contains the $\Psi_{ij}$, fixing all but one input coordinate in the inverse image of a canonical anticlique yields another canonical anticlique represented in the term algebra. Thus both halves of every $R_p$ remain canonical, and no saturation of the negative half is needed below.

For the nullary case, we use the usual empty-product convention: $\bigotimes_{j=1}^{0}L_{ij}(\vecA)$ is the Chu tensor unit and $\bigotimes_{j=1}^{0}L_{ij}(\vecR)$ is its identity Chu relation.  This is notation for a nullary clause map, not a unit occurrence in the unit-free formula.

\begin{lemma}[Lifting the clause maps]
\label{lem:spreading-clause-lifting}
For the family \eqref{eq:spreading-clause-maps} fixed in Construction~\ref{constr:formal-unfolding}, for each $i$ there is a morphism
\[
 \widehat f_i:
 \bigotimes_{j=1}^{k_i}L_{ij}(\vecB)\longrightarrow L_i(\vecB)
\]
such that
\begin{equation}
 \widehat f_i\;
 \points{
   \left[\left(\bigotimes_{j=1}^{k_i}L_{ij}(\vecR)\right)
       \oimp L_i(\vecR)\right]}\;
 f_i.
\label{eq:lifted-clause-related}
\end{equation}
\end{lemma}

\begin{proof}
Fix $i$.  Suppose first that $k_i>0$.  Define $\widetilde f_i$ by pairing the forward action of the clause on point terms with its backward actions on state terms.  Thus, whenever the common value in \eqref{eq:formal-adjointness} is $1$, put
\[
 \left(
  \bigl(c_{L_{ij}}(\alpha_j,
       \Psi_{ij}(\xi;\vecalpha_{\widehat\jmath}))\bigr)_{j=1}^{k_i},
  c_{L_i}(\Phi_i(\vecalpha),\xi)
 \right)
 \in\widetilde f_i.
\]
In other words, the output point is $\Phi_i(\vecalpha)$, while the output state $\xi$ is pulled back to the $j$th input by $\Psi_{ij}(\xi;\vecalpha_{\widehat\jmath})$.  These point--state pairs are precisely the incidence tokens of the spaces $U_{L_{ij}}$ and $U_{L_i}$.  By Lemma~\ref{lem:formal-unfolding}(v), the hypotheses of Lemma~\ref{lem:ordered-incidence-lifting} hold, and hence $\widetilde f_i$ is linear.

Let $\tau_i$ be the iterated Lafont--Streicher tensorial strength (Remark~\ref{rem:iterated-comparison}) and put
\[
 \widehat f_i=\lsembof{\widetilde f_i}\circ\tau_i.
\]
The row formula \eqref{eq:ordered-incidence-row-image} gives
\begin{equation}
 \points{\widehat f_i}
 \bigl(C_{L_{i1}}(\alpha_1),\ldots,
       C_{L_{ik_i}}(\alpha_{k_i})\bigr)
 =C_{L_i}(\Phi_i(\vecalpha)).
\label{eq:lifted-clause-forward-exact}
\end{equation}

For a target state term $\xi$, the column formula identifies its inverse image with the tensor anticlique
\[
 Z_{i,\xi}=
 \left\{
  \bigl(c_{L_{ij}}(\alpha_j,
       \Psi_{ij}(\xi;\vecalpha_{\widehat\jmath}))\bigr)_{j=1}^{k_i}:
  |\Phi_i(\vecalpha)|\cdot|\xi|=1
 \right\}.
\]
Under the state identification supplied by the backward component of $\tau_i$ (Remark~\ref{rem:iterated-comparison}), fix canonical point cliques $C_{L_{i\ell}}(\alpha_\ell)$ in every coordinate $\ell\ne j$. If all these cliques are nonempty, the definition of $Z_{i,\xi}$ says that its $j$th section is the set of the tokens $c_{L_{ij}}(\alpha_j,\delta)$, as $\alpha_j$ ranges, where $\delta=\Psi_{ij}(\xi;\vecalpha_{\widehat\jmath})$.  By the definition of a canonical column, this section is
\[
 D_{L_{ij}}\bigl(\Psi_{ij}
   (\xi;\vecalpha_{\widehat\jmath})\bigr).
\]
If one of the fixed canonical point cliques is empty, the section of $Z_{i,\xi}$ is empty.  Its semantic label has zero row, so \eqref{eq:formal-adjointness}, first at that empty coordinate and then at coordinate $j$, gives $|\alpha_j|\cdot|\delta|=0$ for every formal point term $\alpha_j$. Taking the point atoms for every semantic point of the literal $L_{ij}$ shows that $|\delta|$ has zero column.  Hence the canonical column $D_{L_{ij}}(\delta)$ is empty as well.  Thus the displayed section identity holds in all cases.  By \eqref{eq:formal-backward-label}, the displayed anticlique is related to the $j$th section of $\states{f_i}(|\xi|)$.  Since the literal relations contain no other positive pairs, Lemma~\ref{lem:finite-tensor-negative-relation} gives
\begin{equation}
 Z_{i,\xi}\;
 \states{\left(\bigotimes_{j=1}^{k_i}L_{ij}(\vecR)\right)}\;
 \states{f_i}(|\xi|).
\label{eq:lifted-tensor-state-related}
\end{equation}
Together with \eqref{eq:lifted-clause-forward-exact}, this is precisely the two homomorphism clauses for implication, and therefore gives \eqref{eq:lifted-clause-related}.

If $k_i=0$, let $\widetilde f_i:\cohunit\to U_{L_i}$ be the clique $C_{L_i}(\Phi_i())$, let $\tau_i$ be the unit map, and again put $\widehat f_i=\lsembof{\widetilde f_i}\circ\tau_i$.  The forward clause is the defining row relation, while the backward unit bits agree because
\[
 |C_{L_i}(\Phi_i())\cap D_{L_i}(\xi)|
   =|\Phi_i()|\cdot|\xi|.
\]
Thus \eqref{eq:lifted-clause-related} holds in every arity.
\end{proof}

\begin{example}[Lifting two clause states]\label{ex:clause-lifting}
Consider
\[
 F=(X\otimes Y)\parr X\perp\parr Y\perp,
\]
with \(X\perp\) as root clause. Interpret \(X\) by \(\A=(A,r,S)\) and \(Y\) by \(\B=(B,s,T)\). The non-root states to be lifted are a state \(q=(h,k)\) of \(\A\otimes\B\), where
\[
 h:A\to T,\qquad k:B\to S,\qquad
 s(b,h(a))=r(a,k(b)),
\]
and a point \(b_0\in B\), regarded as a state of \(\B\perp\).
Currying gives the clause maps
\(f=(h,k):\A\to\B\perp\) and \(g:\oneop\to\B\), with \(g^+(\ast)=b_0\).

In Construction~\ref{constr:formal-unfolding}, \(f\) supplies constructors
\(\Phi:A^\sharp\to T^\sharp\) and
\(\Psi:B^\sharp\to S^\sharp\), while \(g\) supplies a constant
\(\beta\in B^\sharp\). The entire unfolding is
\[
\begin{aligned}
 A^\sharp&=\{\ulcorner a\urcorner:a\in A\},&
 B^\sharp&=\{\ulcorner b\urcorner:b\in B\}\sqcup\{\beta\},\\
 S^\sharp&=\{\ulcorner x\urcorner:x\in S\}
             \sqcup\{\Psi(\xi):\xi\in B^\sharp\},&
 T^\sharp&=\{\ulcorner y\urcorner:y\in T\}
             \sqcup\{\Phi(\alpha):\alpha\in A^\sharp\}.
\end{aligned}
\]
Atoms have their given semantic labels, and
\[
 |\beta|=b_0,\qquad |\Phi(\alpha)|=h(|\alpha|),
 \qquad |\Psi(\xi)|=k(|\xi|).
\]
These constructors do not form a cycle of sorts, so no further terms arise.
With the orders specified in the construction, put
\[
 U_X=I(A^\sharp,S^\sharp,e_X),\quad
 U_Y=I(B^\sharp,T^\sharp,e_Y),
\]
where \(e_X(\alpha,\sigma)=r(|\alpha|,|\sigma|)\) and
\(e_Y(\xi,\tau)=s(|\xi|,|\tau|)\).
The single relation \(R_X:\lsembof{U_X}\relto\A\) relates
\(\rho^X_\alpha\) to \(|\alpha|\) on points and
\(\kappa^X_\sigma\) to \(|\sigma|\) on states; \(R_Y\) is defined in the same way.
These same relations, with their two components exchanged, are used at
\(X\perp\) and \(Y\perp\).

The lifted unary map has token trace
\[
 (\alpha,\Psi(\xi))\longmapsto(\xi,\Phi(\alpha))
 \quad\text{when}\quad r(|\alpha|,k(|\xi|))=1,
\]
where the output token is written in \(U_Y\perp\).
Its point and state actions on the canonical cliques are
\[
 \rho^X_\alpha\longmapsto\kappa^Y_{\Phi(\alpha)},
 \qquad
 \rho^Y_\xi\longmapsto\kappa^X_{\Psi(\xi)}.
\]
Their labels are exactly \(h(|\alpha|)\) and \(k(|\xi|)\), so both clauses of
the implication relation hold, including when a displayed clique is empty
(Lemma~\ref{lem:spreading-clause-lifting}).
The lifted constant selects \(\rho^Y_\beta\).
Uncurrying the first lift and dualizing the second therefore give states
\(\widehat q,\widehat b_0\) with
\[
 \widehat q\;(R_X\otimes R_Y)^-\;q,
 \qquad
 \widehat b_0\;(R_Y\perp)^-\;b_0.
\]
These are precisely the two non-root states needed to test the
\(X\perp\)-section of a point of \(F\).
\end{example}

\begin{lemma}[Parity states of the finite identity space]
\label{lem:identity-parity-states}
Let
\[
 \mathsf K=(\{0,1\},\delta,\{0,1\}),
 \qquad
 \delta(a,x)=1\ \Longleftrightarrow\ a=x.
\]
Then \(\mathsf K\perp=\mathsf K\).  For every \(k\geq1\), every fixed bracketing of \(\mathsf K^{\tensor k}\), and every \(\epsilon\in\{0,1\}\), there is a state \(q^k_\epsilon\) such that
\begin{equation}
 (x_1,\ldots,x_k)\mathbin{\cdot}q^k_\epsilon=1
 \quad\Longleftrightarrow\quad
 x_1\mathbin{\oplus}\cdots\mathbin{\oplus}x_k=\epsilon .
\label{eq:identity-parity-state}
\end{equation}
In particular each point of \(\mathsf K\), and each point tuple of \(\mathsf K^{\tensor k}\), has a nonzero row.
\end{lemma}

\begin{proof}
Self-duality is immediate from symmetry of the identity matrix.  For \(k=1\), take \(q^1_\epsilon=\epsilon\).  Induct on the binary tree of the chosen bracketing.  At a root split with \(p\) leaves on the left and \(q\) on the right, let \(\operatorname{par}(\vec x)\) and \(\operatorname{par}(\vec y)\) denote the two coordinate parities. Using the parity states already constructed in the two subtrees, define the two sections of the desired tensor state by
\[
 h(\vec x)=q^q_{\epsilon\mathbin{\oplus}\operatorname{par}(\vec x)},
 \qquad
 k(\vec y)=q^p_{\epsilon\mathbin{\oplus}\operatorname{par}(\vec y)}.
\]
For every \(\vec x\) and \(\vec y\), the two induction hypotheses give
\[
 \vec y\mathbin{\cdot}h(\vec x)=1
 \ \Longleftrightarrow\
 \operatorname{par}(\vec y)
       =\epsilon\mathbin{\oplus}\operatorname{par}(\vec x)
 \ \Longleftrightarrow\
 \vec x\mathbin{\cdot}k(\vec y)=1.
\]
Thus \((h,k)\) is a tensor state, and its matrix row is exactly \eqref{eq:identity-parity-state}.  Taking \(\epsilon=x_1\oplus\cdots\oplus x_k\) proves the final assertion.
\end{proof}

\begin{lemma}[Connectedness of the extracted net]
\label{lem:logical-mix-net-connected}
For every Chu logical element \(\eta:\oneop\to F\) into a semisimple formula, the associated mix proof net \(\pi_\eta\) is connected.  Hence \(\pi_\eta\) is already a mix-free proof net.
\end{lemma}

\begin{proof}[Proof of Lemma~\ref{lem:logical-mix-net-connected}]
Write the semisimple formula, with fixed bracketings, as
\[
 F=\bigparr_{i=0}^{r}D_i,
 \qquad
 D_i=\bigotimes_{j=1}^{\ell_i}L_{ij},
 \qquad \ell_i\geq1,
\]
and choose \(D_0\) as root.  Let \(\pi=\pi_\eta\) be the extracted mix net, and let its \defn{clause graph} \(\mathcal G_\pi\) be the multigraph whose vertices are the clauses \(D_0,\ldots,D_r\), with one edge for each axiom link of \(\pi\), joining the clauses that contain its two literals (a loop if both lie in one clause).  Since every switching of \(\pi\) is acyclic (Lemma~\ref{lem:tan-nonempty-extraction}), \(\mathcal G_\pi\) is a forest: a cycle, parallel pair, or self-loop would remain a cycle after the rigid tensor clauses are expanded in a switching.  Moreover, every literal is incident with exactly one axiom link and there are no self-loops, so
\begin{equation}
 \deg_{\mathcal G_\pi}(D_i)=\ell_i .
\label{eq:clause-degree-is-length}
\end{equation}

Suppose for contradiction that \(\mathcal G_\pi\) is disconnected. Set every propositional variable to the identity Chu space \(\mathsf K\) of Lemma~\ref{lem:identity-parity-states}.  Since \(\mathsf K\) is self-dual, every literal is interpreted by the same space.  For each non-root clause choose a bit \(\epsilon_i\).  Choose them so that, in every connected component \(C\) not containing \(D_0\),
\begin{equation}
 \bigoplus_{D_i\in C}\epsilon_i=1;
\label{eq:external-component-odd}
\end{equation}
on the component of \(D_0\), take all non-root bits to be \(0\). Let \(q_i=q^{\ell_i}_{\epsilon_i}\) be the parity state of \(D_i(\mathsf K)\).

In every \(D_i\) with \(i\ne0\), choose an arbitrary head literal and curry \(q_i\) to a map
\[
 f_i:\bigotimes_{j\ne h(i)}L_{ij}(\mathsf K)
       \longrightarrow L_{i,h(i)}\perp(\mathsf K).
\]
Apply Construction~\ref{constr:formal-unfolding} simultaneously to this whole family.  It gives a tuple \(\vecB\in\Cohimage^n\), variable-indexed Chu relations \(\vecR:\vecB\relto(\mathsf K,\ldots,\mathsf K)\), and, by Lemma~\ref{lem:spreading-clause-lifting}, lifted maps \(\widehat f_i\).  Undoing the same currying identifies these maps with source clause states \(\widehat q_i\) satisfying
\begin{equation}
 \widehat q_i\;
   \states{D_i(\vecR)}\;q_i
 \qquad(1\leq i\leq r).
\label{eq:parity-clause-states-related}
\end{equation}
This is \eqref{eq:lifted-clause-related}, transported through duality, reassociation, and permutation; equivalently it follows coordinatewise from Lemma~\ref{lem:finite-tensor-negative-relation}.

Logicality gives \(\eta_{\vecB}\,\points{F(\vecR)}\,\eta_{\mathsf K}\). Apply the negative-tensor characterization to
\[
 F=\left(\bigotimes_{i=0}^{r}D_i\perp\right)\perp
\]
and fix the related non-root states \eqref{eq:parity-clause-states-related}.  The two root sections are therefore related:
\begin{equation}
 u:=
 \eta^{D_0}_{\vecB}(\widehat q_1,\ldots,\widehat q_r)
 \;\points{D_0(\vecR)}\;
 \eta^{D_0}_{\mathsf K}(q_1,\ldots,q_r)=:v .
\label{eq:connectedness-root-related}
\end{equation}

We next compute the represented clique \(\hat u\), using only the known coherence-space value of \(\eta\).  We claim that
\begin{equation}
 \hat u=\emptyset.
\label{eq:connectedness-root-empty}
\end{equation}
If not, choose a root token \(\gamma_0\in\hat u\) and test \(u\) against its represented singleton state.  By the section identity for the outer par, the complete point \(\eta_{\vecB}\) then has value \(1\) against that root singleton together with \(\widehat q_1,\ldots,\widehat q_r\).  Its hat is the coherence denotation of \(\pi\), by \eqref{eq:extracted-net-denotation} and Definition~\ref{pi-in-coh}; hence there would be a token tuple in the clique \(\llbracket\pi\rrbracket^{\Coh}_{(U_1,\ldots,U_n)}\) lying simultaneously in those clause states.

Every incidence token of \(U_p\) has the form \((\alpha,\xi)\) with
\[
 |\alpha|\mathbin{\delta}|\xi|=1.
\]
Because the target matrix is the identity, it therefore has a well-defined bit label
\[
 \operatorname{val}(\alpha,\xi)=|\alpha|=|\xi|.
\]
Duality leaves the web and these bit labels unchanged. Each web \(\tokens{U_p}\) contains the token \((\ulcorner0\urcorner,\ulcorner0\urcorner)\) formed by the atoms of the point~\(0\) and the state~\(0\) of~\(\mathsf K\), because \(\delta(0,0)=1\); hence \((U_1,\ldots,U_n)\in(\Coh^\times)^n\), where \eqref{eq:tan-linked-coordinate-clique} holds. By the linked-coordinate equality \eqref{eq:tan-linked-coordinate-clique}, the atomic tokens at the two ends of every axiom link are equal.  Thus the supposed token tuple determines one bit \(x_e\) for every edge \(e\) of \(\mathcal G_\pi\).

By definition, \(\lsembof{\widetilde f_i}\) acts by direct and inverse image under the linear relation \(\widetilde f_i\), while the backward component of the iterated tensorial strength is the identity on represented tensor anticliques (Remark~\ref{rem:iterated-comparison}).  Consequently, after the canonical uncurrying (using Lemma~\ref{lem:hatcommutes} for the structural isomorphisms), the hat of each lifted state \(\widehat q_i\) is exactly the token trace used to construct \(\widetilde f_i\), with no additional tokens introduced by closure or strength.  More explicitly, if the chosen head is suppressed from the input list, its tokens are
\[
 c_{L_{ij}}\bigl(\alpha_j,
       \Psi_{ij}(\xi;\vec\alpha_{\widehat\jmath})\bigr)
 \quad(j\ne h(i)),
 \qquad
 c_{L_{i,h(i)}\perp}\bigl(\Phi_i(\vec\alpha),\xi\bigr)
\]
where the last token is already in the web of the head literal, since duality does not change the web.  Incidence in \(\mathsf K\), equations \eqref{eq:formal-forward-label}--\eqref{eq:formal-backward-label}, and the currying of \(q_i\) say that the tuple of their common bit labels lies in \(q_i\).  The nullary curried case \(\ell_i=1\) says the same thing directly.  Consequently the edge labels satisfy, at every non-root clause,
\begin{equation}
 \bigoplus_{e\ni D_i}x_e=\epsilon_i .
\label{eq:clause-parity-equation}
\end{equation}

Now take a component \(C\) not containing \(D_0\).  Every one of its vertices is non-root, so all equations \eqref{eq:clause-parity-equation} are available.  XORing them over \(C\), every edge bit occurs exactly twice on the left and cancels, whereas the right side is \(1\) by \eqref{eq:external-component-odd}.  This gives \(0=1\), a contradiction, and proves \eqref{eq:connectedness-root-empty}.

On the other hand, \eqref{eq:connectedness-root-related} makes \(\hat u\) nonempty.  The positive relation on the root tensor is componentwise.  Since the literal relations of Construction~\ref{constr:formal-unfolding} contain no positive pairs other than the canonical ones, write
\[
 u=\bigl(C_{L_{01}}(\gamma_1),\ldots,
         C_{L_{0\ell_0}}(\gamma_{\ell_0})\bigr),
 \qquad
 v=(|\gamma_1|,\ldots,|\gamma_{\ell_0}|).
\]
Every \(|\gamma_j|\) is a point \(0\) or \(1\) of \(\mathsf K\), and both rows of \(\mathsf K\) are nonzero.  By Lemma~\ref{lem:formal-unfolding}(iv), each canonical clique \(C_{L_{0j}}(\gamma_j)\) is therefore nonempty.  Their represented tensor rectangle, which is \(\hat u\), is nonempty.  This contradicts \eqref{eq:connectedness-root-empty}.

Hence \(\mathcal G_\pi\) is connected.  In any switching, the selected branches of the top-level par tree place its structural nodes into fragments, each containing exactly one rigid clause tensor tree. Contracting each such fragment leaves exactly the clause graph, because the axiom links are the only edges between distinct fragments. Thus every switching of \(\pi\) is connected; it was already acyclic by Lemma~\ref{lem:tan-nonempty-extraction}.  Therefore \(\pi\) is a mix-free proof net, by the correspondence between switching correctness and System~S derivability (Section~\ref{subsec:proof-theory-basics}).
\end{proof}

\subsection{Agreement on \texorpdfstring{$\lsembof{\Coh}$}{LS(Coh)}}\label{subsec:agreement-on-coh-image}
Every logical element of a semisimple formula agrees, on the $\Coh$-image and up to separability, with the Chu denotation of its extracted proof net.  We first recall the point description of a par, then prove this agreement.

Lemma~\ref{lem:parhypercube} allows us to describe every $\Chu$ transformation $\eta:\oneop\to\bigparr_{i\le m}\bigl(\bigotimes_{j\le k_i}\!{L_{ij}}\bigr)$ into a semisimple formula of $n$ propositional variables as an $m$-tuple of families of functions $(\eta^1_{\vecA},\ldots,\eta^m_{\vecA})$ indexed by $\vecA\in\Chu^n$.
\begin{lemma}\label{lem:parhypercube}
Let $\A_1,\ldots,\A_m$ be Chu spaces.  Every Chu transform $f:\oneop\to\A_1\parr\ldots\parr\A_m$ is determined by an $m$-tuple of functions $(f^1,\ldots,f^m)$ (those satisfying the par adjointness constraint), where $f^i:\states{\A_1}\times\ldots\times\states{\A_{i-1}}\times\states{\A_{i+1}} \times\ldots\times\states{\A_m}\to\points{\A_i}$.
\end{lemma}
\begin{proof}
Observe that a Chu transform $f:\oneop\to\A$ is determined by its forward map.  Writing $r_{\oneop}(\ast,k)=k$ for the unit matrix of $\oneop=(\{\ast\},\{0,1\})$, the Chu adjointness condition $r_{\oneop}(\ast,f^-(y))=r_{\A}(f^+(\ast),y)$ forces the backward map to be $f^-(y)=r_{\A}(f^+(\ast),y)$; so $f$ is exactly the point $f^+(\ast)$ of $\A$.  (It is the \emph{unit matrix}, not the cardinality of $\states{\oneop}=\{0,1\}$, that pins down the backward map.)  The forward map of the given Chu transform $f$ thus picks out a point of $\A_1\parr\ldots\parr\A_m$, and such points are given by an $m$-tuple of functions of the form stated above, subject to the par adjointness constraint.  In particular the par point is determined by this $m$-tuple.
\end{proof}
The following comparison uses Lemma~\ref{lem:cross}, proved in Section~\ref{sec:full-completeness-at-higher-types} from rule-level commutation (Lemma~\ref{lem:hatcommutes}), token transport (Lemma~\ref{lem:ldcoh}) and sequentialization-independence.  Those lemmas are independent of this proposition and of the spreading argument, so the forward reference introduces no circularity.
\begin{proposition}\label{prop:agreement-on-coh-image}
Let $\eta:\oneop\to F$ be a logical element into a
    semisimple MLL formula of $n$ propositional variables in $\Chu$, and let \(\pi_\eta\) be the net associated with $\eta$ (Definition~\ref{pi-in-coh}), which is a proof net by Lemma~\ref{lem:logical-mix-net-connected}.  Then $\eta$ agrees with the Chu denotation of \(\pi_\eta\) on the $\Coh$-image, up to separability: for all $\boldU=(U_1,\ldots,U_n)\in\Coh^n$, the points $\eta_{\lsemb{\boldU}}$ and $\llbracket\pi_\eta\rrbracket^{\Chu}_{\lsemb{\boldU}}$ have equal rows in $F(\lsemb{\boldU})$, where $\lsemb{\boldU}=(\lsembof{U_1},\ldots,\lsembof{U_n})\in\Chu^n$.  No equality of raw points is asserted.
\end{proposition}

\begin{proof}
By Lemma~\ref{lem:logical-mix-net-connected}, \(\pi_\eta\) is a genuine proof net.  Choose a System~S sequentialization and let
\[
 h:\oneop\longrightarrow F
\]
be its Chu denotation.  Thus \(h_{\vecA}=\llbracket\pi_\eta\rrbracket^\Chu_{\vecA}\) for every \(\vecA\in\Chu^n\), by Lemma~\ref{lem:sequentialization-independence}.

Lemma~\ref{lem:cross} applies rule by rule to the chosen sequentialization and gives, for every \(\boldU\in\Coh^n\),
\[
 \widehat{h_{\lsemb\boldU}}
   =\llbracket\pi_\eta\rrbracket^{\Coh}_{\boldU}
   =\hat\eta_{\boldU}.
\]
The second equality is \eqref{eq:extracted-net-denotation}.

By Lemma~\ref{lem:hat-kernel}, \(h_{\lsemb\boldU}\) and \(\eta_{\lsemb\boldU}\) have equal rows in \(F(\lsemb\boldU)\), as claimed.
\end{proof}

\subsection{Spreading beyond \texorpdfstring{$\lsembof{\Coh}$}{LS(Coh)}}
\label{subsec:spreading-beyond-LSCoh}
Having identified each logical element of a semisimple formula on the $\Coh$-image with the denotation of its proof net, we now show that agreement on the $\Coh$-image implies agreement on all of $\Chu$. Given an arbitrary tuple $\vecA\in\Chu^n$, we must produce a tuple $\vecB$ lying in the $\Coh$-image, together with relations linking the two, along which logicality can carry the value of a logical element from $\vecB$ back to its value at $\vecA$.

The form of those relations is dictated by the definition of logicality (Section~\ref{subsec:logical-transformations}), which supplies one relation for each propositional variable rather than one for each literal occurrence, and which forces the dual relation at every negative occurrence. The incidence and formal-unfolding machinery established above is accordingly organized variable by variable: for each $P_p$ there is one coherence space $U_p$ and one Chu relation $R_p:\lsembof{U_p}\relto\A_p$. The same $U_p$ handles both polarities: at a negative occurrence the construction uses the dual coherence space and the dual relation, so the canonical row cliques and column anticliques exchange roles.

The argument compares the transports of two logical elements along the same relations.  Logicality transports each of them from the unfolded tuple to the original Chu tuple, and by hypothesis their values at the unfolded tuple agree up to separability.  Right-uniqueness of the literal relations, upgraded to the whole root tensor by the readout lemma below (Lemma~\ref{lem:root-rectangle}), then identifies their transports at $\vecA$ up to separability, and the section identity assembles the root agreement into agreement of the elements.  This spreads the agreement from the Lafont--Streicher coherence-space image to arbitrary Chu interpretations (Proposition~\ref{prop:spreading}); applied to a logical element and the denotation of its proof net, which agree on the $\Coh$-image by Proposition~\ref{prop:agreement-on-coh-image}, it gives Theorem~\ref{thm:semsim-fc}.

\begin{lemma}[Whole-root readout]\label{lem:root-rectangle}
Let $D=\bigotimes_{j=1}^{k}E_j$ be a tensor of literals, with any fixed bracketing, and let $\vecB$ and $\vecR$ be as supplied by Construction~\ref{constr:formal-unfolding}.  Suppose
\[
 u\;\points{D(\vecR)}\;v,
 \qquad
 u'\;\points{D(\vecR)}\;v',
\]
and $u$ and $u'$ have equal rows in $D(\vecB)$.  Then $v$ and $v'$ have equal rows in $D(\vecA)$.
\end{lemma}

\begin{proof}
The positive relation on a tensor is componentwise, so $u=(u_1,\ldots,u_k)$ with $u_j\,\points{E_j(\vecR)}\,v_j$ for each $j$, and every $u_j$ is a canonical clique $C_{E_j}(\gamma_j)$ of $U_{E_j}$; likewise for $u'$ and $v'$.  Under the state identification supplied by the backward component of the iterated strength (Remark~\ref{rem:iterated-comparison}), as in Lemma~\ref{lem:spreading-clause-lifting}, every anticlique of $\bigotimes_jU_{E_j}$ gives a state of $D(\vecB)$; in particular every singleton token gives one, so equal rows force the represented rectangles to coincide:
\[
 u_1\times\cdots\times u_k \;=\; u'_1\times\cdots\times u'_k .
\]

Suppose first that the common rectangle is nonempty.  Then every factor is nonempty and $u_j=u'_j$ for each $j$, so $v_j$ and $v'_j$ are related to the same canonical clique, and right-uniqueness (Lemma~\ref{lem:formal-unfolding}(iv)) makes their rows in $E_j(\vecA)$ equal.  Row-equality then passes to the tensor coordinatewise.  In the binary case, with $S$ and $T$ the two immediate subformulas of a tensor node of $D$, a state $z$ of $S(\vecA)\tensor T(\vecA)$ is an adjoint pair $(h,g)$ with $(a,b)\cdot z=a\cdot g(b)=b\cdot h(a)$; replacing $b$ by a row-equal $b'$ leaves the value unchanged, computing against $h(a)$, and replacing $a$ by a row-equal $a'$ likewise, computing against $g(b')$.  Induction on the fixed bracketing extends this to $k$ factors.  Hence $v$ and $v'$ have equal rows in $D(\vecA)$.

Now suppose the common rectangle is empty.  Then each of $u$ and $u'$ has some empty coordinate, say $u_{j_0}=\emptyset$ (the coordinates may differ between $u$ and $u'$).  An empty canonical clique has a semantic label with zero row, by the atoms of Construction~\ref{constr:formal-unfolding}, and by right-uniqueness (Lemma~\ref{lem:formal-unfolding}(iv)) it is related only to points with the zero row; hence $v_{j_0}$ has the zero row in $E_{j_0}(\vecA)$.  By the section identity of Lemma~\ref{lem:finite-tensor-negative-relation}, every value of $v$ against a state of $D(\vecA)$ is a value of $v_{j_0}$ against a state of $E_{j_0}(\vecA)$, so $v$ has the zero row in $D(\vecA)$; likewise $v'$.  Hence again $v$ and $v'$ have equal rows.
\end{proof}

\begin{proposition}\label{prop:spreading}
Let $F$ be a semisimple MLL formula of $n$ propositional variables interpreted in $\Chu$, and let $\eta,\theta:\oneop\to F$ be logical elements.  If $\eta_{\vecB}$ and $\theta_{\vecB}$ have equal rows in $F(\vecB)$ for every $\vecB\in\Cohimage^n$, then $\eta_{\vecA}$ and $\theta_{\vecA}$ have equal rows in $F(\vecA)$ for every $\vecA\in\Chu^n$; that is, $\eta=\theta$ up to the standing identification by separability (Convention~\ref{conv:separability}).  In particular each logical element $\eta$ of $F$ is determined, up to separability, by its restriction to the $\Coh$-image, namely the subfamily $\eta_{\vecA}$ indexed by $\vecA\in\Cohimage^n$.
\end{proposition}

\begin{proof}
Fix $\vecA=(\A_1,\ldots,\A_n)\in\Chu^n$, and write
\[
 F=\bigparr_{i=0}^{r}D_i,
 \qquad
 D_i=\bigotimes_j K_{ij},
\]
with all bracketings fixed ($j$ ranging over the literals of the $i$th clause).  Take $D_0$ as the root clause; any clause would do.  By Lemma~\ref{lem:parhypercube}, the $D_0$-component of a point of $F(\vecA)$ is a function taking each family of states of the non-root clauses to a point of the root tensor $D_0(\vecA)$.  We compare the root values of $\eta$ and of $\theta$ at an arbitrary family of clause states and show that they have equal rows in $D_0(\vecA)$; the last paragraph of the proof assembles this componentwise agreement into the separable equality of the elements.

For each non-root clause, choose one of its literals as its head; no clause tree is needed for this choice.  Let $L_i$ be the dual of the chosen head and let $L_{i1},\ldots,L_{ik_i}$ be the remaining literals.  The canonical currying isomorphism identifies a state of $D_i(\vecA)$ with a map $f_i$ of the form \eqref{eq:spreading-clause-maps}; the arity $k_i$ counts the non-head literals of the clause.  Denote the root value of $\eta$ at the family $f_1,\ldots,f_r$ (the point of $D_0(\vecA)$ returned by the $D_0$-component of $\eta_{\vecA}$) by $\eta^{D_0}_{\vecA}(f_1,\ldots,f_r)$, and similarly for $\theta^{D_0}_{\vecA}$.  We shall prove, for an arbitrary family of such maps, that
\begin{equation}
 \eta^{D_0}_{\vecA}(f_1,\ldots,f_r)
   =\theta^{D_0}_{\vecA}(f_1,\ldots,f_r)
\label{eq:spreading-target-equality}
\end{equation}
up to the standing identification by separability, that is, that the two root values have equal rows in $D_0(\vecA)$.

Perform Construction~\ref{constr:formal-unfolding} for $\vecA$ and the whole family $(f_i)_{1\leq i\leq r}$.  By Lemma~\ref{lem:formal-unfolding}, it yields $\vecB\in\Cohimage^n$ and variable-indexed relations $\vecR=(R_1,\ldots,R_n)$ with the stated polarity and right-uniqueness properties.  By Lemma~\ref{lem:spreading-clause-lifting}, for each $i$ there is a lift $\widehat f_i$ satisfying \eqref{eq:lifted-clause-related}.  Under
\[
 D_i\perp\cong
 \left(\bigotimes_jL_{ij}\right)\oimp L_i,
\]
these pairs correspond to $D_i(\vecR)^-$-related clause states. Applying the positive logicality square for $\eta$, then Lemma~\ref{lem:finite-tensor-negative-relation} to $F=(\bigotimes_{i=0}^{r}D_i\perp)\perp$, gives, for the root values,
\begin{equation}
 \eta^{D_0}_{\vecB}(\widehat f_1,\ldots,\widehat f_r)
 \;\points{D_0(\vecR)}\;
 \eta^{D_0}_{\vecA}(f_1,\ldots,f_r).
\label{eq:eta-logicality-unfolding}
\end{equation}
Applying this argument to the logical element $\theta$ gives, at the same lifted arguments,
\begin{equation}
 \theta^{D_0}_{\vecB}(\widehat f_1,\ldots,\widehat f_r)
 \;\points{D_0(\vecR)}\;
 \theta^{D_0}_{\vecA}(f_1,\ldots,f_r).
\label{eq:theta-logicality-unfolding}
\end{equation}

By hypothesis, $\eta$ and $\theta$ agree at $\vecB\in\Cohimage^n$ up to the standing identification by separability, so their values at $\vecB$ have equal rows in $F(\vecB)$.  The two source points above therefore have equal rows in $D_0(\vecB)$: a state of $F(\vecB)$ is a tuple $(d_0,d_1,\ldots,d_r)$ of clause states, the value of a point of $F(\vecB)$ against it is, by the section identity of Lemma~\ref{lem:finite-tensor-negative-relation}, the value of its root section at $(d_1,\ldots,d_r)$ against $d_0$, and fixing the non-root coordinates at the clause states $\widehat f_1,\ldots,\widehat f_r$ while $d_0$ ranges over all states of $D_0(\vecB)$ compares exactly the rows of the two root values.  The source points need not be literally equal (distinct canonical tuples can share an empty represented rectangle) and this is where Lemma~\ref{lem:root-rectangle} enters: applied to the two displayed relations \eqref{eq:eta-logicality-unfolding} and \eqref{eq:theta-logicality-unfolding}, it yields \eqref{eq:spreading-target-equality}.

Finally, the same section identity assembles the componentwise statement into the proposition.  For an arbitrary state $(d_0,d_1,\ldots,d_r)$ of $F(\vecA)$, the values of $\eta_{\vecA}$ and of $\theta_{\vecA}$ against it are the values of $\eta^{D_0}_{\vecA}(d_1,\ldots,d_r)$ and $\theta^{D_0}_{\vecA}(d_1,\ldots,d_r)$ against $d_0$, and these agree by \eqref{eq:spreading-target-equality} applied to the family $(d_1,\ldots,d_r)$.  Hence $\eta_{\vecA}$ and $\theta_{\vecA}$ have equal rows in $F(\vecA)$, which is the standing identification.  As $\vecA$ was arbitrary, the proposition follows.
\end{proof}

\subsection{Completing the semisimple argument}
\label{sec:mix-refutation}

The three ingredients for semisimple full completeness are now in place: Lemma~\ref{lem:logical-mix-net-connected} refutes mix, Proposition~\ref{prop:agreement-on-coh-image} identifies a logical element with the denotation of its proof net on the $\Coh$-image, and Proposition~\ref{prop:spreading} carries that agreement to arbitrary Chu interpretations.

\begin{theorem}[Semisimple full completeness]\label{thm:semsim-fc}
Let $F$ be a semisimple MLL formula of $n$ propositional variables interpreted in $\Chu$, and let $\eta : \oneop \to F$ be a logical element.  Then \(\pi_\eta\) is a cut-free proof net of $F$, and $\eta=\llbracket\pi_\eta\rrbracket^{\Chu}$ up to the standing separability identification (Convention~\ref{conv:separability}): for every $\vecA\in\Chu^n$, the points $\eta_{\vecA}$ and $\llbracket\pi_\eta\rrbracket^{\Chu}_{\vecA}$ have equal rows in $F(\vecA)$.
\end{theorem}
\begin{proof}
Lemma~\ref{lem:logical-mix-net-connected} shows directly from logicality that the net \(\pi_\eta\) extracted in the \(\Coh\)-image is connected, hence is a genuine proof net.  Its Chu denotation \(h=\llbracket\pi_\eta\rrbracket^\Chu\), computed from any System~S sequentialization (Lemma~\ref{lem:sequentialization-independence}), is a logical element by Theorem~\ref{th:soundness}.  Proposition~\ref{prop:agreement-on-coh-image} shows that \(\eta\) and \(h\) agree up to separability at every tuple of the \(\Coh\)-image, and Proposition~\ref{prop:spreading}, applied to \(\eta\) and \(h\), extends this agreement to every tuple of Chu spaces.  Thus, up to the standing separability identification, \(\eta\) is the Chu denotation of \(\pi_\eta\).
\end{proof}

\begin{corollary}\label{rem:semisimple-quotient-trivial}
Let \(F\) be semisimple and let \(\eta,\theta:\oneop\to F\) be logical elements in \(\Chu\).  Then \(\eta\equiv_{\Coh}\theta\) if and only if \(\eta=\theta\) up to the standing separability identification.  Thus \(\equiv_{\Coh}\) makes no identification among the logical elements of a semisimple formula beyond the standing one, and the observational statement of Theorem~\ref{thm:observational-fc} below specializes at semisimple formulas to Theorem~\ref{thm:semsim-fc}, which holds without the observational quotient.
\end{corollary}
\begin{proof}
The implication from right to left is Remark~\ref{rem:coh-observational-vs-separability}.  Conversely, if \(\eta\equiv_{\Coh}\theta\), the same remark gives equal rows for \(\eta_{\vecB}\) and \(\theta_{\vecB}\) at every \(\vecB\in\Cohimage^n\).  Proposition~\ref{prop:spreading} extends this equality to every Chu tuple, which is precisely equality up to separability.
\end{proof}

\section{Observational full completeness at higher types}
\label{sec:full-completeness-at-higher-types}
We now pass from semisimple formulas to arbitrary MLL formulas.  An induction on the level of a formula, measuring how far it lies from the semisimple fragment, shows that the mix proof net extracted from a logical element through \(\Coh\) is mix-free at every formula.  The exact-image theorem and observational full completeness then follow.  As in Section~\ref{sec:semisimple-full-completeness}, formula arities contain no unused coordinates; the rewrites below preserve this convention.  We first define the level measure and the lemmas needed for the induction.

The rules of our axiomatization of MLL either rearrange the formula invertibly ($\ruleA$ and $\ruleC$), cater trivially for context ($\ruleE$), or do some real work ($\ruleD$).  Our argument hinges on the behavior of this last rule.

For convenience and to make more explicit the choice implicit in linear distributivity (LD), we replace Rule $\ruleD$ by an equivalent pair of rules either one of which would suffice on its own.

\[\begin{array}{l@{\hspace{.1in}}rcl@{\hspace{.1in}}l@{\hspace{.5em}}l}
        \ruleD1 & (A\parr B)\otimes C & \vdash & (A\otimes C)\parr B \\
        \ruleD2 & (A\parr B)\otimes C & \vdash & A\parr(C\otimes B)  \\
    \end{array}\]

A linking on the common antecedent of these rules is permuted by the rules to yield identical linkings on the two LD consequents. We use this displayed orientation for LD redexes below; the commuted mirror is identified with it by the associativity and commutativity convention.

\begin{definition}\label{defn:level}
The \defn{level} of an MLL formula is defined modulo associativity and commutativity.  A semisimple formula has level \(0\).  If \(A\) is not semisimple, then
    \[
       \mathrm{level}(A)=
       \min_{R}
       \bigl(1+\max\{\mathrm{level}(A_R^1),
                     \mathrm{level}(A_R^2)\}\bigr),
    \]
where \(R\) ranges over occurrences which, after associativity and commutativity if necessary, match the LD redex \((B\parr C)\otimes D\), and \(A_R^1,A_R^2\) are the two corresponding LD consequents.
\end{definition}

A formula that is not semisimple contains at least one such redex occurrence: were no \(\otimes\)-node to have a \(\parr\) among its arguments (after associativity and commutativity), no par would lie below a tensor and the formula would be semisimple.  The minimum in the definition is therefore over a nonempty set, and the level is well-defined.

Each step of this recursive definition, from \(A\) to \(A_R^1\) or \(A_R^2\), strictly decreases the non-negative integer \begingroup
\setlength{\abovedisplayskip}{4pt plus 2pt minus 2pt}
\setlength{\belowdisplayskip}{4pt plus 2pt minus 2pt}
\setlength{\abovedisplayshortskip}{4pt plus 2pt minus 2pt}
\setlength{\belowdisplayshortskip}{4pt plus 2pt minus 2pt}
\[
  \nu(A)=
  \#\bigl\{\{i,j\}:\ i\neq j\text{ literal occurrences of }A\text{ that meet at a tensor node}\bigr\},
\]
\endgroup where two literal occurrences meet at their least common ancestor in the formula tree of \(A\).  Associativity and commutativity of either connective preserve the connective of the node at which each pair meets, so \(\nu\), like the level, is defined modulo associativity and commutativity.  Consider the rewrite of a redex \((B\parr C)\otimes D\) in a positive context \(H[\cdot]\) by \(\ruleD1\) to \(H[(B\otimes D)\parr C]\), or by \(\ruleD2\) to \(H[B\parr(D\otimes C)]\).  A pair with an occurrence outside the redex meets at a node of \(H\), and a pair inside \(B\), \(C\) or \(D\) meets inside that subformula; these meeting nodes are unchanged.  Pairs between \(B\) and \(C\) meet at a par before and after either rewrite.  Rule~\(\ruleD1\) keeps the pairs between \(B\) and \(D\) meeting at a tensor and changes exactly the pairs between \(C\) and \(D\) from meeting at a tensor to meeting at a par; Rule~\(\ruleD2\) keeps the pairs between \(C\) and \(D\) meeting at a tensor and changes exactly the pairs between \(B\) and \(D\) in the same way.  Hence \(\nu\) drops by the product of the numbers of literal occurrences of \(C\) and \(D\) under \(\ruleD1\), and of \(B\) and \(D\) under \(\ruleD2\).  Both products are positive because every formula has a literal occurrence; hence the recursion is well-founded.

The strong induction on \(\mathrm{level}(F)\) announced at the start of this section is carried by the following facts.  Lemma~\ref{lemma:ldcs-pns-implies-lda-pn} supplies its syntactic step: a linking that is a proof net on both LD consequents is already a proof net on the antecedent.  Lemmas~\ref{lem:hatcommutes} and~\ref{lem:ldcoh} supply the semantic step: the hat map commutes with the rule maps, and in \(\Coh\) a linear-distributivity map acts on tokens by a bijection that preserves literal coordinates.  Lemma~\ref{lem:cross} records that the hat of a proof-net denotation is the corresponding \(\Coh\) denotation.  Lemma~\ref{lem:extraction-along-rules} combines these into the form the induction uses: postcomposing a logical element with a rule map transports its extracted linking along that rule.  Lemma~\ref{lem:extracted-net-mix-free} then runs the induction.

\begin{lemma}
    \label{lemma:ldcs-pns-implies-lda-pn}
Let $H[\cdot]$ be a positive MLL context, i.e.~with the hole $[\cdot]$ appearing only under the scope of tensors and pars.  Let $B,C$ and $D$ be MLL formulas.  Consider \(A=H[(B\parr C)\otimes D]\) and its two syntactic LD consequents \(A_1=H[(B\otimes D)\parr C]\) and \(A_2=H[B\parr(D\otimes C)]\).  Let \(\Lambda\) be a linking on \(A\).  The consequents have the same literal-occurrence order, obtained from that of \(A\) by exchanging the \(C,D\) blocks.  Write \(\tau\) for this occurrence bijection, which fixes all other leaves and preserves the order within each block.  On either consequent we also write \(\Lambda\) for the transported linking \(\tau\Lambda\tau^{-1}\).  If $(A_1,\Lambda)$ and $(A_2,\Lambda)$ are proof nets, so is $(A,\Lambda)$.
\end{lemma}
\begin{proof}
It is enough to compare switchings locally, since the surrounding positive context \(H[\cdot]\) is the same in all three proof structures.  Fix a switching of \(A\).  At the displayed par \(B\parr C\), either the \(B\)-edge is retained or the \(C\)-edge is retained.

If the \(B\)-edge is retained, use the same switching choices at every other par, including those inside \(B\), \(C\) and \(D\), and, in \(A_1=H[(B\otimes D)\parr C]\), retain the \(B\otimes D\)-edge of the displayed par.  With the \(B\)-edge retained, the tensor \((B\parr C)\otimes D\) joins the blocks of \(B\), of \(D\) and of the output port (the root of the displayed subformula, where it attaches to \(H\)) and detaches \(C\); the matching switching of \(A_1\) joins exactly the same blocks and detaches \(C\) likewise.  The two local switching graphs therefore induce the same partition of the interface, formed by \(B\), \(C\), \(D\) and the output port, into connected blocks, differing only by the re-association of the structural edges among \(B\), \(D\) and the output port; hence one has a cycle or a disconnection exactly when the other does.  Since \((A_1,\Lambda)\) is a proof net, all its switchings are trees (Section~\ref{subsec:proof-theory-basics}), so this case cannot yield a bad switching of \(A\).

The case in which the \(C\)-edge is retained is symmetric, using the corresponding switching of \(A_2=H[B\parr(D\otimes C)]\) that retains its \(D\otimes C\)-edge.  Thus no switching of \(A\) is cyclic or disconnected.  Hence \((A,\Lambda)\) is a proof net, by the correspondence of Section~\ref{subsec:proof-theory-basics}.
\end{proof}

\begin{lemma}\label{lem:hatcommutes}
The hat maps taking points of $F(\lsemb\boldU)$ to cliques of $F(\boldU)$ and states to anticliques commute with the action of the rules of System~S.  Explicitly, for a rule map \(\mathcal R:F\to G\),
    \[
      \widehat{\mathcal R_{\Chu}^{+}(a)}
        =[\hat a]\mathcal R_{\Coh},
      \qquad
      \widehat{\mathcal R_{\Chu}^{-}(s)}
        =\mathcal R_{\Coh}[\hat s],
    \]
for every \(a\in\points{F(\lsemb\boldU)}\) and \(s\in\states{G(\lsemb\boldU)}\).
\end{lemma}

\begin{proof}
The proof uses the atomic-representation invariant of Proposition~\ref{prop:closureiso} and the explicit System~S rule maps; it is independent of Proposition~\ref{prop:agreement-on-coh-image} and the spreading argument. The axiom case is immediate.  For a non-axiom rule \(\mathcal R:F\vdash G\), write \(\mathcal R_{\Chu}:F(\lsemb\boldU)\to G(\lsemb\boldU)\) and \(\mathcal R_{\Coh}:F(\boldU)\to G(\boldU)\) for its two interpretations.  We prove simultaneously that
\begin{align}
 \widehat{\mathcal R_{\Chu}^{+}(a)}
    &=[\hat a]\mathcal R_{\Coh},
       &&a\in\points{F(\lsemb\boldU)},                     \label{eq:rule-hat-commutes}\\
 \widehat{\mathcal R_{\Chu}^{-}(s)}
    &=\mathcal R_{\Coh}[\hat s],
       &&s\in\states{G(\lsemb\boldU)}.                     \label{eq:rule-hat-commutes-state}
\end{align}
Here the brackets denote respectively the direct image of a clique and the inverse image of an anticlique under the linear relation \(\mathcal R_{\Coh}\).

We first verify the basic, non-contextual rules.  In the collapsed represented image, the atomic-representation invariant of Proposition~\ref{prop:closureiso} supplies, for every token \(u\) of a formula web, a raw Chu point representative \(a_u\) whose hat is the singleton \(\{u\}\), and dually a raw Chu state representative \(s_u\) whose hat is \(\{u\}\).  The hat is independent of the chosen raw representative because separably equal points or states have the same represented token set. The forward and backward maps of each basic rule carry these singleton representatives exactly according to the token relation of its coherence-space interpretation.  For \(\ruleA\) and \(\ruleC\) this is just rebracketing or swapping a token tuple, and the assertions for \(\ruleApar\) and \(\ruleCpar\) are their duals.  For \(\ruleD\), the two displayed maps in Proposition~\ref{prop:rule-maps-welldefined} send the singleton representatives according to
\[
       ((\alpha,\beta),\gamma)
          \longmapsto
       (\alpha,(\beta,\gamma)).
\]
Substituting the singleton sections in
\[
 \bigl(\lambda x.(f(x),c),\,\lambda(h,k).g(k(c))\bigr)
 \quad\hbox{and}\quad
 \bigl(\lambda(f,g).h(f(x)),\,\lambda c.(x,k(c))\bigr)
\]
gives respectively the singleton target and singleton source with precisely those three atomic coordinates.  This is also the token graph of linear distributivity in \(\Coh\).  Notice that this verification concerns the complete three-coordinate token; it never projects a possibly empty represented rectangle to one of its factors.

The singleton calculation determines the action on arbitrary represented points and states.  To see this explicitly, fix a target token \(v\), and let \(s_v\) be a Chu state representing its singleton anticlique.  Chu adjointness and the singleton calculation give
\begin{align*}
 v\in\widehat{\mathcal R_{\Chu}^{+}(a)}
 &\Longleftrightarrow
   \mathcal R_{\Chu}^{+}(a)\mathbin{\cdot}s_v=1\\
 &\Longleftrightarrow
   a\mathbin{\cdot}\mathcal R_{\Chu}^{-}(s_v)=1\\
 &\Longleftrightarrow
   \hat a\cap\mathcal R_{\Coh}[\{v\}]\ne\emptyset\\
 &\Longleftrightarrow
   v\in[\hat a]\mathcal R_{\Coh}.
\end{align*}
Thus \eqref{eq:rule-hat-commutes} holds token by token.  Dually, for a source token \(u\) and its singleton point representative \(a_u\),
\begin{align*}
 u\in\widehat{\mathcal R_{\Chu}^{-}(s)}
 &\Longleftrightarrow
   a_u\mathbin{\cdot}\mathcal R_{\Chu}^{-}(s)=1\\
 &\Longleftrightarrow
   \mathcal R_{\Chu}^{+}(a_u)\mathbin{\cdot}s=1\\
 &\Longleftrightarrow
   [\{u\}]\mathcal R_{\Coh}\cap\hat s\ne\emptyset\\
 &\Longleftrightarrow
   u\in\mathcal R_{\Coh}[\hat s],
\end{align*}
which proves \eqref{eq:rule-hat-commutes-state}.

It remains to pass through the contextual rules.  We induct on the System~S construction of the rule map, with the simultaneous point and state equalities above as induction hypotheses for the premise maps.  For \(\ruleE\), a source point is a pair \((a,b)\), its hat is the complete rectangle \(\hat a\times\hat b\), and the tensor of linear relations acts componentwise.  Hence
\[
\widehat{(\sigma\otimes\tau)^+(a,b)}
   =\widehat{\sigma^+(a)}\times\widehat{\tau^+(b)}
   =[\hat a]\sigma_{\Coh}\times[\hat b]\tau_{\Coh}
   =[\hat a\times\hat b](\sigma_{\Coh}\otimes\tau_{\Coh}).
\]
This forward equality also determines the backward equality without any extension assumption.  For a source token \(w=(u,v)\), let \(a_w\) be its singleton point representative.  For every target state \(s\),
\begin{align*}
 w\in\widehat{(\sigma\otimes\tau)^-(s)}
 &\Longleftrightarrow
 a_w\mathbin{\cdot}(\sigma\otimes\tau)^-(s)=1\\
 &\Longleftrightarrow
 (\sigma\otimes\tau)^+(a_w)\mathbin{\cdot}s=1\\
 &\Longleftrightarrow
 [\{w\}](\sigma_{\Coh}\otimes\tau_{\Coh})
       \cap\hat s\ne\emptyset\\
 &\Longleftrightarrow
 w\in(\sigma_{\Coh}\otimes\tau_{\Coh})[\hat s].
\end{align*}
Thus the state equation holds token by token.  Rule \(\ruleEpar\) follows by duality, which exchanges the point and state equations just proved.  Composition of successive rule maps preserves both equations because direct and inverse images under relations preserve composition. This completes the induction and proves the lemma.
\end{proof}

Thus the represented inclusions commute with the rule maps on complete formula points and states.  This conclusion cannot in general be projected to raw tensor factors: when a represented rectangle is empty, its whole image is determined while its individual factors need not be.

\begin{lemma}\label{lem:ldcoh}
Let \(R:A\to A'\) be a rule map of System~S built from associativity and commutativity maps and their inverses, together with the two linear-distributivity maps \(\ruleD1\) and \(\ruleD2\), applied in positive contexts through \(\ruleE\) and \(\ruleEpar\) and composed.  For every \(\boldU\in\Coh^n\), the interpretation \(R_{\Coh}\) of \(R\) in \(\Coh\) has as its token relation the graph of a bijection \(\tokens{A(\boldU)}\to\tokens{A'(\boldU)}\) that re-tuples each token, carrying the atomic coordinate at every literal occurrence of \(A\) to the atomic coordinate at the corresponding occurrence of \(A'\).  Consequently, for every linking \(\Lambda\) on \(A\), this bijection carries the set \(\{x\in\tokens{A(\boldU)}:x_{\Lambda(i)}=x_i\text{ for all }i\}\) onto the corresponding set for the linking on \(A'\) obtained from \(\Lambda\) by the bijection of literal occurrences induced by \(R\); and when the former set is a clique, its direct image \([\,\cdot\,]R_{\Coh}\) is that image set, again a clique.
\end{lemma}
\begin{proof}
At a literal occurrence the rule acts as the identity.  The associativity and commutativity maps and their inverses are the canonical isomorphisms of the \(\ast\)-autonomous structure of \(\Coh\); their token relations are the graphs of \(((a,b),c)\mapsto(a,(b,c))\), \((a,b)\mapsto(b,a)\) and their inverses.  The maps \(\ruleD1\) and \(\ruleD2\) are composites of associators, symmetries and the weak distributivity maps \(\delta_L,\delta_R\) of a weakly distributive category \cite{BCST96}.  In the orientation used here, the resulting composites have token graphs
\[
 ((a,b),c)\longmapsto((a,c),b),
 \qquad
 ((a,b),c)\longmapsto(a,(c,b)),
\]
respectively.  Each of these relations is the graph of a bijection that re-parenthesizes or permutes the tuple and leaves untouched the atomic token at every literal occurrence.  Through a positive context the rule map is formed by \(\ruleE\) and \(\ruleEpar\); the tensor of linear maps acts on tokens componentwise, and the par, being the dual of the tensor of the duals, has the same token relation, so the contextual map acts as the inner map on the redex coordinates and as the identity elsewhere.  Composites of such bijections are again such bijections.  Since the bijection of literal occurrences induced by \(R\) matches the atomic coordinates on the two sides, the coordinate equations \(x_{\Lambda(i)}=x_i\) are transported exactly. Finally, a linear map carries cliques to cliques, and the direct image of a clique under \(R_{\Coh}\) is its image under the token bijection because the token relation of \(R_{\Coh}\) is that bijection's graph.
\end{proof}

\begin{lemma} \label{lem:cross}  If $\eta$ is the Chu denotation
of a proof net $(A,\Lambda)$, then $\hat\eta=\llbracket(A,\Lambda)\rrbracket^\Coh$: for every \(\boldU\in\Coh^n\), \(\hat\eta_{\boldU}\) is the linked-coordinate set \(\{x\in\tokens{A(\boldU)}:x_{\Lambda(i)}=x_i\text{ for all }i\}\) of \(\Lambda\), which is also the \(\Coh\) interpretation at \(\boldU\) of every System~S derivation of \((A,\Lambda)\).  \end{lemma}

\begin{proof} Select any System S derivation of $(A,\Lambda)$ and
interpret it in both $\Coh$ and $\Chu$.  Initially, the hat relationship holds between the respective proof representations: the \(\ruleT_n\) axiom is interpreted by the same axiom-linking on the atomic occurrences, and the hat map sends the corresponding Chu point to the clique of the same linked atomic-token tuples in \(\Coh\).  Inducting over prefixes of the chosen derivation, and using commutativity of hat and derivation (Lemma~\ref{lem:hatcommutes}) at each rule step, the \(\Coh\) interpretation after every prefix is the hat of the corresponding \(\Chu\) interpretation.  In particular this relationship holds when \(A\) is reached.  By Lemma~\ref{lem:sequentialization-independence}, the transformation in Chu obtained from this derivation is the proof-net denotation \(\eta\), whence the transformation in \(\Coh\) obtained from the same derivation is \(\hat\eta\).  The analogous sequentialization-independence holds in \(\Coh\), which is likewise \(*\)-autonomous \cite{BCST96}, so \(\hat\eta\) too depends only on the proof net \((A,\Lambda)\) and not on the chosen derivation.  Moreover, the \(\Coh\) interpretation of the axiom is the linked-coordinate set of its axiom linking, and whenever the \(\Coh\) interpretation after a prefix is the linked-coordinate set of the current linking, Lemma~\ref{lem:ldcoh} shows that its direct image under the next rule map (Rule~\(\ruleD\) is \(\ruleD2\) followed by a commutativity) is the linked-coordinate set of the linking transported along that rule.  Hence the \(\Coh\) interpretation of the chosen derivation, which is \(\hat\eta\), is the linked-coordinate set of \(\Lambda\), that is, \(\llbracket(A,\Lambda)\rrbracket^\Coh\) as in \eqref{eq:extracted-net-denotation}; in particular the two uses of this notation, for the linked-coordinate clique and for the \(\Coh\) interpretation of a System~S derivation, agree for proof nets.
\end{proof}

\begin{lemma}\label{lem:extraction-along-rules}
Let \(A\) be an MLL formula, \(\eta:\oneop\to A\) a logical element in \(\Chu\), and \(R:A\to A'\) a rule map of System~S of the kind described in Lemma~\ref{lem:ldcoh}: a structural isomorphism built from associativity and commutativity maps and their inverses, or a contextual linear-distributivity map \(d_i:H[(B\parr C)\otimes D]\to A_i\) (\(i=1,2\)), with \(A_1,A_2\) the LD consequents of Lemma~\ref{lemma:ldcs-pns-implies-lda-pn}.  Then \(R\circ\eta\) is a logical element of \(A'\), and its extracted linking \(\Lambda_{R\circ\eta}\) is obtained from \(\Lambda_\eta\) of Definition~\ref{pi-in-coh} by the bijection of literal occurrences induced by \(R\).  In particular, for the two contextual linear-distributivity maps \(d_1,d_2\) of a common redex, \(\Lambda_{d_1\circ\eta}\) and \(\Lambda_{d_2\circ\eta}\) are both obtained from \(\Lambda_\eta\) by the corresponding bijection of literal occurrences, and hence determine the same linking in the sense of Lemma~\ref{lemma:ldcs-pns-implies-lda-pn}.
\end{lemma}
\begin{proof}
Logicality of \(R\circ\eta\) follows from Theorem~\ref{th:soundness} and the closure of logical transformations under composition noted at the end of its proof.  By the
definition of the family \(\widehat{R\circ\eta}\) and
Lemma~\ref{lem:hatcommutes} applied to the point selected by \(\eta\)
at \(\lsemb\boldU\), for every \(\boldU\in\Coh^n\),
\[
 \widehat{R\circ\eta}_{\boldU}
 =\widehat{(R\circ\eta)_{\lsemb\boldU}}
 =[\hat\eta_{\boldU}]\,R_{\Coh}.
\]
By \eqref{eq:extracted-net-denotation} and \eqref{eq:tan-linked-coordinate-clique}, for \(\boldU\in(\Coh^\times)^n\) the clique \(\hat\eta_{\boldU}\) is the linked-tuple clique of \(\Lambda_\eta\).  It is a clique, so by Lemma~\ref{lem:ldcoh} its direct image under \(R_{\Coh}\) is the linked-coordinate set of the transported linking, again a clique.  The transformation \(\widehat{R\circ\eta}\) is dinatural (Lemma~\ref{lem:lt-in-ls-embedding-dinat}) and nonempty on \((\Coh^\times)^n\) (Lemma~\ref{lem:hat-eta-nontrivial}), so the uniqueness clause of Lemma~\ref{lem:tan-nonempty-extraction} identifies \(\Lambda_{R\circ\eta}\) with the transported linking.
\end{proof}

\begin{lemma}\label{lem:extracted-net-mix-free}
Let \(F\) be an MLL formula and \(\eta:\oneop\to F\) a logical element in \(\Chu\).  Then the mix proof net \(\pi_\eta=(F,\Lambda_\eta)\) of Definition~\ref{pi-in-coh} is connected under every Danos--Regnier switching. Hence \(\pi_\eta\) is a cut-free proof net of \(F\).
\end{lemma}
\begin{proof}
We argue by strong induction on \(\mathrm{level}(F)\) (Definition~\ref{defn:level}).  If the level is \(0\) then \(F\) is semisimple and the claim is Lemma~\ref{lem:logical-mix-net-connected}.

Let \(A_0\) have level \(l+1\) and let \(\eta_0\) be a logical element of \(A_0\).  As in Definition~\ref{defn:level}, choose a formula \(A\) obtained from \(A_0\) by associativity and commutativity, with structural System~S isomorphism \(\sigma:A_0\to A\), and an occurrence of the redex \((B\parr C)\otimes D\) in \(A\) whose two LD consequents \(A_1=H[(B\otimes D)\parr C]\) and \(A_2=H[B\parr(D\otimes C)]\) both have level at most \(l\).  Put \(\eta=\sigma\circ\eta_0\) and \(\eta_i=d_i\circ\eta\) for the two contextual linear-distributivity maps \(d_i:A\to A_i\).  By Lemma~\ref{lem:extraction-along-rules}, \(\eta\), \(\eta_1\) and \(\eta_2\) are logical, \(\Lambda_\eta\) is the transport of \(\Lambda_{\eta_0}\) along \(\sigma\), and \(\Lambda_{\eta_1}\), \(\Lambda_{\eta_2}\) are the transports of \(\Lambda_\eta\) along \(d_1\), \(d_2\); that is, \(\pi_{\eta_i}=(A_i,\Lambda_\eta)\) under the leaf identification of Lemma~\ref{lemma:ldcs-pns-implies-lda-pn}.  Since \(\mathrm{level}(A_i)\le l\), the induction hypothesis makes \((A_1,\Lambda_\eta)\) and \((A_2,\Lambda_\eta)\) proof nets, and Lemma~\ref{lemma:ldcs-pns-implies-lda-pn} makes \((A,\Lambda_\eta)\) a proof net.  Finally \(\sigma^{-1}\) is derivable in System~S, so a derivation of \((A,\Lambda_\eta)\) extends to one of \((A_0,\Lambda_{\eta_0})\), which is therefore a proof net.  By the correspondence of Section~\ref{subsec:proof-theory-basics}, every switching of \(\pi_{\eta_0}\) is a tree.
\end{proof}

Both directions of the exact-image theorem are now available: extraction takes every logical element to a cut-free proof net, and Lemma~\ref{lem:cross} takes every cut-free proof net back.

\begin{theorem}\label{thm:main-via-coh}
Let \(F\) be an MLL formula.  The coherence-space images of the logical elements of \(F\) are exactly the coherence-space denotations of the cut-free proof nets of \(F\):
\[
 \bigl\{\hat\eta:\ \eta:\oneop\to F\text{ logical in }\Chu\bigr\}
 \;=\;
 \bigl\{\llbracket\pi\rrbracket^{\Coh}:\ \pi\text{ a cut-free proof net of }F\bigr\}.
\]
Moreover, for a logical element \(\eta\) and a cut-free proof net \(\pi\), \(\hat\eta=\llbracket\pi\rrbracket^{\Coh}\) if and only if \(\pi=\pi_\eta\).
\end{theorem}
\begin{proof}
For the inclusion from left to right, let \(\eta\) be logical.  By \eqref{eq:extracted-net-denotation}, \(\hat\eta=\llbracket\pi_\eta\rrbracket^{\Coh}\), and \(\pi_\eta\) is a cut-free proof net by Lemma~\ref{lem:extracted-net-mix-free}.  For the inclusion from right to left, let \(\pi\) be a cut-free proof net of \(F\). Its Chu denotation \(\llbracket\pi\rrbracket^{\Chu}\) is well defined by Lemma~\ref{lem:sequentialization-independence} and logical by Theorem~\ref{th:soundness}, and \(\widehat{\llbracket\pi\rrbracket^{\Chu}}=\llbracket\pi\rrbracket^{\Coh}\) by Lemma~\ref{lem:cross}.  For the last clause, if \(\hat\eta=\llbracket\pi\rrbracket^{\Coh}\) then, restricting to \((\Coh^\times)^n\), the uniqueness clause of Lemma~\ref{lem:tan-nonempty-extraction} gives \(\pi=(F,\Lambda_\eta)=\pi_\eta\); the converse is \eqref{eq:extracted-net-denotation}.
\end{proof}

\begin{theorem}[Observational full completeness]\label{thm:observational-fc}
Let \(F\) be an MLL formula and \(\eta:\oneop\to F\) a logical element in \(\Chu\).  Then \(\pi_\eta\) is a cut-free proof net of \(F\) and
\[
 \eta\equiv_{\Coh}\llbracket\pi_\eta\rrbracket^{\Chu}.
\]
Moreover \(\pi_\eta\) is the only cut-free proof net \(\pi\) of \(F\) with \(\eta\equiv_{\Coh}\llbracket\pi\rrbracket^{\Chu}\).
\end{theorem}
\begin{proof}
By Theorem~\ref{thm:main-via-coh} and Lemma~\ref{lem:cross}, \(\hat\eta=\llbracket\pi_\eta\rrbracket^{\Coh} =\widehat{\llbracket\pi_\eta\rrbracket^{\Chu}}\), which is \(\eta\equiv_{\Coh}\llbracket\pi_\eta\rrbracket^{\Chu}\) by Definition~\ref{defn:coh-observational-equality}.  If \(\eta\equiv_{\Coh}\llbracket\pi\rrbracket^{\Chu}\) for a cut-free proof net \(\pi\), then \(\llbracket\pi\rrbracket^{\Coh} =\widehat{\llbracket\pi\rrbracket^{\Chu}}=\hat\eta\) by Lemma~\ref{lem:cross}, so \(\pi=\pi_\eta\) by the last clause of Theorem~\ref{thm:main-via-coh}.
\end{proof}

The preceding theorem identifies exactly the logical elements distinguished by coherence-space interpretations.  The remaining question is whether this observational equality already coincides, for arbitrary formulas, with the standing separability identification on logical elements.

\begin{oprob}\label{oprob:coh-observational-vs-separability}
Let \(F\) be an MLL formula and let \(\eta,\theta:\oneop\to F\) be logical elements in \(\Chu\) with \(\eta\equiv_{\Coh}\theta\).  Do \(\eta\) and \(\theta\) agree up to the standing separability identification (Convention~\ref{conv:separability}), that is, do \(\eta_{\vecA}\) and \(\theta_{\vecA}\) have equal rows in \(F(\vecA)\) for every \(\vecA\in\Chu^n\)?
\end{oprob}

\begin{proposition}[Sufficient conditions for full completeness]\label{rem:open-problem-equivalents}
(i) An affirmative answer at \(F\) is equivalent to each of the following: (a) every logical element of \(F\) is determined up to separability by its restriction to \(\Cohimage^n\); (b) every logical element \(\eta\) of \(F\) is, up to separability, the Chu denotation of the proof net \(\pi_\eta\), i.e.\ full completeness at \(F\) holds without the observational quotient, as in Theorem~\ref{thm:semsim-fc} (a cut-free proof net whose denotation equals \(\eta\) up to separability is \(\pi_\eta\), by Remark~\ref{rem:coh-observational-vs-separability} and the uniqueness clause of Theorem~\ref{thm:observational-fc}).

(ii) Proposition~\ref{prop:spreading} answers the question affirmatively for every semisimple \(F\) (Corollary~\ref{rem:semisimple-quotient-trivial}), and Lemma~\ref{lem:hat-kernel} answers it affirmatively at every \(F\) for tuples in \(\Cohimage^n\).  More generally, an affirmative answer at \(F\) would follow from the following state-lifting condition: for every \(\vecA\in\Chu^n\) and \(s\in\states{F(\vecA)}\), there are \(\vecB\in\Cohimage^n\), a tuple of Chu relations \(\vecR:\vecB\relto\vecA\), and \(\widetilde s\in\states{F(\vecB)}\) such that
\[
  \widetilde s\;F(\vecR)^-\;s.
\]
Here \(\vecR\) has one relation for each propositional variable, shared by all its occurrences and dualized at negative occurrences.  The tuple \(\vecB\), the relations and the lifted state may depend on \(\vecA\) and \(s\).

(iii) The induction of Lemma~\ref{lem:extracted-net-mix-free}, with Corollary~\ref{rem:semisimple-quotient-trivial} as its base case, would give an affirmative answer at every \(F\) if the two contextual linear-distributivity maps jointly reflected equality up to separability on logical elements.  Explicitly, let \(\eta,\theta\) be global logical elements of \(A=H[(B\parr C)\otimes D]\), and let
\[
 d_1:A\longrightarrow H[(B\otimes D)\parr C],
 \qquad
 d_2:A\longrightarrow H[B\parr(D\otimes C)].
\]
The required condition is that agreement up to separability of both \(d_1\circ\eta\) with \(d_1\circ\theta\) and \(d_2\circ\eta\) with \(d_2\circ\theta\), at every Chu tuple, implies agreement of \(\eta\) with \(\theta\) up to separability at every Chu tuple.  It would in particular suffice for one of the two maps to reflect this equality on logical elements by itself.
\end{proposition}
\begin{proof}
For (i), (a) is a restatement by Remark~\ref{rem:coh-observational-vs-separability}; the affirmative answer gives (b) by Theorem~\ref{thm:observational-fc} with \(\theta=\llbracket\pi_\eta\rrbracket^{\Chu}\); and (b) gives the affirmative answer because \(\eta\equiv_{\Coh}\theta\) forces \(\pi_\eta=\pi_\theta\) by Theorem~\ref{thm:observational-fc}, whence \(\eta\) and \(\theta\) both equal \(\llbracket\pi_\eta\rrbracket^{\Chu}\) up to separability.

For (ii), suppose \(\eta\equiv_{\Coh}\theta\), and fix \(\vecA\) and a state \(s\) of \(F(\vecA)\).  Choose \(\vecB,\vecR,\widetilde s\) as stated.  Positive logicality relates the selected points \(\eta_{\vecB}^+(\ast)\) to \(\eta_{\vecA}^+(\ast)\), and \(\theta_{\vecB}^+(\ast)\) to \(\theta_{\vecA}^+(\ast)\), by \(F(\vecR)^+\).  The Chu-relation equation and equality of rows at \(\vecB\), given by Lemma~\ref{lem:hat-kernel}, yield
\[
 \eta_{\vecA}^+(\ast)\cdot s
 =\eta_{\vecB}^+(\ast)\cdot\widetilde s
 =\theta_{\vecB}^+(\ast)\cdot\widetilde s
 =\theta_{\vecA}^+(\ast)\cdot s.
\]
Since \(\vecA\) and \(s\) were arbitrary, \(\eta\) and \(\theta\) agree up to separability.

For (iii), argue by induction on level.  The base case is Corollary~\ref{rem:semisimple-quotient-trivial}.  Choose the redex as in Definition~\ref{defn:level}, so that both consequents have smaller level.  Lemma~\ref{lem:extraction-along-rules} makes both composite families logical. For every \(\boldU\in\Coh^n\) and \(i=1,2\), Lemma~\ref{lem:hatcommutes} gives
\[
\begin{aligned}
 \widehat{(d_i\circ\eta)_{\sublsemb\boldU}^{+}(\ast)}
 &= [\hat\eta_{\boldU}](d_i)_{\Coh}\\
 &= [\hat\theta_{\boldU}](d_i)_{\Coh}
  = \widehat{(d_i\circ\theta)_{\sublsemb\boldU}^{+}(\ast)}.
\end{aligned}
\]
Thus the two pairs of composite families are observationally equal. The induction hypotheses therefore give equality up to separability of both composite families, and joint cancellation gives it for the original families.  The structural isomorphisms used to expose the redex preserve both observational equality and equality up to separability in both directions.
\end{proof}

We do not know whether these lifting and cancellation hypotheses hold in general; neither is assumed in the results established here.

\begin{example}[Failure of row-equality cancellation]\label{ex:ld-row-cancellation}
Contextual linear distributivity need not reflect row equality on individual Chu points.
Consider the map \((P\parr Q)\otimes R\vdash P\parr(Q\otimes R)\) given by Rule~\(\ruleD\), with \(P\) interpreted by \(1\) and both \(Q\) and \(R\) by \(\bot\).  The space \(1\parr\bot\) has one point, so the source \((1\parr\bot)\otimes\bot\) has two.  Its unique state takes the values \(0\) and \(1\) on these points, distinguishing their rows.  A state of \(\bot\otimes\bot\) would require \(b=c\) for every pair of points \(b,c\in\{0,1\}\), which is impossible.  Thus \(\bot\otimes\bot\) has no states, and neither does the target \(1\parr(\bot\otimes\bot)\), whose state set is a product with this empty set.  Although the two source points have distinct images under Rule~\(\ruleD\), both images have empty rows and are therefore identified by separability.  The companion map into \((1\otimes\bot)\parr\bot\cong\bot\parr\bot\cong\bot\), by contrast, has a target with one state, whose pullback takes the values \(0\) and \(1\) on the two source points.  Thus the companion map distinguishes these points.  The failure for the displayed map concerns individual points and leaves the question for global logical elements open.
\end{example}

\section{Faithfulness and the observational bijection} \label{sec:faithfulness}

The exact-image theorem and observational full completeness supply the surjective half of the final correspondence, and the uniqueness clause of Theorem~\ref{thm:observational-fc} gives the injective half after quotienting logical elements by coherence-space observational equality \(\equiv_{\Coh}\).  Thus distinct proof nets remain distinct in this observational quotient: their coherence-space images differ, and hence so do their Chu denotations.  We now prove faithfulness directly (Theorem~\ref{thm:chu-faithfulness}): the Chu denotations of distinct proof nets differ at a Lafont--Streicher tuple, where their coherence-space images also differ.  Theorem~\ref{thm:bijection} combines the two directions into the observational bijection.

\begin{theorem}[Faithfulness of \Chu\ proof-net denotations]
\label{thm:chu-faithfulness}
Let $F$ be an MLL formula, and let $\pi_1=(F,\Lambda_1)$ and $\pi_2=(F,\Lambda_2)$ be cut-free proof nets of $F$ with distinct linkings, $\Lambda_1\neq\Lambda_2$. Then their Chu denotations are distinct logical elements: for some $\boldU=(U_1,\ldots,U_n)\in\Coh^n$, with $n$ the number of variables of $F$,
\[
  \llbracket \pi_1 \rrbracket_{\lsembof{\boldU}}
  \;\;\neq\;\;
  \llbracket \pi_2 \rrbracket_{\lsembof{\boldU}},
\]
where both interpretations are in \Chu.
\end{theorem}

\begin{proof}

The denotations of a proof net are independent of its chosen sequentialization: this holds in \Chu\ by Lemma~\ref{lem:sequentialization-independence}, and in \Coh\ by the same coherence theorem \cite{BCST96}.  Restrict the two coherence-space denotations to \((\Coh^\times)^n\).  They are dinatural because they are the coherence-space images of the logical elements \(\llbracket\pi_1\rrbracket^{\Chu}\) and \(\llbracket\pi_2\rrbracket^{\Chu}\) (Lemma~\ref{lem:cross}, Theorem~\ref{th:soundness} and Lemma~\ref{lem:lt-in-ls-embedding-dinat}).  Their linked-coordinate cliques are nonempty at these tuples, and Lemma~\ref{lem:tan-nonempty-extraction} extracts from the denotation of \((F,\Lambda)\) exactly its linking \(\Lambda\).  Extraction is therefore a left inverse of the assignment of a coherence-space denotation to a linking, so this assignment is injective.  Since \(\Lambda_1\ne\Lambda_2\), the two clique families differ at some \(\boldU\in(\Coh^\times)^n\):
\[
 \llbracket\pi_1\rrbracket^{\Coh}_{\boldU}\ne
 \llbracket\pi_2\rrbracket^{\Coh}_{\boldU}.
\]
For any proof net \(\pi\), Lemma~\ref{lem:cross} identifies its coherence-space denotation with the hat of its selected Chu point:
\[
 \widehat{\llbracket\pi\rrbracket_{\lsembof{\boldU}}^+(\ast)}
 =\llbracket\pi\rrbracket^{\Coh}_{\boldU}.
\]
By Definition~\ref{defn:hatmap} and Lemma~\ref{lem:hat-kernel}, points of \(F(\lsemb\boldU)\) with equal rows have equal hats.  The selected points for \(\pi_1\) and \(\pi_2\) have different hats, so their rows differ.  Hence
\[
  \llbracket \pi_1\rrbracket_{\lsembof{\boldU}}^+(\ast)
  \;\;\neq\;\;
  \llbracket \pi_2\rrbracket_{\lsembof{\boldU}}^+(\ast)
\]
even up to separability: the two points have distinct rows in \(F(\lsemb\boldU)\). Therefore $\llbracket \pi_1\rrbracket_{\lsembof{\boldU}}\neq\llbracket \pi_2\rrbracket_{\lsembof{\boldU}}$ in \Chu, as claimed.
\end{proof}

\begin{rem}\label{rem:faithfulness-modulo-coh}
The tuple exhibited in the proof of Theorem~\ref{thm:chu-faithfulness} lies in \(\Coh^n\), and the proof shows \(\llbracket\pi_1\rrbracket^{\Coh}_{\boldU}\ne\llbracket\pi_2\rrbracket^{\Coh}_{\boldU}\) there.  By Lemma~\ref{lem:cross} this says that the Chu denotations of distinct cut-free proof nets are not even observationally equal over coherence spaces: \(\llbracket\pi_1\rrbracket^{\Chu}\not\equiv_{\Coh}\llbracket\pi_2\rrbracket^{\Chu}\). The uniqueness clause of Theorem~\ref{thm:observational-fc} gives the same injectivity, which is used in Theorem~\ref{thm:bijection}.
\end{rem}

The preceding results give the following observational correspondence.

\begin{theorem}[Observational full completeness and faithfulness]\label{thm:bijection}
For every MLL formula \(F\), sending a cut-free proof net \(\pi\) of \(F\) to the \(\equiv_{\Coh}\)-class \(\bigl[\llbracket\pi\rrbracket^{\Chu}\bigr]_{\equiv_{\Coh}}\) of its \(\Chu\) denotation is a bijection between the cut-free proof nets of \(F\) and the logical elements \(\oneop\to F\) of the corresponding \(\Chu\) operation taken modulo \(\equiv_{\Coh}\).
\end{theorem}
\begin{proof}
The denotation is well defined on proof nets by Lemma~\ref{lem:sequentialization-independence} and is a logical element by Theorem~\ref{th:soundness}, so passing to \(\equiv_{\Coh}\)-classes is well defined.  Surjectivity is Theorem~\ref{thm:observational-fc}.  Injectivity follows from its uniqueness clause: if \(\llbracket\pi_1\rrbracket^{\Chu}\equiv_{\Coh}\llbracket\pi_2\rrbracket^{\Chu}\), then the logical element \(\eta=\llbracket\pi_1\rrbracket^{\Chu}\) satisfies \(\eta\equiv_{\Coh}\llbracket\pi_i\rrbracket^{\Chu}\) for \(i=1,2\), so \(\pi_1=\pi_\eta=\pi_2\) (see also Remark~\ref{rem:faithfulness-modulo-coh}).
\end{proof}

\section{Conclusion}\label{sec:conclusion}

Logicality gives a faithful interpretation of unit-free MLL without mix in \Chutwo, fully complete up to coherence-space observation.  The observation of each logical element is the denotation of a unique cut-free proof net.  For semisimple formulas, the spreading argument recovers the logical element up to separability from this observation, yielding full completeness without the observational quotient.  At arbitrary formulas, induction on the level transports the extracted linking along linear distributivity and proves it mix-free; this establishes the observational result without a cancellation assumption.

At a fixed formula \(F\), the open question is whether logical elements that are observationally equal over coherence spaces must agree up to separability at every Chu tuple (Open Problem~\ref{oprob:coh-observational-vs-separability}).  By Proposition~\ref{rem:open-problem-equivalents}\ (i), an affirmative answer at \(F\) is equivalent to full completeness at \(F\) without the observational quotient.  An affirmative answer at every formula would therefore establish the general theorem announced in the conference version \cite{DHPP99}; that claim is unsupported by the argument given there, not disproved.  The answer is affirmative for semisimple formulas (Corollary~\ref{rem:semisimple-quotient-trivial}), and it would be affirmative at every formula if the two contextual linear-distributivity maps jointly cancelled on logical elements (Proposition~\ref{rem:open-problem-equivalents}\ (iii)), a property we have neither proved nor refuted.

Full completeness without the observational quotient at arbitrary formulas therefore remains open for \Chutwo, as do the corresponding questions for larger alphabets, including \Chuthree\ and, more generally, all categories of Chu spaces over alphabets of cardinality greater than \(2\).  Our proof relies extensively on \Coh, Girard's motivating model for linear logic \cite{Gir87}.  Whether one can prove even the observational result directly from the structure of \Chu, without passing through coherence spaces, is also open.

Our passage through \Coh~avoids extracting proof nets directly from Chu logical elements.  Other full-completeness proofs first extract a fixed-point-free involution on literal occurrences, with each pair joining occurrences of the same variable with opposite polarities.  They then show that these axiom links form a proof net, either by induction using the canonical weakly distributive morphisms, as we have done, or by combining a reduction of the formula with a cycle contradiction (as in \cite{AJ92}, \cite{Loa94} and \cite{Aud97}).  A direct extraction in \Chu\ could also help in studying full completeness for additives and exponentials, and for modified interpretations of the multiplicative units.

A separate direction concerns the multiplicative units. As noted in Remark~\ref{rem:units}, the present observational full-completeness result (Theorems~\ref{thm:observational-fc} and~\ref{thm:bijection}) cannot extend as stated to the plain \Chutwo\ interpretation.  The cited double glueing results give fully complete models for unit-free MLL and MLL+mix \cite{SS15}; they do not by themselves supply a fully complete and faithful model for MLL with units.  There is also a computational limitation on analogues of canonical unit-free proof nets \cite{BCST96,SL04,Hug05,Hug12}.  Proof equivalence for MLL with units is PSPACE-complete \cite{HH16}.  Assuming \(\textsf{P}\ne\textsf{PSPACE}\), no complete canonical representation can have both polynomial-time translation from proofs and polynomial-time equality testing.  Canonical representatives nevertheless exist and are computable: since equivalence is decidable, one can enumerate proofs in a fixed order and select the first equivalent to the given proof.  The complexity result alone does not obstruct faithfulness as a mathematical property, but it limits an efficient proof-net approach to establishing it.  Extending the present treatment to units must therefore address both the semantic obstruction and the choice of proof representation.

\section*{AI Use Statement}
A large language model assisted with language editing, organization and manuscript preparation. No AI tool generated any claim, proof, or example.
\section*{Competing interests}
The authors declare none.

\bibliographystyle{msclike}
\bibliography{mscs}
\end{document}

%% file: ll-symbol-macros-arxiv.tex
\usepackage{xspace}

\def\Kalphabet{K}

\def\diagg#1&#2&#3&#4&#5&#6&#7&#8&{
    $\begin{array}{c}
        \begin{picture}(1.4,1.4)(-0.2,-0.2)
          \put(0.1,.97){\makebox[0pt][r]{$#1$}}
          \put(0.15,1){\vector(1,0){.7}}
          \put(0.5,1.1){\makebox[0pt][c]{$#2$}}
          \put(.9,.97){\makebox[0pt][l]{$#3$}}
          \put(0,0.9){\line(0,-1){.8}}
          \put(0.05,0.5){\makebox[0pt][l]{$#4$}}
          \put(1,0.9){\line(0,-1){.8}}
          \put(1.05,0.5){\makebox[0pt][l]{$#5$}}
          \put(0.1,-.03){\makebox[0pt][r]{$#6$}}
          \put(0.15,0){\vector(1,0){.7}}
          \put(0.5,0.1){\makebox[0pt][c]{$#7$}}
          \put(.9,-.03){\makebox[0pt][l]{$#8$}}
        \end{picture}\end{array}$}

\def\1 {\textbf{1}\xspace}

\def\fd-hat{$F^{\hat{D}}$}
\def\fc-hat{$F^{\hat{C}}$}

\def \*-a {$\ast$-autonomous }
\def\GRel{{\bf G}\Rel}

\def \citep#1 {\cite{#1}}

\def\+{\mkern-.5mu^{^{_+}}}
\def\-{\mkern-.5mu^{^{_-}}}
\def\hat#1{\widehat{#1}}

\def\con{\breve{~}}

\def\perp{^{\bot}}
\def\pperp{^{\bot\bot}}

\def\rs{\mathbin{\hbox{+{\kern-.754em\lower 1.6ex\hbox{\char'25}}\kern.25em}}}
\def\oimp{{\relbar\mkern-7.75mu\circ}}
\def\relto{{\mkern3mu\relbar\mkern-12mu\lower 0.64ex\hbox{$^\times$}\mkern3mu}}

\def\A{{\mathcal{A}}}
\def\B{{\mathcal{B}}}
\def\CC{{\mathcal{C}}}

\def\tstates{{\mathcal{S}}}

\def\Set{{\textnormal{\sffamily Set}}}
\def\Coh{\texorpdfstring{{\textnormal{\textsf{Coh}}}}{Coh}}

\def\Rel{{\textnormal{\sffamily Rel}}}

\def\Chu{\texorpdfstring{{\textnormal{\textsf{Chu}}}}{Chu}}

\def\Log{{\textnormal{\sffamily Log}}}

\def\Chutwo{\mbox{${\Chu\bf(\Set,2)}$}\xspace}
\def\Chuthree{\mbox{${\Chu\bf(\Set,3)}$}\xspace}
\def\Chufour{\mbox{${\Chu\bf(\Set,4)}$}\xspace}
\def\Chufive{\mbox{${\Chu\bf(\Set,5)}$}\xspace}
\def\Chuk{\mbox{${\Chu\bf(\Set,\Kalphabet)}$}\xspace}

\def\<#1>{\langle #1 \rangle}
\def\|#1|{{\parallel}#1{\parallel}}

\long\def\comment#1{}

\def\ruleA{\textsf{A}}
\def\ruleApar{\overline{\textsf{A}}}
\def\ruleC{\textsf{C}}
\def\ruleCpar{\overline{\textsf{C}}}
\def\ruleD{\textsf{D}}
\def\ruleE{\textsf{E}}
\def\ruleEpar{\overline{\textsf{E}}}

\def\ruleT{\textsf{T}}

\def\boldB{\mathbf{B}}

\def\boldU{\mathbf{U}}
\def\boldV{\mathbf{V}}

\def\id{\mbox{\it id}}

\def\transpr#1{\Pi_i}

\def\points#1{{#1}^+}
\def\states#1{{#1^-}}

\def\chutensor{\otimes}

\def\chuunit{{\mathbf{1}}}

\def\lsstrength{\tau}

\def\cohunit{{I}}

\def\tokens#1{{|#1|}}
\def\coherent#1{{\mkern4mu\stackrel{\frown}{_\smile}_{_{#1}}}}
\def\strictcoherent#1{{{\mkern4mu^\frown}_{_{#1}}\mkern2mu}}
\def\incoherent#1{{\mkern4mu\stackrel{\smile}{_\frown}_{_{#1}}}}
\def\strictincoherent#1{{{\mkern4mu^\smile}_{_{#1}}\mkern2mu}}
\def\cohspace#1{{(\tokens{#1},\coherent{#1})}}
\def\cliques#1{#1^\bullet}
\def\cliquesof#1{(#1)^\bullet}

\def\anticliques#1{{#1^\circ}}
\def\anticliquesof#1{{(#1)^\circ}}

\def\intersects{{\:\sqcap\:}}
\def\lsemb{\mbox{\footnotesize \textup{LS\,}}}
\def\sublsemb{\mbox{\tiny \textup{LS}}}
\def\lsembof#1{{\lsemb(#1)}}

\def\chuof#1{\lsembof{#1}}
\def\Cohimage{\lsembof{\mbox{\textup{\textsf{Coh}}}}}

\def\defn#1{{\textit{\textbf{#1}}}}

\newcount\PLv\newcount\PLw\newcount\PLx\newcount\PLy\newdimen\PLyy\newdimen\PLX
\newbox\PLdot \setbox\PLdot\hbox{{\tiny.}} \def\scl{.07}
\def\PLot#1{\PLx`#1\advance\PLx-42\PLy\PLx\PLv\PLx\divide\PLy9\PLw\PLy\multiply
  \PLw9\advance\PLx-\PLw\advance\PLx-4\PLy-\PLy\advance\PLy4\PLX=\the\PLx pt
  \advance\PLyy\the\PLy pt\wd\PLdot=\scl\PLX\raise\scl\PLyy\copy\PLdot}
\def\draw#1{\ifx#1\end\let\next=\relax\else\PLot#1\let\next=\draw\fi\next}
\def\invamp{\hbox{\PLyy=70pt\draw :::;DMV_gqppyyyyyooooxxxnnwvlutkjaWNE=5-./9%
    9:::CCCC:::99/..--544=EENWWaajjjkktttttttNNNVVVVVVVV\end \hskip6pt}}

\newcount\bigPLv\newcount\bigPLw\newcount\bigPLx\newcount\bigPLy\newdimen\bigPLyy\newdimen\bigPLX
\newbox\bigPLdot \setbox\bigPLdot\hbox{{\scriptsize.}} \def\bigscl{.1}
\def\bigPLot#1{\bigPLx`#1\advance\bigPLx-42\bigPLy\bigPLx\bigPLv\bigPLx\divide\bigPLy9\bigPLw\bigPLy\multiply
  \bigPLw9\advance\bigPLx-\bigPLw\advance\bigPLx-4\bigPLy-\bigPLy\advance\bigPLy4\bigPLX=\the\bigPLx pt
  \advance\bigPLyy\the\bigPLy pt\wd\bigPLdot=\bigscl\bigPLX\raise\bigscl\bigPLyy\copy\bigPLdot}
\def\bigdraw#1{\ifx#1\end\let\next=\relax\else\bigPLot#1\let\next=\bigdraw\fi\next}
\def\biginvamp{\hbox{\bigPLyy=70pt\bigdraw :::;DMV_gqppyyyyyooooxxxnnwvlutkjaWNE=5-./9%
    9:::CCCC:::99/..--544=EENWWaajjjkktttttttNNNVVVVVVVV\end \hskip6pt}}

\def\parr{\invamp}
\def\bigparr{\raisebox{-0.3ex}{\biginvamp}}
\def\tensor{\otimes}

\def\proofof#1{\pi_{#1}}
\def\oneop{\mathbf{1}}
\def\upth{^{\text{\textnormal{\it th}}}}

\def\vecA{\pmb{\mathcal{A}}}
\def\vecB{\pmb{\mathcal{B}}}
\def\vecR{\mkern-2mu\pmb{R}\mkern1mu}

\def\vecp{\pmb{p}}
\def\veca{\pmb{a}}
\def\vecb{\pmb{b}}
\def\vecc{\pmb{c}}
\def\vecalpha{\pmb{\alpha}}

\def\closure#1{\overline{#1}}
\def\Cl{\operatorname{Cl}}

%% file: mllfc-chu-arxiv.bbl
\begin{thebibliography}{}

\bibitem[Abramsky, 2012]{Abr12}
{\bf Abramsky, S.} 2012.
\newblock Big toy models: Representing physical systems as {C}hu spaces.
\newblock {\em Synthese}, 186(3):697--718.

\bibitem[Abramsky and Jagadeesan, 1994]{AJ92}
{\bf Abramsky, S.} \textbf{and} {\bf Jagadeesan, R.} 1994.
\newblock Games and full completeness for multiplicative linear logic.
\newblock {\em The Journal of Symbolic Logic}, 59(2):543--574.

\bibitem[Abramsky et~al., 2000]{AJM00}
{\bf Abramsky, S.}, {\bf Jagadeesan, R.}, \textbf{and} {\bf Malacaria, P.}
  2000.
\newblock Full abstraction for {PCF}.
\newblock {\em Information and Computation}, 163(2):409--470.

\bibitem[Abramsky and Melli\`es, 1999]{Abr99}
{\bf Abramsky, S.} \textbf{and} {\bf Melli\`es, P.-A.} 1999.
\newblock Concurrent games and full completeness.
\newblock In {\em Proceedings of the 14th Annual IEEE Symposium on Logic in
  Computer Science (LICS)}, pp. 431--442. IEEE Computer Society.

\bibitem[Bainbridge et~al., 1990]{BFSS90}
{\bf Bainbridge, E.~S.}, {\bf Freyd, P.~J.}, {\bf Scedrov, A.}, \textbf{and}
  {\bf Scott, P.~J.} 1990.
\newblock Functorial polymorphism.
\newblock {\em Theoretical Computer Science}, 70(1):35--64.

\bibitem[Barr, 1979]{Bar79}
{\bf Barr, M.} 1979.
\newblock {\em $*$-{A}utonomous {C}ategories}, volume 752 of {\em Lecture Notes
  in Mathematics}.
\newblock Springer-Verlag.

\bibitem[Barr, 1991]{Bar91a}
{\bf Barr, M.} 1991.
\newblock {$*$-A}utonomous categories and linear logic.
\newblock {\em Mathematical Structures in Computer Science}, 1(2):159--178.

\bibitem[Barwise and Seligman, 1997]{BS97}
{\bf Barwise, J.} \textbf{and} {\bf Seligman, J.} 1997.
\newblock {\em {Information Flow: The Logic of Distributed Systems}}.
\newblock Cambridge University Press.

\bibitem[Blass, 1992]{Bla92}
{\bf Blass, A.} 1992.
\newblock A game semantics for linear logic.
\newblock {\em Annals of Pure and Applied Logic}, 56(1--3):183--220.

\bibitem[Blute, 1993]{blu93}
{\bf Blute, R.} 1993.
\newblock Linear logic, coherence and dinaturality.
\newblock {\em Theoretical Computer Science}, 115(1):3--41.

\bibitem[Blute and Scott, 2004]{Blu04}
{\bf Blute, R.} \textbf{and} {\bf Scott, P.} 2004.
\newblock Category theory for linear logicians.
\newblock In {\bf Ehrhard, T.}, {\bf Girard, J.-Y.}, {\bf Ruet, P.},
  \textbf{and} {\bf Scott, P.}, editors, {\em Linear Logic in Computer
  Science}, volume 316 of {\em London Mathematical Society Lecture Note
  Series}, pp. 3--64. Cambridge University Press.

\bibitem[Blute and Scott, 1996]{BS96a}
{\bf Blute, R.} \textbf{and} {\bf Scott, P.~J.} 1996.
\newblock Linear {L\"a}uchli semantics.
\newblock {\em Annals of Pure and Applied Logic}, 77(2):101--142.

\bibitem[Blute et~al., 1996]{BCST96}
{\bf Blute, R.~F.}, {\bf Cockett, J. R.~B.}, {\bf Seely, R. A.~G.},
  \textbf{and} {\bf Trimble, T.~H.} 1996.
\newblock Natural deduction and coherence for weakly distributive categories.
\newblock {\em Journal of Pure and Applied Algebra}, 113(3):229--296.

\bibitem[Blute et~al., 2005]{Blu05}
{\bf Blute, R.~F.}, {\bf Hamano, M.}, \textbf{and} {\bf Scott, P.} 2005.
\newblock Softness of hypercoherences and {MALL} full completeness.
\newblock {\em Annals of Pure and Applied Logic}, 131(1-3):1--63.

\bibitem[Blute and Scott, 1998]{BS96b}
{\bf Blute, R.~F.} \textbf{and} {\bf Scott, P.~J.} 1998.
\newblock The shuffle {Hopf} algebra and noncommutative full completeness.
\newblock {\em Journal of Symbolic Logic}, 63(4):1413--1436.

\bibitem[Chu, 1979]{Chu79}
{\bf Chu, P.-H.} 1979.
\newblock Constructing $*$-autonomous categories.
\newblock In {\em {$*$-Autonomous Categories}}, volume 752 of {\em Lecture
  Notes in Mathematics}, pp. 103--138. Springer-Verlag.
\newblock Appendix to \cite{Bar79}.

\bibitem[Clairambault, 2023]{Cla23}
{\bf Clairambault, P.} 2023.
\newblock A tale of additives and concurrency in game semantics.
\newblock In {\bf Palmigiano, A.} \textbf{and} {\bf Sadrzadeh, M.}, editors,
  {\em Samson Abramsky on Logic and Structure in Computer Science and Beyond},
  volume~25 of {\em Outstanding Contributions to Logic}, pp. 363--414.
  Springer, Cham.

\bibitem[Cockett and Seely, 1992]{CS}
{\bf Cockett, J. R.~B.} \textbf{and} {\bf Seely, R. A.~G.} 1992.
\newblock Weakly distributive categories.
\newblock In {\bf Fourman, M.~P.}, {\bf Johnstone, P.~T.}, \textbf{and} {\bf
  Pitts, A.~M.}, editors, {\em Applications of Categories in Computer Science},
  volume 177 of {\em London Mathematical Society Lecture Note Series}, pp.
  45--65. Cambridge University Press.

\bibitem[Dagnino and Gavazzo, 2024]{DG24}
{\bf Dagnino, F.} \textbf{and} {\bf Gavazzo, F.} 2024.
\newblock A fibrational tale of operational logical relations: Pure, effectful
  and differential.
\newblock {\em Logical Methods in Computer Science}, 20(2):1:1--1:34.

\bibitem[Danos and Regnier, 1989]{DR}
{\bf Danos, V.} \textbf{and} {\bf Regnier, L.} 1989.
\newblock The structure of multiplicatives.
\newblock {\em Archive for Mathematical Logic}, 28(3):181--203.

\bibitem[Devarajan et~al., 1999]{DHPP99}
{\bf Devarajan, H.}, {\bf Hughes, D. J.~D.}, {\bf Plotkin, G.}, \textbf{and}
  {\bf Pratt, V.~R.} 1999.
\newblock Full completeness of the multiplicative linear logic of {C}hu spaces.
\newblock In {\em Proceedings of the 14th Annual IEEE Symposium on Logic in
  Computer Science (LICS)}, pp. 234--243. IEEE Computer Society.

\bibitem[Dretske, 1981]{Dre81}
{\bf Dretske, F.} 1981.
\newblock {\em Knowledge and the Flow of Information}.
\newblock MIT Press, Cambridge, MA.

\bibitem[Du et~al., 2009a]{DXZ09b}
{\bf Du, X.}, {\bf Xing, C.}, \textbf{and} {\bf Zhou, L.} 2009a.
\newblock A {C}hu spaces semantics of {B}{P}{E}{L}-like fault handling.
\newblock In {\em 2009 Fourth International Conference on Frontier of Computer
  Science and Technology}, pp. 317--323. IEEE.

\bibitem[Du et~al., 2009b]{DXZ09}
{\bf Du, X.}, {\bf Xing, C.}, \textbf{and} {\bf Zhou, L.} 2009b.
\newblock A {C}hu spaces semantics of control flow in {B}{P}{E}{L}.
\newblock In {\em 2009 IEEE Asia-Pacific Services Computing Conference
  (APSCC)}, pp. 142--149. IEEE.

\bibitem[Du et~al., 2010]{DXZ10}
{\bf Du, X.}, {\bf Xing, C.}, \textbf{and} {\bf Zhou, L.} 2010.
\newblock Modeling and verifying concurrent programs with finite {C}hu spaces.
\newblock {\em Journal of Computer Science and Technology}, 25(6):1168--1183.

\bibitem[Ehrhard, 1993]{Ehr93}
{\bf Ehrhard, T.} 1993.
\newblock Hypercoherences: a strongly stable model of linear logic.
\newblock {\em Mathematical Structures in Computer Science}, 3(4):365--385.

\bibitem[Fields and Glazebrook, 2019]{FG19}
{\bf Fields, C.} \textbf{and} {\bf Glazebrook, J.~F.} 2019.
\newblock A mosaic of {C}hu spaces and {C}hannel {T}heory {I}{I}: applications
  to object identification and mereological complexity.
\newblock {\em Journal of Experimental and Theoretical Artificial
  Intelligence}, 31(2):237--265.

\bibitem[Fleury and Retor\'e, 1994]{FR94}
{\bf Fleury, A.} \textbf{and} {\bf Retor\'e, C.} 1994.
\newblock The mix rule.
\newblock {\em Mathematical Structures in Computer Science}, 4(2):273--285.

\bibitem[Girard, 1987]{Gir87}
{\bf Girard, J.-Y.} 1987.
\newblock Linear logic.
\newblock {\em Theoretical Computer Science}, 50(1):1--102.

\bibitem[Girard, 1999]{gir99}
{\bf Girard, J.-Y.} 1999.
\newblock On the meaning of logical rules {I}: syntax versus semantics.
\newblock In {\bf Berger, U.} \textbf{and} {\bf Schwichtenberg, H.}, editors,
  {\em Computational Logic}, volume 165 of {\em NATO ASI Series F: Computer and
  Systems Sciences}, pp. 215--272. Springer.

\bibitem[Girard et~al., 1992]{GSS92}
{\bf Girard, J.-Y.}, {\bf Scedrov, A.}, \textbf{and} {\bf Scott, P.~J.} 1992.
\newblock Normal forms and cut-free proofs as natural transformations.
\newblock In {\bf Moschovakis, Y.~N.}, editor, {\em Logic from Computer
  Science}, volume~21 of {\em Mathematical Sciences Research Institute
  Publications}, pp. 217--241. Springer.

\bibitem[Giuli and Tholen, 2007]{GT07}
{\bf Giuli, E.} \textbf{and} {\bf Tholen, W.} 2007.
\newblock A topologist’s view of {Chu} spaces.
\newblock {\em Applied Categorical Structures}, 15(5-6):573--598.

\bibitem[Goncharov et~al., 2023]{GMSTU23}
{\bf Goncharov, S.}, {\bf Milius, S.}, {\bf Schr{\"o}der, L.}, {\bf Tsampas,
  S.}, \textbf{and} {\bf Urbat, H.} 2023.
\newblock Towards a higher-order mathematical operational semantics.
\newblock {\em Proceedings of the ACM on Programming Languages},
  7(POPL):632--658.

\bibitem[Goncharov et~al., 2024]{GSSTU24}
{\bf Goncharov, S.}, {\bf Santamaria, A.}, {\bf Schr{\"o}der, L.}, {\bf
  Tsampas, S.}, \textbf{and} {\bf Urbat, H.} 2024.
\newblock Logical predicates in higher-order mathematical operational
  semantics.
\newblock In {\bf Kobayashi, N.} \textbf{and} {\bf Worrell, J.}, editors, {\em
  Foundations of Software Science and Computation Structures}, volume 14575 of
  {\em Lecture Notes in Computer Science}, pp. 47--69, Cham. Springer.

\bibitem[Gupta, 1994]{Gup94}
{\bf Gupta, V.} 1994.
\newblock {\em Chu Spaces: A Model of Concurrency}.
\newblock PhD thesis, Stanford University.
\newblock Available at \url{http://boole.stanford.edu/pub/gupthes.pdf}.

\bibitem[Gupta and Pratt, 1993]{GP93}
{\bf Gupta, V.} \textbf{and} {\bf Pratt, V.~R.} 1993.
\newblock Gates accept concurrent behavior.
\newblock In {\em Proc. 34th Ann. IEEE Symp. on Foundations of Comp. Sci.}, pp.
  62--71.

\bibitem[Haghverdi, 2000]{Hag00}
{\bf Haghverdi, E.} 2000.
\newblock {\em A Categorical Approach to Linear Logic, Geometry of Proofs and
  Full Completeness}.
\newblock PhD thesis, University of Ottawa.

\bibitem[Hamano, 2000]{Ham00}
{\bf Hamano, M.} 2000.
\newblock Pontrjagin duality and full completeness for multiplicative linear
  logic (without mix).
\newblock {\em Mathematical Structures in Computer Science}, 10(2):231--259.

\bibitem[Hamano, 2001]{Ham01}
{\bf Hamano, M.} 2001.
\newblock {$\mathbb{Z}$}-modules and full completeness of multiplicative linear
  logic.
\newblock {\em Annals of Pure and Applied Logic}, 107(1-3):165--191.

\bibitem[Hamano, 2026]{Ham26}
{\bf Hamano, M.} 2026.
\newblock Double glueing over free exponential: with measure-theoretic
  applications.
\newblock {\em Theoretical Computer Science}, 1082:116069.

\bibitem[Hasegawa, 1999]{Has99}
{\bf Hasegawa, M.} 1999.
\newblock Categorical glueing and logical predicates for models of linear
  logic.
\newblock Technical Report RIMS-1223, Research Institute for Mathematical
  Sciences, Kyoto University.

\bibitem[Heijltjes and Houston, 2016]{HH16}
{\bf Heijltjes, W.} \textbf{and} {\bf Houston, R.} 2016.
\newblock Proof equivalence in {MLL} is {PSPACE}-complete.
\newblock {\em Logical Methods in Computer Science}, 12(1:2):1--34.

\bibitem[Hughes, 2003]{Hug03}
{\bf Hughes, D. J.~D.} 2003.
\newblock Intensional double glueing, biextensional collapse, and the {C}hu
  construction.
\newblock {\em Electronic Notes in Theoretical Computer Science}, 83:131--147.

\bibitem[Hughes, 2005]{Hug05}
{\bf Hughes, D. J.~D.} 2005.
\newblock Simple multiplicative proof nets with units.
\newblock arXiv:math/0507003, \url{https://arxiv.org/abs/math/0507003}.

\bibitem[Hughes, 2012]{Hug12}
{\bf Hughes, D. J.~D.} 2012.
\newblock Simple free star-autonomous categories and full coherence.
\newblock {\em Journal of Pure and Applied Algebra}, 216(11):2386--2410.

\bibitem[Hyland and Ong, 1993]{HO93}
{\bf Hyland, J. M.~E.} \textbf{and} {\bf Ong, C.-H.~L.} 1993.
\newblock Fair games and full completeness for multiplicative linear logic
  without the {MIX} rule.
\newblock Unpublished manuscript.

\bibitem[Hyland and Ong, 2000]{HO00}
{\bf Hyland, J. M.~E.} \textbf{and} {\bf Ong, C.-H.~L.} 2000.
\newblock On full abstraction for {PCF}: {I}, {II}, and {III}.
\newblock {\em Information and Computation}, 163(2):285--408.

\bibitem[Hyland and Schalk, 2003]{HS03}
{\bf Hyland, M.} \textbf{and} {\bf Schalk, A.} 2003.
\newblock Glueing and orthogonality for models of linear logic.
\newblock {\em Theoretical Computer Science}, 294(1-2):183--231.

\bibitem[Ivanov, 2008]{Iva08}
{\bf Ivanov, L.} 2008.
\newblock Automatic generation of {C}hu space model expressions for
  verification.
\newblock In {\em 2008 51st Midwest Symposium on Circuits and Systems}, pp.
  613--616. IEEE.

\bibitem[Jung and Tiuryn, 1993]{JT93}
{\bf Jung, A.} \textbf{and} {\bf Tiuryn, J.} 1993.
\newblock A new characterization of lambda definability.
\newblock In {\bf Bezem, M.} \textbf{and} {\bf Groote, J.~F.}, editors, {\em
  Typed Lambda Calculi and Applications}, volume 664 of {\em Lecture Notes in
  Computer Science}, pp. 245--257. Springer.

\bibitem[Kelly and Laplaza, 1980]{KL80}
{\bf Kelly, G.~M.} \textbf{and} {\bf Laplaza, M.~L.} 1980.
\newblock Coherence for compact closed categories.
\newblock {\em Journal of Pure and Applied Algebra}, 19:193--213.

\bibitem[Lafont and Streicher, 1991]{LS91}
{\bf Lafont, Y.} \textbf{and} {\bf Streicher, T.} 1991.
\newblock Games semantics for linear logic.
\newblock In {\em Proceedings of the 6th Annual IEEE Symposium on Logic in
  Computer Science (LICS)}, pp. 43--50. IEEE Computer Society.

\bibitem[Laird, 2023a]{Lai23a}
{\bf Laird, J.} 2023a.
\newblock Dinaturality meets genericity: A game semantics of bounded
  polymorphism.
\newblock In {\bf Gaboardi, M.} \textbf{and} {\bf van Raamsdonk, F.}, editors,
  {\em 8th International Conference on Formal Structures for Computation and
  Deduction}, volume 260 of {\em Leibniz International Proceedings in
  Informatics}, pp. 33:1--33:16, Dagstuhl, Germany. Schloss Dagstuhl --
  Leibniz-Zentrum f{\"u}r Informatik.

\bibitem[Laird, 2023b]{Lai23b}
{\bf Laird, J.} 2023b.
\newblock Revisiting decidable bounded quantification, via dinaturality.
\newblock {\em Electronic Notes in Theoretical Informatics and Computer
  Science}, 1.
\newblock Proceedings of MFPS XXXVIII.

\bibitem[Lambek and Scott, 1986]{LS86}
{\bf Lambek, J.} \textbf{and} {\bf Scott, P.} 1986.
\newblock {\em Introduction to Higher-Order Categorical Logic}.
\newblock Cambridge University Press.

\bibitem[Loader, 1994]{Loa94}
{\bf Loader, R.} 1994.
\newblock Linear logic, totality and full completeness.
\newblock In {\em Proceedings of the 9th Annual IEEE Symposium on Logic in
  Computer Science (LICS)}, pp. 292--298. IEEE Computer Society.

\bibitem[Manes and Arbib, 1986]{MA86}
{\bf Manes, E.~G.} \textbf{and} {\bf Arbib, M.~A.} 1986.
\newblock {\em Algebraic approaches to program semantics}.
\newblock Springer-Verlag.

\bibitem[McCusker and Santamaria, 2021]{MS21}
{\bf McCusker, G.} \textbf{and} {\bf Santamaria, A.} 2021.
\newblock Composing dinatural transformations: Towards a calculus of
  substitution.
\newblock {\em Journal of Pure and Applied Algebra}, 225(10):106689.

\bibitem[Melli\`es, 2005]{Mell05}
{\bf Melli\`es, P.-A.} 2005.
\newblock Asynchronous games 4: A fully complete model of propositional linear
  logic.
\newblock In {\em Proceedings of the 20th Annual IEEE Symposium on Logic in
  Computer Science (LICS)}, pp. 386--395. IEEE Computer Society.

\bibitem[OASIS, 2007]{WSBPEL07}
{\bf OASIS} 2007.
\newblock {Web Services Business Process Execution Language Version 2.0}.
\newblock \url{http://docs.oasis-open.org/wsbpel/2.0/OS/wsbpel-v2.0-OS.html}.
\newblock Accessed: 2021-08-26.

\bibitem[O'Hearn and Riecke, 1995]{OR95}
{\bf O'Hearn, P.~W.} \textbf{and} {\bf Riecke, J.~G.} 1995.
\newblock Kripke logical relations and {PCF}.
\newblock {\em Information and Computation}, 120(1):107--116.

\bibitem[Pavlovi\'c, 1997]{Pav96c}
{\bf Pavlovi\'c, D.} 1997.
\newblock Chu {I}: cofree equivalences, dualities and $*$-autonomous
  categories.
\newblock {\em Mathematical Structures in Computer Science}, 7(1):49--73.

\bibitem[Plotkin, 1980]{Plo80}
{\bf Plotkin, G.} 1980.
\newblock Lambda-definability in the full type hierarchy.
\newblock In {\bf Seldin, J.~P.} \textbf{and} {\bf Hindley, J.~R.}, editors,
  {\em To H. B. Curry: Essays on Combinatory Logic, Lambda Calculus and
  Formalism}, pp. 363--373. Academic Press.

\bibitem[Plotkin and Abadi, 1993]{plotkin1993logic}
{\bf Plotkin, G.} \textbf{and} {\bf Abadi, M.} 1993.
\newblock A logic for parametric polymorphism.
\newblock In {\bf Bezem, M.} \textbf{and} {\bf Groote, J.~F.}, editors, {\em
  Typed Lambda Calculi and Applications}, volume 664 of {\em Lecture Notes in
  Computer Science}, pp. 361--375. Springer.

\bibitem[Pratt, 1995a]{Pr95d}
{\bf Pratt, V.~R.} 1995a.
\newblock Chu spaces and their interpretation as concurrent objects.
\newblock In {\bf van Leeuwen, J.}, editor, {\em Computer Science Today: Recent
  Trends and Developments}, volume 1000 of {\em Lecture Notes in Computer
  Science}, pp. 392--405. Springer-Verlag.

\bibitem[Pratt, 1995b]{Pr95c}
{\bf Pratt, V.~R.} 1995b.
\newblock The {S}tone gamut: A coordinatization of mathematics.
\newblock In {\em Proceedings of the 10th Annual IEEE Symposium on Logic in
  Computer Science (LICS)}, pp. 444--454. IEEE Computer Society.

\bibitem[Pratt, 1997]{Pr97a}
{\bf Pratt, V.~R.} 1997.
\newblock Towards full completeness of the linear logic of {C}hu spaces.
\newblock {\em Electronic Notes in Theoretical Computer Science}, 6:308--325.

\bibitem[Pratt, 1999]{Pr99}
{\bf Pratt, V.~R.} 1999.
\newblock Chu spaces.
\newblock In {\em School on Category Theory and Applications (Coimbra, 1999)},
  volume~21 of {\em Textos de Matem{\'a}tica, S{\'e}rie B}, pp. 39--100.
  Departamento de Matem{\'a}tica, Universidade de Coimbra.
\newblock Section and result numbers refer to the 70-page online notes,
  \url{http://boole.stanford.edu/pub/coimbra.pdf}.

\bibitem[Pratt, 2003a]{Pr03}
{\bf Pratt, V.~R.} 2003a.
\newblock Chu spaces as a semantic bridge between linear logic and mathematics.
\newblock {\em Theoretical Computer Science}, 294(3):439--471.

\bibitem[Pratt, 2003b]{Pr03b}
{\bf Pratt, V.~R.} 2003b.
\newblock Transition and cancellation in concurrency and branching time.
\newblock {\em Mathematical Structures in Computer Science}, 13(4):485--529.

\bibitem[Reynolds, 1983]{Rey83}
{\bf Reynolds, J.~C.} 1983.
\newblock Types, abstraction and parametric polymorphism.
\newblock In {\bf Mason, R. E.~A.}, editor, {\em Information Processing 83},
  pp. 513--523. North-Holland.

\bibitem[Schalk and Steele, 2015]{SS15}
{\bf Schalk, A.} \textbf{and} {\bf Steele, H.~P.} 2015.
\newblock Constructing fully complete models of multiplicative linear logic.
\newblock {\em Logical Methods in Computer Science}, 11(3):6:1--6:72.
\newblock An extended abstract appeared in LICS 2012.

\bibitem[Shannon, 1948]{Sha48}
{\bf Shannon, C.~E.} 1948.
\newblock A mathematical theory of communication.
\newblock {\em The Bell System Technical Journal}, 27(3):379--423.

\bibitem[Sieber, 1992]{Sie92}
{\bf Sieber, K.} 1992.
\newblock Reasoning about sequential functions via logical relations.
\newblock In {\bf Fourman, M.~P.}, {\bf Johnstone, P.~T.}, \textbf{and} {\bf
  Pitts, A.~M.}, editors, {\em Applications of Categories in Computer Science},
  volume 177 of {\em London Mathematical Society Lecture Note Series}, pp.
  258--269. Cambridge University Press.

\bibitem[Sterling and Harper, 2021]{SH21}
{\bf Sterling, J.} \textbf{and} {\bf Harper, R.} 2021.
\newblock Logical relations as types: Proof-relevant parametricity for program
  modules.
\newblock {\em Journal of the ACM}, 68(6):41:1--41:47.

\bibitem[Stra{\ss}burger and Lamarche, 2004]{SL04}
{\bf Stra{\ss}burger, L.} \textbf{and} {\bf Lamarche, F.} 2004.
\newblock On proof nets for multiplicative linear logic with units.
\newblock In {\bf Marcinkowski, J.} \textbf{and} {\bf Tarlecki, A.}, editors,
  {\em Computer Science Logic (CSL 2004)}, volume 3210 of {\em Lecture Notes in
  Computer Science}, pp. 145--159. Springer.

\bibitem[Tan, 1997]{Aud97}
{\bf Tan, A.~M.} 1997.
\newblock {\em Full completeness for models of linear logic}.
\newblock PhD thesis, King's College, University of Cambridge.
\newblock Available at
  \url{https://ncatlab.org/nlab/files/FullCompletenessForModelsOfLinearLogicTan.pdf}.
  Accessed 2026-04-14.

\bibitem[van Benthem, 2000]{Be00}
{\bf van Benthem, J.} 2000.
\newblock Information transfer across {C}hu spaces.
\newblock {\em Logic Journal of the IGPL}, 8(6):719--731.

\bibitem[Vannucci, 2007]{Van07}
{\bf Vannucci, S.} 2007.
\newblock Game formats as {C}hu spaces.
\newblock {\em International Game Theory Review}, 9(1):119--138.

\end{thebibliography}
